\documentclass{jhl}
\definecolor{aa}{RGB}{46,111,165}
\usepackage{adjustbox}
\usepackage{url}
\usepackage{CJKutf8}
\usepackage{bibentry}

\setlist[enumerate,1]{leftmargin=24.8pt, labelwidth=8pt, labelsep=8.8pt, topsep=12pt, itemsep=0pt, parsep=0pt}
\newlist{conclusions}{enumerate}{1}
\setlist[conclusions,1]{label=(\roman*), leftmargin=31.2pt, labelwidth=13.5pt, labelsep=4.6pt, align=left, topsep=12pt, itemsep=0pt, parsep=0pt}
\newif\iftabseven
\AddToHook{env/tabular/begin}{\iftabseven\sffamily\fontsize{6.5pt}{12.95pt}\selectfont\renewcommand{\arraystretch}{1}\fi}
\newif\iftabeight
\AddToHook{env/tabular/begin}{\iftabeight\rmfamily\fontsize{7pt}{11pt}\selectfont\renewcommand{\arraystretch}{1.27}\fi}
\newif\iftabfour
\AddToHook{env/tabular/begin}{\iftabfour\renewcommand{\arraystretch}{1.875}\fi}
\newif\iftabfive
\AddToHook{env/tabular/begin}{\iftabfive\renewcommand{\arraystretch}{1.23}\fi}
\newif\iftabsix
\AddToHook{env/tabular/begin}{\iftabsix\fontsize{7pt}{8pt}\selectfont\renewcommand{\arraystretch}{1.14}\fi}

\usetikzlibrary{decorations.pathreplacing}

\usepackage[colorinlistoftodos]{todonotes}
\usepackage{capt-of} 

\usepackage{soul}

\usepackage{array}
\usepackage{subfiles}
\usepackage{tikz} 
\usetikzlibrary{decorations.text}

\usepackage{xcolor}
\newcommand{\lvcomment}[1]{{\bf \color{cyan} LV: #1}}

\usepackage[utf8]{inputenc}
\usepackage[T1]{fontenc}
\usepackage{comment}
\usepackage{mathtools}
\usepackage[numbers]{natbib}
\makeatletter
\def\zscitenum@{\zscitenum@@{ }}
\def\refnum{\leavevmode\zscitenum@@{}}
\def\zplainrefs@{\zscitenum@@{}}
\def\zscitenum@@#1{\begingroup
  \def\NAT@cmprs{\z@}%
  \NAT@swatrue\let\NAT@ctype\z@\NAT@partrue\def\NAT@open{#1}\let\NAT@close\@empty
  \let\jhl@sup\@firstofone\let\jhl@sup@end\relax\let\textsuperscript\NAT@spacechar
  \NAT@citexnum[][]}
\def\zsuprefs@{\begingroup\def\NAT@cmprs{\z@}\NAT@swatrue\let\NAT@ctype\z@\NAT@partrue\let\NAT@open\@empty\let\NAT@close\@empty\NAT@citexnum[][]}\AtBeginDocument{\DeclareRobustCommand\citenum{\zscitenum@}\DeclareRobustCommand\plainrefs{\zplainrefs@}\DeclareRobustCommand\suprefs{\zsuprefs@}}
\makeatother
\usepackage[normalem]{ulem}
\usepackage{soul}
\usepackage{colortbl}

\newcommand{\lesstilde}{\mathrel{\ooalign{\raise.2ex\hbox{$<$}\cr\raise-.65ex\hbox{$\sim$}}}}

\usepackage{float}
\usepackage{array,multirow,graphicx}
\usepackage{diagbox}

\usepackage{pgfplots, siunitx}
\pgfplotsset{width=6cm,compat=1.9}
\usetikzlibrary{positioning}
\usepgfplotslibrary{colormaps}
\usetikzlibrary{decorations.markings}
\usetikzlibrary{arrows.meta}

\usepackage{colortbl}  
\usepackage{booktabs}

\usepackage{soul}

\definecolor{myConvergence}{RGB}{214, 71, 136}
\definecolor{myAcqRate}{RGB}{244, 214, 66}
\definecolor{myResolution}{RGB}{156, 97, 170}
\definecolor{myFOV}{RGB}{242, 89, 64}
\definecolor{myPrecision}{RGB}{61, 138, 202}
\definecolor{mySNR}{RGB}{243, 148, 12}
\definecolor{mySimplicity}{RGB}{170, 175, 40}
\definecolor{myCompEff}{RGB}{81, 173, 81}
\definecolor{myParamAuto}{RGB}{17, 190, 204}
\definecolor{myElimination}{RGB}{94, 75, 173}
\definecolor{myRobust}{RGB}{0, 139, 139}
\definecolor{myContrast}{RGB}{53, 90, 158}

\newcommand*\emptycirc[1][0.5ex]{\tikz\draw (0,0) circle (#1);} 
\newcommand*\halfcirc[1][0.5ex]{%
	\begin{tikzpicture}
	\draw[fill] (0,0)-- (180:#1) arc (-180:0:#1) -- cycle ;
	\draw (0,0) circle (#1);
	\end{tikzpicture}}
\newcommand*\fullcirc[1][0.5ex]{\tikz\fill (0,0) circle (#1);}

\newcommand*\notstatedcirc[1][0.5ex]{\tikz{\draw (0,0) circle (#1); \draw (-0.5*#1,-0.5*#1) -- (0.5*#1,0.5*#1); \draw (-0.5*#1,0.5*#1) -- (0.5*#1,-0.5*#1);}}
\newcommand*\notstatedcircResol[1][0.5ex]{\tikz{\draw[myResolution] (0,0) circle (#1); \draw[myResolution] (-0.5*#1,-0.5*#1) -- (0.5*#1,0.5*#1); \draw[myResolution] (-0.5*#1,0.5*#1) -- (0.5*#1,-0.5*#1);}}

\newcommand{\PreserveBackslash}[1]{\let\temp=\\#1\let\\=\temp}
\newcolumntype{C}[1]{>{\PreserveBackslash\centering}p{#1}}
\newcolumntype{L}[1]{>{\raggedright\arraybackslash}p{#1}}

\newcommand*\emptycircSimplicity[1][0.5ex]{\tikz\filldraw[color=mySimplicity, fill=white, thin] (0,0) circle (#1);}

\newcommand*\emptycircResol[1][0.5ex]{\tikz\filldraw[color=myResolution, fill=white, thin] (0,0) circle (#1);}
\newcommand*\emptycircSNR[1][0.5ex]{\tikz\filldraw[color=mySNR, fill=white, thin] (0,0) circle (#1);}

\newcommand*\fullcircFOV[1][0.5ex]{\tikz\filldraw[color=myFOV, fill=myFOV, thin] (0,0) circle (#1);}
\newcommand*\fullcircPrecision[1][0.5ex]{\tikz\filldraw[color=myPrecision, fill=myPrecision, thin] (0,0) circle (#1);}
\newcommand*\fullcircSimplicity[1][0.5ex]{\tikz\filldraw[color=mySimplicity, fill=mySimplicity, thin] (0,0) circle (#1);}
\newcommand*\fullcircConvergence[1][0.5ex]{\tikz\filldraw[color=myConvergence, fill=myConvergence, thin] (0,0) circle (#1);}
\newcommand*\fullcircResol[1][0.5ex]{\tikz\filldraw[color=myResolution, fill=myResolution, thin] (0,0) circle (#1);}
\newcommand*\fullcircSNR[1][0.5ex]{\tikz\filldraw[color=mySNR, fill=mySNR, thin] (0,0) circle (#1);}
\newcommand*\fullcircAcqRate[1][0.5ex]{\tikz\filldraw[color=myAcqRate, fill=myAcqRate, thin] (0,0) circle (#1);}
\newcommand*\fullcircCompEff[1][0.5ex]{\tikz\filldraw[color=myCompEff, fill=myCompEff, thin] (0,0) circle (#1);}
\newcommand*\fullcircElimination[1][0.5ex]{\tikz\filldraw[color=myElimination, fill=myElimination, thin] (0,0) circle (#1);}
\newcommand*\fullcircParamAuto[1][0.5ex]{\tikz\filldraw[color=myParamAuto, fill=myParamAuto, thin] (0,0) circle (#1);}

\newcommand*\fullcircContrast[1][0.5ex]{\tikz\filldraw[color=myContrast, fill=myContrast, thin] (0,0) circle (#1);}

\newcommand*\halfcircSimplicity[1][0.5ex]{%
	\begin{tikzpicture}
	\draw[color=mySimplicity, fill=mySimplicity] (0,0)-- (180:#1) arc (-180:0:#1) -- cycle ;
	\draw[color=mySimplicity] (0,0) circle (#1);
	\end{tikzpicture}}

\newcommand*\halfcircSNR[1][0.5ex]{%
	\begin{tikzpicture}
	\draw[color=mySNR, fill=mySNR] (0,0)-- (180:#1) arc (-180:0:#1) -- cycle ;
	\draw[color=mySNR] (0,0) circle (#1);
	\end{tikzpicture}}

\newcommand*\circthreearrows[1][0.5ex]{
\begin{tikzpicture}

\foreach \angle/\arc in {0/60, 120/60, 240/60} {
    \draw[-{Stealth[length=0.4mm,width=0.4mm]}, scale=0.15] (\angle:0.5) arc (\angle:\angle+\arc:0.8);
}
\end{tikzpicture}}

\newcommand*\wavefront[1][0.5ex]
{\textcircled{\raisebox{0.07\height}{\hspace{0.25em}\rotatebox[origin=c]{90}{\large\textasciitilde}}}}

\newcommand*\twin[1][0.5ex]{\textcircled{\raisebox{-0.04ex}{\small$\rangle\!\langle$}}}

\newcommand*\crosstalk[1][0.5ex]
{\textcircled{\raisebox{0ex}
{\small$\#$}}}

\title{\textsf{Terahertz phase imaging by single-beam multiple- intensity phase retrieval: a review}}

\author[1]{Elizaveta~G.~Tsiplakova\ORCIDicon{0000-0002-1229-4793}}
\author[2]{Vivek~Kumar\ORCIDicon{0000-0002-5165-3541}}
\author[2]{Lorenzo~Valzania\ORCIDicon{0000-0003-0590-7827}}
\author[2]{Sylvain~Gigan\ORCIDicon{0000-0002-9914-6231}}
\author[3]{Pitambar~Mukherjee\ORCIDicon{0009-0001-2432-913X}}
\author[1]{Aleksey~V.~Chernykh\ORCIDicon{0000-0003-1297-3267}}
\author[4]{Chenxiang~Liu}
\author[5]{Dmitry~V.~Krasnikov}
\author[6]{Maria~G.~Burdanova}
\author[4]{Li~Li\ORCIDicon{0000-0001-5324-2271}}
\author[4]{Hao~Tian\ORCIDicon{0000-0003-1909-7511}}
\author[3]{Patrick~Mounaix\ORCIDicon{0000-0001-8415-6544}}
\author[1,4,corr]{Nikolay~V.~Petrov\ORCIDicon{0000-0002-8866-7592}}

\address[1]{Digital and Display Holography Laboratory, ITMO University, 
197101 Saint Petersburg, Russia}
\address[2]{Laboratoire Kastler Brossel, ENS-Université PSL, CNRS, Sorbonne Université, Collège de France, 
75005 Paris, France}
\address[3]{IMS Laboratory, University of Bordeaux, UMR CNRS 5218, 33405 Talence, France 
}
\address[4]{School of Physics, Harbin Institute of Technology, 150001 Harbin, China} 
\address[5]{
Kemerovo State University, Krasnaya Str. 6, Kemerovo 650000, Russia} 
\address[6]{
Moscow Center for Advanced Studies, Kulakova str. 20, Dolgoprudny 141701, Russia} 
\address[corr]{n.petrov@itmo.ru}

 \shortauthor{Tsiplakova et al.}   
 \shorttitle{Light: Science \& Applications }
 \articleref{}
 \doi{}   

\begin{abstract}
Phase imaging in the terahertz (THz) frequencies turns into an indispensable tool for real-time inspection of biomedical samples, studying hidden structures and properties in a wide range of materials, and offering unparalleled insights into their internal features and dynamic changes. Despite the intensive development of THz phase imaging, there remains a notable gap in the literature concerning the comprehensive application and evaluation of iterative phase retrieval algorithms within the THz frequency range. This paper aims to address this disparity. We provide a detailed overview of the critical components and vital factors required to be taken into account during the implementation of the practical measurements. Through a combination of theoretical analysis and practical examples, we offer a comprehensive appraisal of the performance of various detectors and sources, as well as an in-depth comparison of iterative phase retrieval algorithms. We believe that our work will bridge the existing knowledge gap and equip researchers and practitioners with the information needed to navigate the complexities of THz imaging, ultimately facilitating the wider adoption and application of these powerful techniques in real-world settings.
\end{abstract}

\newcommand{\ORCIDicon}[1]{\hspace{1.2pt}\href{https://orcid.org/#1}{\raisebox{-1.67pt}[7.13pt][0pt]{\includegraphics[height=8.8pt]{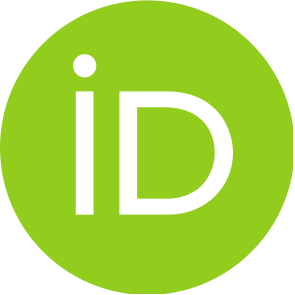}}}}
\newcommand{\jhlpanellabel}[1]{{\sffamily\bfseries\fontsize{10pt}{10pt}\selectfont #1}}

\newcounter{zrefn}%
\let\zbibitem\bibitem
\def\bibitem{\stepcounter{zrefn}%
  \ifnum\value{zrefn}=276\relax \par\linespread{1.02}\selectfont \fi
  \ifnum\value{zrefn}=322\relax \par\linespread{1.037}\selectfont \fi
  \ifnum\value{zrefn}=336\relax \newpage \linespread{0.985}\selectfont \fi
  \zbibitem}
\begin{document}
\nocite{%
valusis2021roadmap,%
li2023high-throughput,%
tian2026terahertz-review,%
IEEE_TTST-Petrov2016,%
wan2020terahertz,%
grachev2021optimised,%
kulya2019spatio,%
karpowicz2005comparison,%
wang2025coherent,%
kitaeva2008terahertz,%
you1993generation,%
budiarto1996high,%
nellen2020experimental,%
bespalov2008methods,%
chen2023plasma-based,%
koulouklidis2020observation,%
qi2017observation,%
bespalov2002lasing,%
gallop2023terahertz,%
mansourzadeh2023broadband,%
handa2025terahertz,%
liu2022optical,%
hajo2020reliable,%
dai2024algan,%
eissa2018a216-256,%
bozanic2019emerging,%
lu2022Integrated,%
hillger2018terahertz,%
deal2013thz,%
mueller2016optically,%
gao2023recent,%
yuan20193d,%
shi2019development,%
miyake2021amplitude,%
yuan2023600ghz,%
xiang2025hybrid,%
rungsawang2005electric,%
loffler2007continuos-wave,%
friederich2010hybrid,%
ravaro2013continuous-wave,%
hisatake2013continuous-wave,%
hisatake2014visualization,%
dulme2020ultra-low,%
artesani2023self-referenced,%
granger2024combining,%
tsiplakova2024overcoming,%
zhang2024time-domain-filtered,%
chan2008terahertz,%
shang2019terahertz,%
lu2020reflective,%
stantchev2020real-time,%
olivieri2023terahertz,%
lowry2025polarization-resolved,%
johnson2001enhanced,%
jyo2018accurate,%
wang2025phase,%
ndagijimana2025single-pixel,%
reyes2023characterization,%
song2017continuous-wave,%
mahon2006digital,%
saqueb2016phase,%
peng2019phaseless-pr,%
gan2021phaseless,%
hislop2009phase,%
zhao2019iterative,%
aharon2016detection,%
cooper2007submillimeter-wave,%
cristofani2014nondestructive,%
mostajeran2017a170,%
baccouche2017three-dimensional,%
baccouche2017application,%
chen2024a265ghz,%
liebermeister2021optoelectronic,%
yi2022ultra,%
lin2024subwavelength,%
morohashi2024generation,%
morohashi2025all-photonic,%
mohammadzadeh2023extreme,%
kim2013cw-thz,%
kapilevich2010330,%
ding2013thz,%
rakic2013swept-frequency,%
grzyb2016a210-270-ghz,%
wong2019computational,%
lee2015frequency,%
shen2020broadband,%
carre2022terahertz,%
kutas2025terahertz,%
nahata2002two-dimensional,%
murasawa2010generation,%
nagatsuma2011terahertz,%
huang2024terahertz_ellipsommetry,%
wang2011continuous-wave,%
foldesy2012terahertz,%
sun2013continuous,%
junkin2014phase,%
yamagiwa2019visualization,%
siemion2021terahertz,%
mrnka2024rapid,%
penketh2024real-time,%
ivaskeviciute-povilauskiene2024multi-frequency,%
lu2008interferometric,%
wang2010continuous-wave,%
giordano2018phase-sensitive,%
jokubauskis2019terahertz,%
cizas2025simultaneous,%
mezzapesa2013coherent,%
wienold2016real,%
xie2023realization,%
qi2023terahertz,%
kashyap2023coherent,%
but2023sub-terahertz,%
qi2024terahertz,%
mohun2024terahertz,%
silva2025subwavelength,%
agour2022shear,%
kirkove2024admm-inspired,%
tamminen2008indirect,%
ding2011continuous-wave,%
heimbeck2011terahertz,%
li2012research,%
hack2014terahertz,%
zolliker2015thz,%
locatelli2015real-time,%
heimbeck2015terahertz,%
hack2016comparison,%
valzania2017topography,%
huang2018continuous-wave,%
yamagiwa2018real,%
wang2019expanding,%
wang2020continuous-wave,%
gao2013realization,%
rong2014dragonfly,%
hu2016support-domain,%
huang2017continuous-wave,%
li2021resolution,%
cheng2023application,%
petrov2012thefeatures,%
junkin2013planar,%
hu2015research,%
li2016resolution,%
valzania2019coherent,%
petrov2020terahertz,%
xing2021improved,%
rong2021transport,%
chopard2022single-scan,%
xing2022enhanced,%
agour2022chocolate,%
tsiplakova2023algorithm,%
tsiplakova2023terahertz,%
li2024dual,%
radivon2024expanding,%
yan2025flyscan,%
valzania2018terahertz,%
wang2020multi-layered,%
rong2020continuous-wave,%
li2022subwavelength,%
xiang2022terahertz,%
wang2023high,%
xiang2024amplitude,%
shevkunov2014comparison,%
zuo2020transport,%
Gerchberg-Saxton1972,%
pedrini2005digital,%
almoro2006complete,%
dong2023phase,%
valzania2019thz,%
heimbeck2020terahertz,%
georges2022holography,%
choporova2022holography,%
headland2018tutorial,%
hu2013ultrathin,%
kuznetsov2015planar,%
zang2021metasurfaces,%
wang2022reconstructing,%
tan2022self-adaptive,%
meng2022modified,%
jin2023generalized,%
wu2025general,%
liu2025tunable,%
pedroni2024development,%
agour2022terahertz,%
wan2019terahertz,%
petrov2020terahertz-DH,%
tsiplakova2024multiple,%
xiang2024reconstructionpartiallyoccludedobjects,%
vanderzande2013felix,%
vinokurov2011free,%
choporova2015classical,%
richter2012terahertz,%
huang2017terahertz,%
jiang2019fabrication,%
shi2019application,%
kumar2025computational,%
li2012-experimental-resolution,%
xue2012continuous-wave,%
li2012experimental-concealed,%
li2014continuous-wave,%
huang2014experimental,%
hu2014research,%
rong2015terahertz,%
chen2015markov,%
huang2015application,%
huang2019continuous-wave,%
li2019sparsity,%
tang2020terahertz,%
wang2021continuous,%
zhang2022lensless,%
liu2025total,%
tian2026terahertz,%
tonouchi2007cutting-edge,%
mukherjee2008terahertz,%
shumyatsky2011terahertz,%
armstrong2012truth,%
safian2019review,%
delfanazari2020integrated,%
asada2021terahertz,%
han2014real-time,%
liu2017high-sensitivity,%
dyakonov1996detection,%
knap2002nonresonant,%
knap2002resonant,%
knap2004plasma,%
vitiello2012room-temperature,%
alhadi20121k-pixel,%
yuan2019300-GHz,%
naftaly2008simple,%
keeley2019detection,%
terroux2021nep,%
poglitsch2010photodetector,%
dufour2015review,%
wen2017photomechanical,%
holland2013scuba-2,%
day2003broadband,%
baselmans2017kilo-pixel,%
bueno2018ultrasensitive,%
luomahaara2021passive,%
timofeev2013submillimeter-wave,%
timofeev2017optical,%
echternach2022large,%
taino2006broadband,%
du2008terahertz,%
gou2015detection,%
bergeon2009flexible,%
simoens2018towards,%
kozacki2015angular,%
kozacki2016angular,%
deng2015continuous,%
hu2016fast,%
jansky1932directional,%
mangum2007on,%
goodman2007speckle,%
claus2017iterative,%
wagatsuma2020phase,%
mosso2015complex,%
katyba2023tunable,%
li2022stopdms,%
guo2024tunable,%
papazoglou2008in-line,%
abdollahpour2011four-dimensional,%
anderson1985new,%
fienup1982phase,%
zhang2007phase,%
falaggis2013accelerated,%
falaggis2014reduction,%
falaggis2015hybrid,%
buco2019enhanced,%
xu2022enhanced,%
xu2021enhancing,%
guo2018fast-converging,%
shen2018complex,%
rodrigo2010multi-stage,%
liu2015iterative,%
chen2021improving,%
sha2024multi,%
zhou2022fast,%
zhang2017adaptive,%
shen2018noise,%
huang2021multiplane,%
yeo2021super,%
wang2018phase,%
wei2018frequency,%
wen2022phase,%
jamal2020practical,%
guo2018method,%
guo2018adaptive,%
zhang2024robust,%
chang2021large-scale,%
zhang2020noise,%
shen2017two,%
petrov2010phase,%
petrov2011image,%
noom2014lensless,%
lingel2014benchmark,%
binamira2019accelerated,%
koenig2013wireless,%
bowen2013interferometric,%
bisognin2017ball,%
ren2021development,%
petrov2022design-I,%
petrov2022design-II,%
dai20243,%
grachev2021open-source,%
ben-atar2025amplitude,%
nagatsuma2016advances,%
sen2022nulti-kilometre,%
jiang2024terahertz,%
djordjevic2017oam-based,%
minoofar2022experimental,%
su2022receiver,%
willner2022high,%
petrov2020features,%
tsiplakova2021interference,%
tsiplakova2021investigation,%
krugener2019thz,%
zhang2020continuous-wave,%
wang2021terahertz,%
gezimati2023advances,%
jackson2011survey,%
doria2020alternative,%
gallerano2009phase-sensitive,%
yan2006research,%
lee2012detection,%
gowen2012terahertz,%
mathanker2013terahertz,%
ren2019state-of-the-art,%
ok2019large-scan-area,%
afsahhejri2019comprehensive,%
ok2014high-speed,%
jordens2008detection,%
greco2022studies,%
singh2023comparison,%
sun2014fast,%
zhang2008terahertz,%
li2024plasmonic,%
nillson2008through-the-wall,%
Guillet2014,%
jin2023continuous-wave-PR,%
ismagilov2022ghost,%
zanotto2020single,%
orlov2025single-pixel,%
wan2020terahertz-confocal,%
sephton2023revealing,%
silva2024detectorless1,%
su2023making,%
xiang2023depth,%
zhong2021dictionary,%
hung2024terahertz,%
li2023rapid,%
li2024all-optical%
}

\begin{CJK}{UTF8}{gbsn}
\maketitle

\section{Introduction}
\begingroup\tolerance=350 
THz imaging~\cite{valusis2021roadmap,li2023high-throughput,tian2026terahertz-review} has received intensive development in recent years, primarily utilizing the wave's amplitude (intensity) as the most prevalent parameter. Equally rich in information is the wave's phase, which enables a fundamentally different mode of imaging~\cite{IEEE_TTST-Petrov2016,wan2020terahertz}. It encodes the spatiotemporal structure of the wave: its rate of change in time defines the frequency, while its spatial gradient reveals local alterations in the wave vector caused by variations in the refractive index or object topography. This makes phase measurements uniquely suited for quantitative imaging of transparent and weakly absorbing dielectric objects, which often lack sufficient amplitude contrast. Furthermore, phase information serves as the basis for multidimensional techniques, such as those that incorporate polarization data to reveal anisotropy in structured materials~\cite{grachev2021optimised} and those that use spectral data for imaging vectorial and other complex-structured fields~\cite{kulya2019spatio}.\par\endgroup

\begin{figure*}[t!]
\centering
\includegraphics[width=0.99\linewidth]{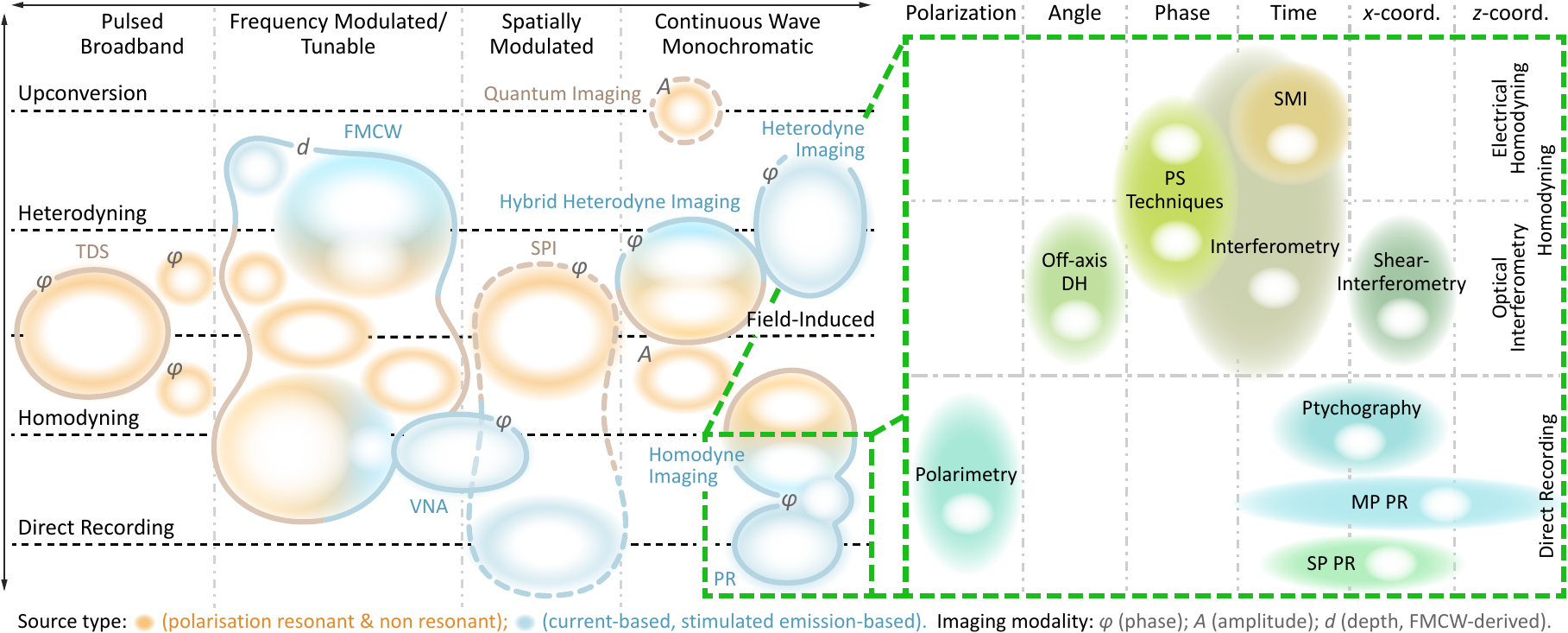}
  \begin{tikzpicture}[remember picture, overlay]

      \large
\draw (-16.4,6.5) node [below right=1.25mm, circle, inner sep=0.3mm, fill = none]{\textbf{\textsf{\normalsize{a}}}};
\draw (-7.0,6.2) node [below right=1.25mm, circle, inner sep=0.3mm, fill = none]{\textbf{\textsf{\normalsize{b}}}};
      \scriptsize
\draw (-9.38, 5.46) node [circle, inner sep=0.3mm, fill = none]{\citenum{kutas2025terahertz}};

\draw (-13.84, 4.86) node [circle, inner sep=0.3mm, fill = none]{\citenum{aharon2016detection}};

\draw (-12.72, 4.66) node [circle, inner sep=0.3mm, fill = none]{\citenum{cooper2007submillimeter-wave,cristofani2014nondestructive,mostajeran2017a170}};
\draw (-12.72, 4.31) node [circle, inner sep=0.3mm, fill = none]{\citenum{baccouche2017three-dimensional,baccouche2017application,chen2024a265ghz}};
\draw (-12.7, 3.87) node [circle, inner sep=0.3mm, fill = none]{\citenum{liebermeister2021optoelectronic,yi2022ultra}};

\draw (-8.03, 4.66) node [circle, inner sep=0.3mm, fill = none]{\citenum{yuan20193d}};
\draw (-8.03, 4.31) node [circle, inner sep=0.3mm, fill = none]{\citenum{shi2019development,miyake2021amplitude}};
\draw (-8.03, 3.96) node [circle, inner sep=0.3mm, fill = none]{\citenum{yuan2023600ghz,xiang2025hybrid}};

\draw (-14.59, 3.72) node [circle, inner sep=0.3mm, fill = none]{\citenum{rungsawang2005electric}};

\draw (-13.84, 3.72) node [circle, inner sep=0.3mm, fill = none]{\citenum{lin2024subwavelength}};

\draw (-9.35, 3.91) node [circle, inner sep=0.3mm, fill = none]{\citenum{loffler2007continuos-wave,friederich2010hybrid,ravaro2013continuous-wave}};
\draw (-9.35, 3.43) node [circle, inner sep=0.3mm, fill = none]{\citenum{hisatake2013continuous-wave,hisatake2014visualization,dulme2020ultra-low}};

  \draw (-15.59,3.29) node [circle, inner sep=0.3mm, fill = none]{\citenum{IEEE_TTST-Petrov2016,artesani2023self-referenced,granger2024combining}};
  \draw (-15.59,2.95) node [circle, inner sep=0.3mm, fill = none]{\citenum{tsiplakova2024overcoming,zhang2024time-domain-filtered}};

\draw (-13.28,3.12) node [circle, inner sep=0.3mm, fill = none]{\citenum{morohashi2024generation,morohashi2025all-photonic}};

\draw (-10.84,3.32) node [circle, inner sep=0.3mm, fill = none]{\citenum{chan2008terahertz,shang2019terahertz,lu2020reflective}};
\draw (-10.84,2.98) node [circle, inner sep=0.3mm, fill = none]{\citenum{stantchev2020real-time,olivieri2023terahertz,lowry2025polarization-resolved}};

\draw (-14.59,2.52) node [circle, inner sep=0.3mm, fill = none]{\citenum{johnson2001enhanced}};

\draw (-12.22,2.63) node [circle, inner sep=0.3mm, fill = none]{\citenum{mohammadzadeh2023extreme,kim2013cw-thz}};

  

\draw (-9.37,2.65) node [circle, inner sep=0.3mm, fill = none]{\citenum{nahata2002two-dimensional,murasawa2010generation}};   

\draw (-11.91,1.88) node [circle, inner sep=0.3mm, fill = none]{\citenum{jyo2018accurate,
wang2025phase}};

\draw (-13.47,2.24) node [circle, inner sep=0.3mm, fill = none]{\citenum{kapilevich2010330,ding2013thz}};

\draw (-13.47,1.90) node [circle, inner sep=0.3mm, fill = none]{\citenum{rakic2013swept-frequency,grzyb2016a210-270-ghz,wong2019computational}};

\draw (-13.47,1.56) node [circle, inner sep=0.3mm, fill = none]{\citenum{shen2020broadband,carre2022terahertz}};

\draw (-12.67,1.90) node [circle, inner sep=0.3mm, fill = none]{\citenum{lee2015frequency}};

\draw (-11.36,1.88) node [circle, inner sep=0.3mm, fill = none]{\citenum{ndagijimana2025single-pixel}};

\draw (-8.28,2.34) node [circle, inner sep=0.3mm, fill = none]{\citenum{reyes2023characterization,song2017continuous-wave}};

\draw (-8.31,1.75) node [circle, inner sep=0.3mm, fill = none]{\citenum{mahon2006digital}};

\draw (-10.84,0.91) node [circle, inner sep=0.3mm, fill = none]{\citenum{saqueb2016phase,peng2019phaseless-pr,gan2021phaseless}};

\draw (-8.31,0.90) node [circle, inner sep=0.3mm, fill = none]{\citenum{hislop2009phase}};

\draw (-7.92,1.38) node [circle, inner sep=0.3mm, fill = none]{\citenum{zhao2019iterative}};


\draw (-2.00,0.71) node [circle, inner sep=0.3mm, fill = none]{\citenum{hislop2009phase}};

\draw (-1.42,1.34) node [circle, inner sep=0.3mm, fill = none]{\citenum{petrov2012thefeatures}};

\draw (-2.33,2.01) node [circle, inner sep=0.3mm, fill = none]{\citenum{valzania2018terahertz}};

\draw (-1.86,3.30) node [circle, inner sep=0.3mm, fill = none]{\citenum{agour2022shear}};

\draw (-3.22,3.62) node [circle, inner sep=0.3mm, fill = none]{\citenum{lu2008interferometric}};

\draw (-3.02,5.13) node [circle, inner sep=0.3mm, fill = none]{\citenum{mezzapesa2013coherent}};

\draw (-4.24,4.10) node [circle, inner sep=0.3mm, fill = none]{\citenum{wang2011continuous-wave}};
\draw (-4.24,5.12) node [circle, inner sep=0.3mm, fill = none]{\citenum{foldesy2012terahertz}};

\draw (-5.28,3.28) node [circle, inner sep=0.3mm, fill = none]{\citenum{mahon2006digital}};

\draw (-6.42,1.24) node [circle, inner sep=0.3mm, fill = none]{\citenum{huang2024terahertz_ellipsommetry}};

\end{tikzpicture}
\caption{\textbf{Overview of THz phase-active imaging techniques.} Map of approaches according to the properties of THz radiation (horizontal axis) and main detection paradigms (vertical axis) (\textbf{a}); the main techniques discussed in the manuscript according to the primary physical parameter exploited for phase reconstruction (\textbf{b}). Image (\textbf{a}) groups the works into intuitive clusters based on established techniques (FMCW, heterodyne imaging, TDS- and VNA-based imaging, homodyne imaging, PR), and also highlights emerging methods such as quantum imaging and SPI
}
\label{fig:modalities}
\end{figure*}

Over the last two decades, THz imaging techniques have evolved far beyond the simplistic dichotomy of pulsed versus continuous-wave (CW) sources~\cite{karpowicz2005comparison}, incorporating a rich variety of tunable and modulated sources. To navigate this expanded landscape, we propose a structured, multi-dimensional framework for THz phase imaging and its directly related modalities, visualized in Fig.~\ref{fig:modalities}a. This map provides a systematic overview by distinguishing THz radiation properties along the horizontal axis and core detection approaches along the vertical axis. 
The horizontal axis classifies techniques by the operational properties of the THz radiation: Pulsed Broadband, Tunable / Frequency Modulated, Spatially Modulated, and Continuous-Wave / Monochromatic. 
The vertical axis details five principal detection paradigms, from top to bottom: Upconversion (step-up frequency conversion to the optical or near-infrared domain for detection with sensitive cameras); Heterodyning (mixing the THz signal with a local oscillator at a different frequency for down-conversion and phase-sensitive detection); Field-Induced (the description is given
\newpage\noindent
below); Homodyning (mixing the signal with a phase-locked local oscillator at the same frequency to recover the complex amplitude of the field); and Direct (power measurement without frequency conversion or external reference). The paradigm labeled Field-Induced refines the conventional term ``coherent detection''. While ``coherent detection'' broadly describes any phase-preserving system, it is routinely applied specifically to the field-induced mechanism. Yet it equally describes the physical principles of heterodyne and homodyne detection and, in particular, optical interferometry. To specify the underlying physical mechanism distinct from external field mixing, we introduce the more precise term field-induced coherent detection (shortened to Field-Induced on the diagram). It denotes detection where the THz electric field itself directly and coherently induces a measurable response in a sensor material via interaction with a synchronized optical probe. This intrinsic field-transduction mechanism is distinct from external field mixing (homodyne/heterodyne) but can form the front-end of hybrid systems. This fundamental mechanism, central to Time-Domain Spectroscopy (TDS) and related techniques, unites a variety of physical effects. The category theoretically encompasses six approaches reviewed by Wang et al.: electro-optic, photoconductive, liquid-based, acoustic, and fluorescence detection~\cite{wang2025coherent}. Their specific responses to the field can vary (e.g., linear or quadratic). To date, however, only electro-optic and photoconductive methods have found widespread application in phase imaging due to their sufficient sensitivity and maturity. 

In Fig.~\ref{fig:modalities}a individual imaging techniques are plotted as gradient-edged ellipses, positioned according to their typical source type (horizontal) and detection principle (vertical). Ellipses that cover a horizontal dashed line represent methods primarily aligned with one ``pure'' detection paradigm, while those positioned between lines indicate hybrid schemes blending two adjacent approaches. Their blurred boundaries reflect the hybrid and evolving nature of the techniques discussed. 

To provide a physical context for the sources within these categories, the  ellipses in Fig.~\ref{fig:modalities}a are color-coded. This coding is based on the fundamental generation mechanism, following the framework formalized by Kitaeva~\cite{kitaeva2008terahertz}. Optical sources (orange) encompass mechanisms of resonant and non-resonant modulation of material polarization. Electronic sources (blue) group mechanisms based on the temporal variation of free-charge current density and stimulated emission.

Optical sources are realized using distinct technologies. Resonant polarization modulation underlies photoconductive antennas~\cite{you1993generation,budiarto1996high}, uni-traveling carrier photodiodes~\cite{nellen2020experimental}, plasma-based generation in air~\cite{bespalov2008methods, chen2023plasma-based}, gases~\cite{koulouklidis2020observation}, and liquids~\cite{qi2017observation}, as well as semiconductor surface emission~\cite{bespalov2002lasing}. Non-resonant polarization modulation includes optical rectification in bulk~\cite{gallop2023terahertz,mansourzadeh2023broadband} and domain-engineered crystals~\cite{handa2025terahertz}, along with difference-frequency generation~\cite{liu2022optical}.

Electronic sources also span several key technologies, which can be broadly grouped into electronic solid-state sources, vacuum electron devices, and stimulated-emission sources. Current-density variation in solid-state sources is the basis for Gunn diodes (GD)~\cite{hajo2020reliable}, impact ionization avalanche transit time diodes (IMPATTD)~\cite{dai2024algan}, frequency multiplier chains (FMC)~\cite{eissa2018a216-256}, and oscillators~\cite{bozanic2019emerging} based on complementary metal-oxide-semiconductor (CMOS)~\cite{lu2022Integrated,hillger2018terahertz}, heterojunction bipolar transistor (HBT)~\cite{hillger2018terahertz}, and high electron mobility transistor (HEMT) \cite{deal2013thz} technologies. Vacuum electron devices, such as backward-wave oscillators (BWO) and free-electron lasers (FEL), rely on the modulation of free-electron currents. While FELs utilize stimulated emission, their fundamental mechanism of radiation generation places them conceptually close to this class.  Finally, the stimulated emission sources, which are the most widely used in imaging, are far infrared terahertz lasers (FIRL)~\cite{mueller2016optically} and quantum cascade lasers (QCL)~\cite{gao2023recent}. 

With the THz source categories established, we now describe the classification of phase-imaging approaches shown in Fig.~\ref{fig:modalities}a. The primary focus of this framework is on techniques that directly measure or computationally reconstruct the phase of the THz field (marked with the $\varphi$ term)~\cite{IEEE_TTST-Petrov2016,yuan20193d,shi2019development,miyake2021amplitude,yuan2023600ghz,xiang2025hybrid,rungsawang2005electric,loffler2007continuos-wave,friederich2010hybrid,ravaro2013continuous-wave,hisatake2013continuous-wave,hisatake2014visualization,dulme2020ultra-low,artesani2023self-referenced,granger2024combining,tsiplakova2024overcoming,zhang2024time-domain-filtered,chan2008terahertz,shang2019terahertz,lu2020reflective,stantchev2020real-time,olivieri2023terahertz,lowry2025polarization-resolved,johnson2001enhanced,jyo2018accurate,wang2025phase,ndagijimana2025single-pixel,reyes2023characterization,song2017continuous-wave,mahon2006digital,saqueb2016phase,peng2019phaseless-pr,gan2021phaseless,hislop2009phase,zhao2019iterative}, but it also encompasses  several related modalities that rely on phase indirectly. For instance, frequency-modulated continuous-wave (FMCW) methods~\cite{aharon2016detection,cooper2007submillimeter-wave,cristofani2014nondestructive,mostajeran2017a170,baccouche2017three-dimensional,baccouche2017application,chen2024a265ghz,liebermeister2021optoelectronic,yi2022ultra,lin2024subwavelength,morohashi2024generation,morohashi2025all-photonic,mohammadzadeh2023extreme,kim2013cw-thz,kapilevich2010330,ding2013thz,rakic2013swept-frequency,grzyb2016a210-270-ghz,wong2019computational,lee2015frequency,shen2020broadband,carre2022terahertz} derive depth information from the time-of-flight delay of a frequency-swept signal. This delay, in turn, is intrinsically linked to the phase of the detected signal. Furthermore, the map includes promising detection approaches (such as CW upconversion~\cite{kutas2025terahertz} and hybrid field-induced homodyne schemes~\cite{nahata2002two-dimensional,murasawa2010generation}) where, to date, only amplitude imaging has been experimentally demonstrated; however, phase-sensitive operation is theoretically feasible and anticipated in future developments. In Fig.~\ref{fig:modalities}a, these specific cases are annotated with symbols (`$d$' for depth, `$A$' for amplitude) to clarify their current operational mode.

From the full range of techniques, we focus on the subset enclosed by the green-dashed rectangle in Fig.~\ref{fig:modalities}a. It comprises systems based on electronic sources that employ either homodyne or direct detection. This subset is the most relevant for practical THz imaging and is further detailed in Fig.~\ref{fig:modalities}b. The structure of Fig.~\ref{fig:modalities}b  refines the classification along two independent axes. The vertical axis maintains the division between Homodyning and Direct Recording, while elaborating the homodyne branch into its Electrical and Optical Interferometry implementations, following established taxonomies~\cite{nagatsuma2011terahertz}.
The horizontal axis captures the primary physical parameter exploited for phase reconstruction. In some cases, this parameter directly encodes the phase through its variations --- for instance, in polarimetry~\cite{huang2024terahertz_ellipsommetry}, where the phase is embedded in the polarization state, or in phase-shifting (PS) techniques~\cite{wang2011continuous-wave,foldesy2012terahertz,sun2013continuous,junkin2014phase,yamagiwa2019visualization,siemion2021terahertz,mrnka2024rapid,penketh2024real-time,ivaskeviciute-povilauskiene2024multi-frequency}, where it is extracted from multiple recordings with known phase steps. The same applies to interferometry~\cite{lu2008interferometric,wang2010continuous-wave,giordano2018phase-sensitive,jokubauskis2019terahertz,cizas2025simultaneous}, including self-mixing interferometry (SMI)~\cite{mezzapesa2013coherent,wienold2016real,xie2023realization,qi2023terahertz,kashyap2023coherent,but2023sub-terahertz,qi2024terahertz,mohun2024terahertz,silva2025subwavelength} and shear interferometry~\cite{agour2022shear,kirkove2024admm-inspired}.

In other cases, the parameter provides the conditions for phase extraction. Off-axis digital holography (DH)~\cite{mahon2006digital,zhao2019iterative,kirkove2024admm-inspired,tamminen2008indirect,ding2011continuous-wave,heimbeck2011terahertz,li2012research,hack2014terahertz,zolliker2015thz,locatelli2015real-time,heimbeck2015terahertz,hack2016comparison,valzania2017topography,huang2018continuous-wave,yamagiwa2018real,wang2019expanding,wang2020continuous-wave}, for example, uses the beam angle to create a spatial carrier that enables phase retrieval via Fourier filtering. Phase retrieval (PR) methods, namely single plane (SP) PR~\cite{hislop2009phase,gao2013realization,rong2014dragonfly,hu2016support-domain,huang2017continuous-wave,li2021resolution,cheng2023application}, multiple plane (MP) PR~\cite{petrov2012thefeatures,junkin2013planar,hu2015research,li2016resolution,valzania2019coherent,petrov2020terahertz,xing2021improved,rong2021transport,chopard2022single-scan,xing2022enhanced,agour2022chocolate,tsiplakova2023algorithm,tsiplakova2023terahertz,li2024dual,radivon2024expanding,yan2025flyscan}, and ptychography~\cite{valzania2018terahertz,wang2020multi-layered,rong2020continuous-wave,li2022subwavelength,xiang2022terahertz,wang2023high}, are grouped under $x$-coordinate, as they all exploit spatial variations of the intensity or diffraction pattern to reconstruct the phase. They also appear under the time category, because they often rely on sequential acquisition. MP PR additionally occupies the $z$-coordinate, as it relies on propagation-distance variation, whereas ptychography is defined by lateral scanning.

\begin{figure*}[t!]
\centering
\begin{minipage}[h]{1\linewidth}
\begin{tikzpicture}
\node[anchor=north west,inner sep=0] at (0,0)
{\includegraphics[trim = 0cm 0cm 0cm 0cm, width = 0.98\textwidth]{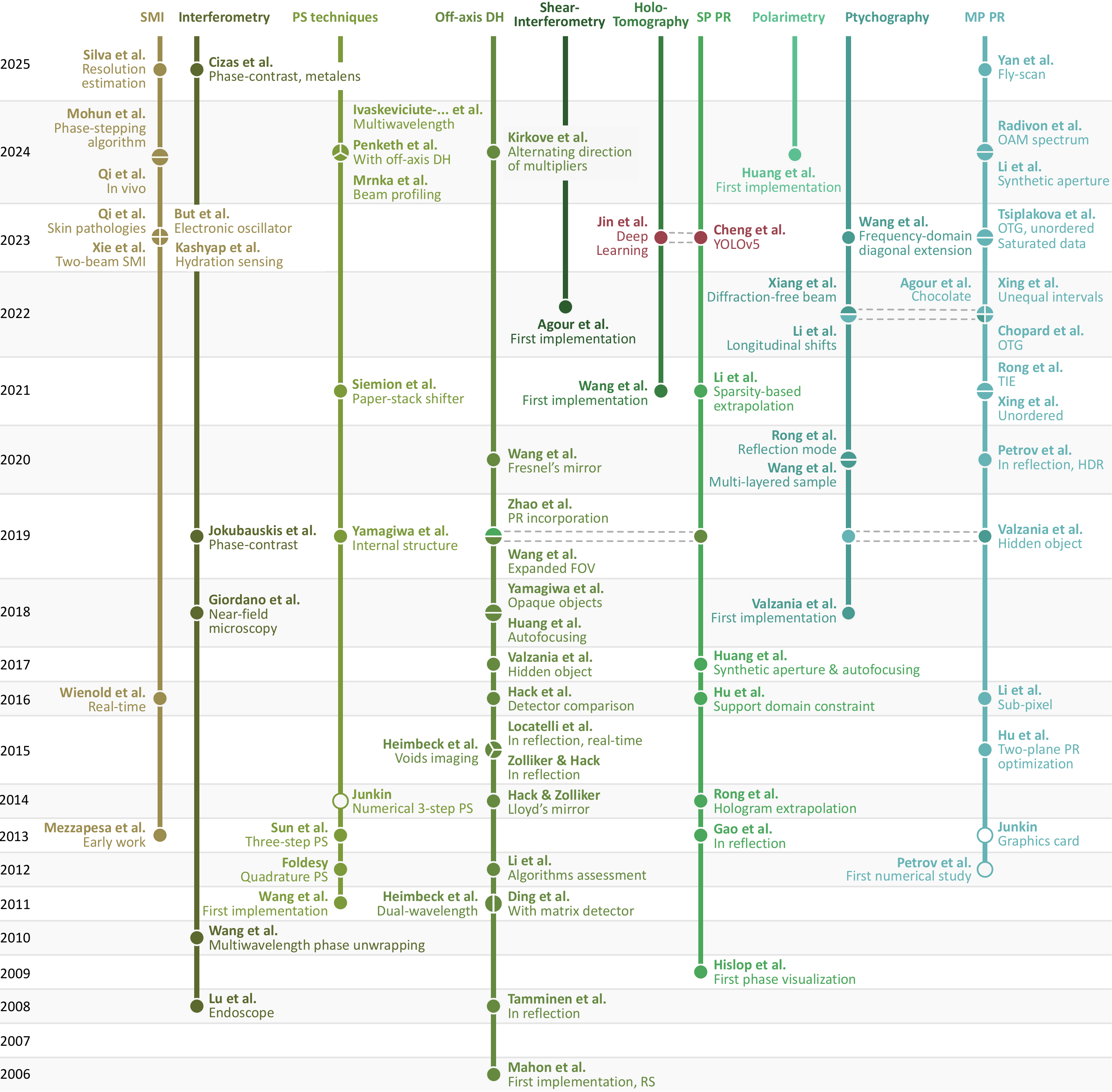}};

    \scriptsize
    \node [fill=none, inner sep=0.9pt] at (0.92,-12.32) {\citenum{mezzapesa2013coherent}};
    \node [fill=none, inner sep=0.9pt] at (0.99,-10.34) {\citenum{wienold2016real}};
    \node [fill=none, inner sep=0.9pt] at (1.06,-3.61) {\citenum{xie2023realization}};
    \node [fill=none, inner sep=0.9pt] at (4.02,-3.61) {\citenum{kashyap2023coherent}};
    \node [fill=none, inner sep=0.9pt] at (1.14,-3.12) {\citenum{qi2023terahertz}};
    \node [fill=none, inner sep=0.9pt] at (3.57,-3.12) {\citenum{but2023sub-terahertz}};
    \node [fill=none, inner sep=0.9pt] at (1.14,-2.54) {\citenum{qi2024terahertz}};
    \node [fill=none, inner sep=0.9pt] at (0.70,-1.65) {\citenum{mohun2024terahertz}};
    \node [fill=none, inner sep=0.9pt] at (0.92,-0.80) {\citenum{silva2025subwavelength}};

    \node [fill=none, inner sep=0.9pt] at (3.97,-14.59) {\citenum{lu2008interferometric}};
    \node [fill=none, inner sep=0.9pt] at (4.27,-13.60) {\citenum{wang2010continuous-wave}};
    \node [fill=none, inner sep=0.9pt] at (4.25,-9.19) {\citenum{giordano2018phase-sensitive}};
    \node [fill=none, inner sep=0.9pt] at (4.56,-7.97) {\citenum{jokubauskis2019terahertz}};
    \node [fill=none, inner sep=0.9pt] at (4.20,-0.90) {\citenum{cizas2025simultaneous}};  
    
    \node [fill=none, inner sep=0.9pt] at (3.54,-13.10) {\citenum{wang2011continuous-wave}};
    \node [fill=none, inner sep=0.9pt] at (3.89,-12.60) {\citenum{foldesy2012terahertz}};
    \node [fill=none, inner sep=0.9pt] at (3.73,-12.09) {\citenum{sun2013continuous}};
    \node [fill=none, inner sep=0.9pt] at (5.88,-11.60) {\citenum{junkin2014phase}};
    \node [fill=none, inner sep=0.9pt] at (6.71,-7.76) {\citenum{yamagiwa2019visualization}};
    \node [fill=none, inner sep=0.9pt] at (6.53,-5.61) {\citenum{siemion2021terahertz}};
    \node [fill=none, inner sep=0.9pt] at (6.40,-2.63) {\citenum{mrnka2024rapid}};
    \node [fill=none, inner sep=0.9pt] at (6.61,-2.12) {\citenum{penketh2024real-time}};
    \node [fill=none, inner sep=0.9pt] at (6.85,-1.83) {\citenum{ivaskeviciute-povilauskiene2024multi-frequency}};
    
    \node [fill=none, inner sep=0.9pt] at (8.70,-14.82) {\citenum{tamminen2008indirect}};
    \node [fill=none, inner sep=0.9pt] at (8.71,-15.60) {\citenum{mahon2006digital}};
    \node [fill=none, inner sep=0.9pt] at (5.31,-13.10) {\citenum{heimbeck2011terahertz}};
    \node [fill=none, inner sep=0.9pt] at (8.54,-13.10) {\citenum{ding2011continuous-wave}};
    \node [fill=none, inner sep=0.9pt] at (8.27,-12.58) {\citenum{li2012research}};
    \node [fill=none, inner sep=0.9pt] at (8.97,-11.61) {\citenum{hack2014terahertz}};
    \node [fill=none, inner sep=0.9pt] at (5.31,-10.87) {\citenum{heimbeck2015terahertz}};
    \node [fill=none, inner sep=0.9pt] at (8.98,-11.11) {\citenum{zolliker2015thz}};
    \node [fill=none, inner sep=0.9pt] at (8.88,-10.60) {\citenum{locatelli2015real-time}};
    \node [fill=none, inner sep=0.9pt] at (8.56,-10.10) {\citenum{hack2016comparison}};
    \node [fill=none, inner sep=0.9pt] at (8.87,-9.60) {\citenum{valzania2017topography}};
    \node [fill=none, inner sep=0.9pt] at (8.71,-9.10) {\citenum{huang2018continuous-wave}};
    \node [fill=none, inner sep=0.9pt] at (9.03,-8.60) {\citenum{yamagiwa2018real}};
    \node [fill=none, inner sep=0.9pt] at (8.65,-8.10) {\citenum{wang2019expanding}};
    \node [fill=none, inner sep=0.9pt] at (8.51,-7.36) {\citenum{zhao2019iterative}};
    \node [fill=none, inner sep=0.9pt] at (8.64,-6.63) {\citenum{wang2020continuous-wave}};
    \node [fill=none, inner sep=0.9pt] at (8.79,-2.00) {\citenum{kirkove2024admm-inspired}};
    
    \node [fill=none, inner sep=0.9pt] at (9.11,-4.74) {\citenum{agour2022shear}};
    
    \node [fill=none, inner sep=0.9pt] at (8.17,-5.64) {\citenum{wang2021continuous}};
    \node [fill=none, inner sep=0.9pt] at (8.72,-3.46) {\citenum{jin2023generalized}};
    
    \node [fill=none, inner sep=0.9pt] at (11.64,-14.10) {\citenum{hislop2009phase}};
    \node [fill=none, inner sep=0.9pt] at (11.50,-12.11) {\citenum{gao2013realization}};
    \node [fill=none, inner sep=0.9pt] at (11.60,-11.60) {\citenum{rong2014dragonfly}};
    \node [fill=none, inner sep=0.9pt] at (11.39,-10.11) {\citenum{hu2016support-domain}};
    \node [fill=none, inner sep=0.9pt] at (11.73,-9.58) {\citenum{huang2017continuous-wave}};
    \node [fill=none, inner sep=0.9pt] at (11.29,-5.51) {\citenum{li2021resolution}};
    \node [fill=none, inner sep=0.9pt] at (11.32,-3.58) {\citenum{cheng2023application}};
    
    \node [fill=none, inner sep=0.9pt] at (10.61,-2.52) {\citenum{huang2024terahertz_ellipsommetry}};
    
    \node [fill=none, inner sep=0.9pt] at (10.70,-8.82) {\citenum{valzania2018terahertz}};
    \node [fill=none, inner sep=0.9pt] at (10.93,-6.83) {\citenum{wang2020multi-layered}};
    \node [fill=none, inner sep=0.9pt] at (10.99,-6.36) {\citenum{rong2020continuous-wave}};
    \node [fill=none, inner sep=0.9pt] at (11.30,-4.84) {\citenum{li2022subwavelength}};
    \node [fill=none, inner sep=0.9pt] at (10.94,-4.13) {\citenum{xiang2022terahertz}};
    \node [fill=none, inner sep=0.9pt] at (13.77,-3.24) {\citenum{wang2023high}};
    
    \node [fill=none, inner sep=0.9pt] at (12.8,-12.60) {\citenum{petrov2012thefeatures}};
    \node [fill=none, inner sep=0.9pt] at (15.37,-12.08) {\citenum{junkin2013planar}};
    \node [fill=none, inner sep=0.9pt] at (15.54,-10.74) {\citenum{hu2015research}};
    \node [fill=none, inner sep=0.9pt] at (15.43,-10.09) {\citenum{li2016resolution}};
    \node [fill=none, inner sep=0.9pt] at (16.04,-7.73) {\citenum{valzania2019coherent}};
    \node [fill=none, inner sep=0.9pt] at (15.87,-6.58) {\citenum{petrov2020terahertz}};
    \node [fill=none, inner sep=0.9pt] at (15.68,-5.86) {\citenum{xing2021improved}};
    \node [fill=none, inner sep=0.9pt] at (15.75,-5.36) {\citenum{rong2021transport}};
    \node [fill=none, inner sep=0.9pt] at (15.17,-5.06) {\citenum{chopard2022single-scan}};
    \node [fill=none, inner sep=0.9pt] at (12.87,-4.13) {\citenum{agour2022chocolate}};
    \node [fill=none, inner sep=0.9pt] at (15.68,-4.13) {\citenum{xing2022enhanced}};
    \node [fill=none, inner sep=0.9pt] at (14.94,-3.83) {\citenum{tsiplakova2023algorithm,tsiplakova2023terahertz}};
    \node [fill=none, inner sep=0.9pt] at (15.44,-2.43) {\citenum{li2024dual}};
    \node [fill=none, inner sep=0.9pt] at (16.03,-1.83) {\citenum{radivon2024expanding}};
    \node [fill=none, inner sep=0.9pt] at (15.60,-0.88) {\citenum{yan2025flyscan}};

\end{tikzpicture}
\end{minipage}
\caption{\textbf{THz CW narrowband phase imaging evolution map.} Empty markers correspond to numerical studies~\cite{junkin2014phase,petrov2012thefeatures,junkin2013planar}; maroon markers denote works employing deep learning~\cite{cheng2023application,jin2023generalized}}
\label{fig:timeline}
\end{figure*}

Figure~\ref{fig:timeline} presents a detailed chronological map tracing the development of all THz phase imaging approaches listed above, which fall within the scope of this review.
The timeline starts in 2006 with the pioneering work of Mahon et al.~\cite{mahon2006digital}, who proposed an off-axis DH scheme for millimeter wavelengths. This was followed by an implementation in reflection mode, employing a reference wave with a spherical phase front~\cite{tamminen2008indirect}. With the subsequent use of matrix detectors, off-axis DH has proven to be the most suitable scheme for real-time imaging. 
In parallel, THz in-line Gabor's DH emerged. 
Unlike the off-axis scheme, in-line configuration eliminates the need for beam splitting and reference wave separation by employing a single-beam optical layout. This peculiarity results in the simplification of the experimental setup and a reduction in the emission power requirements of the radiation source employed~\cite{xiang2024amplitude}. This is particularly advantageous in the THz spectral range, where there is a notable scarcity of powerful coherent sources. However, in its basic implementation, in-line holography does not yield phase information, and therefore is not represented as a separate branch in Fig.~\ref{fig:timeline}. PR algorithms overcome this limitation by computationally reconstructing the full wavefront from intensity data, and additionally allow eliminating twin-image artifacts inherent to Gabor's in-line holography. This artifact arises when numerical reconstruction replicates the optical process of irradiating the hologram and generates a conjugate wave that distorts the object image. Beyond artifact suppression, PR further enhances imaging capabilities by optimizing the space-bandwidth product (SBP), enabling higher spatial resolutions than off-axis methods constrained by spatial carrier frequencies~\cite{shevkunov2014comparison}. These advantages have positioned PR as a prevalent direction of foundational research in THz phase imaging.

Over the years, various PR approaches, such as iterative and deterministic~\cite{zuo2020transport} have emerged. Deterministic methods allow the reconstructed image to be obtained directly from solving an equation set. On the other hand, iterative methods originate from the work of Gerchberg-Saxton~\cite{Gerchberg-Saxton1972} and involve successive approximations to converge toward a physical solution. Nowadays, these iterative approaches have seen significant advancements, which have also ensured their predominance in the THz frequency range. These techniques, in turn, can be classified as SP and MP, as shown in corresponding tracks in Fig.~\ref{fig:timeline}. SP PR algorithms were developed to process single in-line holograms and typically use support constraints to suppress the twin image and reconstruct the phase. To address the common issue of convergence to a local minimum, a set of intensity distributions is registered at varying distances from the object in MP. The well-established MP PR method, which implements this approach, is the Single-Beam Multiple-Intensity Reconstruction (SBMIR)~\cite{pedrini2005digital,almoro2006complete}. As seen in Fig.~\ref{fig:timeline}, it is specifically the MP PR branch of THz phase imaging that has experienced the most significant development over the past five years. The MP PR field expanded further in 2018 with the introduction of THz ptychography, a scanning-based technique that combines redundant diffraction measurements with overlapping illumination spots and excels at imaging large areas with high spatial resolutions.

In the interest of brevity, we do not discuss the remaining tracks of the timeline in detail. Nevertheless, they are all represented in Fig.~\ref{fig:timeline} and are self-explanatory. The timeline also includes the tomography direction (first demonstrated in 2021), which can, in principle, use phase reconstruction from any method to recover the 3-dimensional refractive index distribution. In addition, deep‑learning approaches are now being integrated into THz phase imaging and are marked with maroon bullets on the timeline, having undergone intensive development in recent years~\cite{dong2023phase}.

Let us now examine the current state of the research field. Recently, several reviews have been devoted to THz phase imaging~\cite{wan2020terahertz,valzania2019thz}, THz imaging~\cite{li2023high-throughput}, and holography~\cite{heimbeck2020terahertz,georges2022holography,choporova2022holography}. However, so far, there has been a lack of comprehensive reviews that evaluated the performance of MP PR algorithms under consistent experimental conditions to ensure reproducible and traceable outcomes. This paper represents a detailed review for a broad audience, ensuring a fast start in THz phase imaging, which covers existing gaps in the literature by providing a thorough evaluation of hardware specifications and experimental performance exploration of iterative PR algorithms for applications within the THz frequency range. We provide an overview of the critical components and key factors required to be taken into account during practical measurements for implementations of MP PR in the THz frequency range. Through a combination of theoretical analysis and practical examples, we offer a comprehensive appraisal of the performance of various detectors and sources, data acquisition modes and time, and setup configurations, as well as an in-depth comparison of iterative phase retrieval algorithms that use multiple plane intensity measurements. The main focus in our consideration will be on the THz MP PR algorithms, but we will also briefly consider the other relevant solutions, like ptychography or promising algorithms, initially developed for the visible range, but which inclusion seriously enhances the imaging. 

Finally, it should be noted that in this study, we focus exclusively on the applications of THz MP PR that imply analog-to-digital information conversion through the experimental recording of intensities followed by numerical phase reconstruction. This is distinct from a separate research direction where PR algorithms are used to synthesize diffractive optical elements~\cite{headland2018tutorial}, 
metasurfaces~\cite{headland2018tutorial,hu2013ultrathin,kuznetsov2015planar,zang2021metasurfaces,wang2022reconstructing,tan2022self-adaptive,meng2022modified,jin2023generalized,wu2025general,liu2025tunable}, and multiplexers~\cite{pedroni2024development} which are designed for the digital-to-analog output of computer-generated patterns.

\section{Hardware}
\subsection{Sources and detectors for THz phase imaging}

\jhlpadfigure{0pt} 
\begin{figure}[!t]
\centering
\setlength{\abovecaptionskip}{0pt}
\vspace*{1pt}
\makebox[\linewidth][c]{\includegraphics[width=188.0pt]{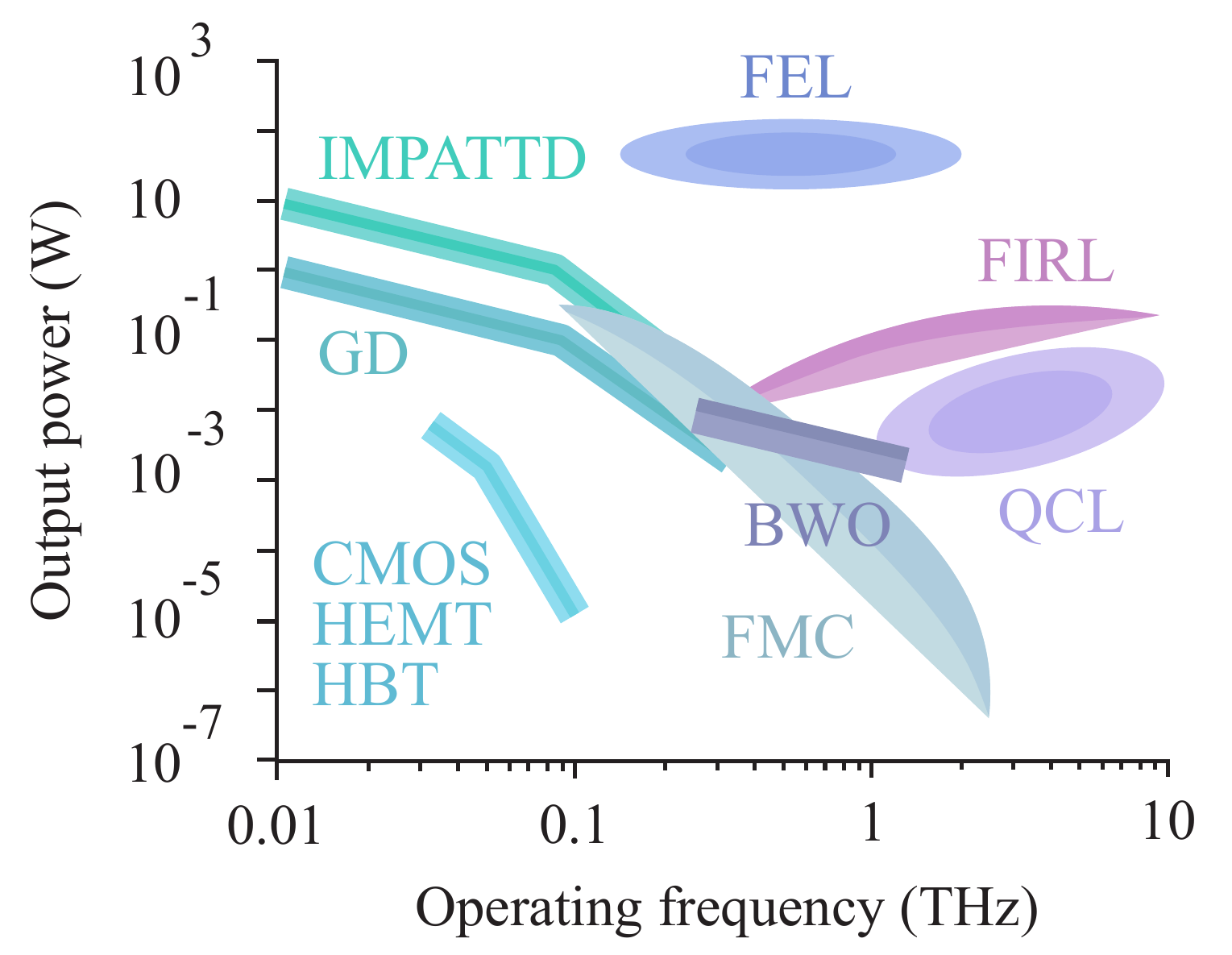}\begin{tikzpicture}[remember picture, overlay, x=0.9165cm, y=0.9165cm]
      \node at (-6.759,5.490){\jhlpanellabel{a}};
\end{tikzpicture}\hspace*{23.6pt}}  
\par\nointerlineskip\vspace{20pt}
\makebox[\linewidth][c]{\includegraphics[width=188.0pt]{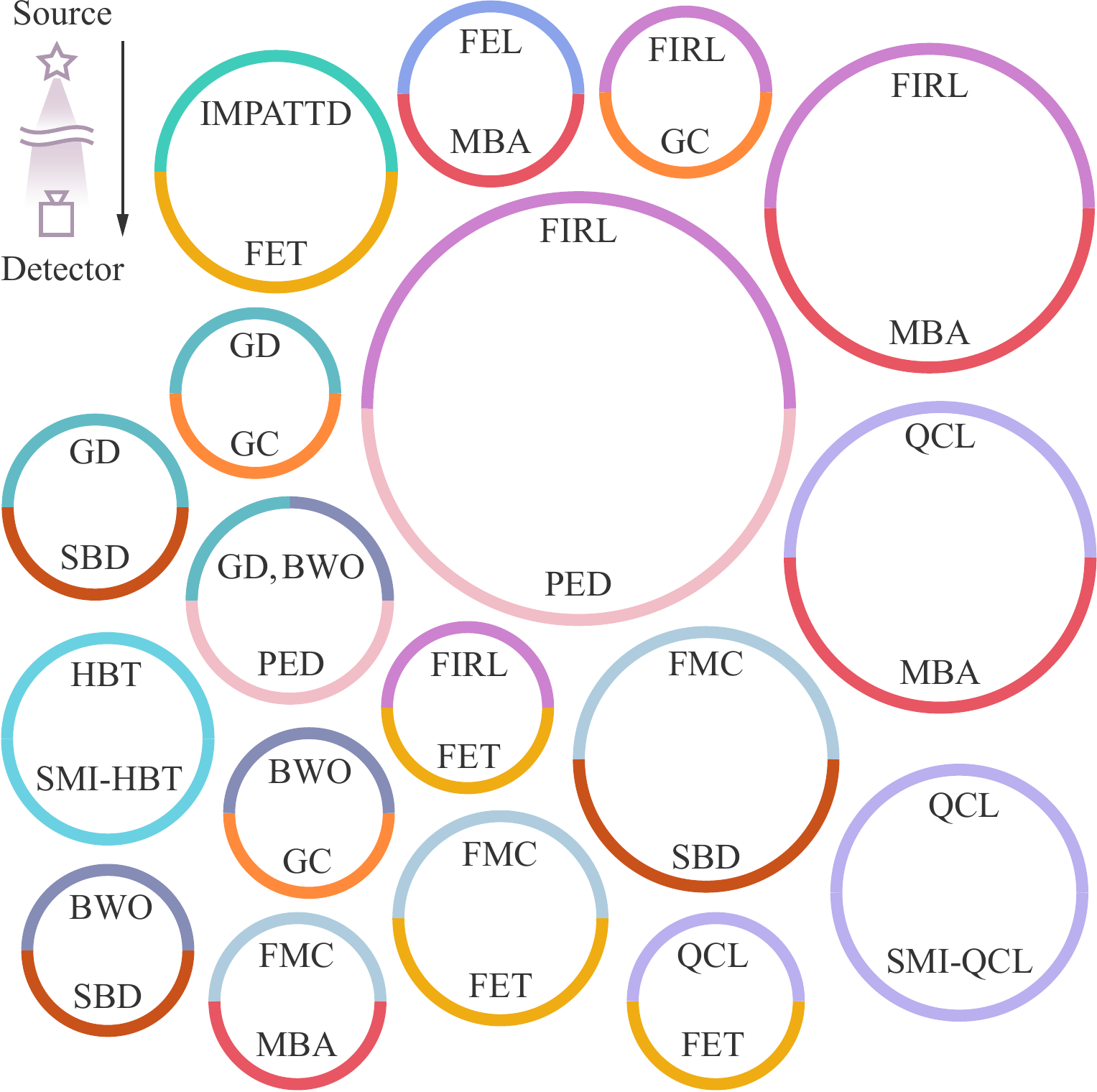}\begin{tikzpicture}[remember picture, overlay, x=0.9165cm, y=0.9165cm]
\large
\node at (-7.211,7.578){\jhlpanellabel{b}};
\node [fill=white, inner sep=0.6pt] at (-6.796,7.124) {\rmfamily\fontsize{7pt}{8.4pt}\selectfont Source};
\node [fill=white, inner sep=0.6pt] at (-6.798,5.451) {\rmfamily\fontsize{7pt}{8.4pt}\selectfont Detector};
\scriptsize
        \node at (-2.606,2.528){\refnum{huang2024terahertz_ellipsommetry,heimbeck2011terahertz}};
         \node at (-2.606,2.178){\refnum{heimbeck2015terahertz,gao2013realization,petrov2020terahertz}};
          \node at (-2.606,1.828){\refnum{tsiplakova2023terahertz,petrov2020terahertz-DH,tsiplakova2024multiple}};
        \node at (-1.116,6.348){\refnum{zhao2019iterative,kirkove2024admm-inspired,zolliker2015thz}};
        \node at (-1.116,5.998){\refnum{hack2016comparison,valzania2017topography,li2021resolution,valzania2019coherent}};
        \node at (-1.116,5.648){\refnum{yan2025flyscan, valzania2018terahertz, rong2020continuous-wave}};
        \node at (-1.116,5.298){\refnum{li2022subwavelength,li2019sparsity,tang2020terahertz}};
        \node at (-1.056,4.048){\refnum{yamagiwa2019visualization,hack2014terahertz,locatelli2015real-time}};
        \node at (-1.056,3.708){\refnum{yamagiwa2018real,huang2017continuous-wave,chopard2022single-scan}};
        \node at (-1.056,3.378){\refnum{tsiplakova2023algorithm,richter2012terahertz,huang2017terahertz}};
        \node at (-1.056,3.038){\refnum{jiang2019fabrication,shi2019application,kumar2025computational}};
        \node at (-3.456,5.398){\refnum{ding2011continuous-wave, li2012research, hack2016comparison, huang2018continuous-wave}};
        \node at (-3.456,5.048){\refnum{wang2019expanding,wang2020continuous-wave,rong2014dragonfly,hu2016support-domain,cheng2023application}};
        \node at (-3.456,4.698){\refnum{hu2015research,li2016resolution,rong2021transport,wang2020multi-layered,wang2023high}};
        \node at (-3.456,4.348){\refnum{li2012-experimental-resolution,xue2012continuous-wave,li2012experimental-concealed,li2014continuous-wave,huang2014experimental}};
        \node at (-3.456,3.998){\refnum{hu2014research,rong2015terahertz,chen2015markov,huang2015application,huang2019continuous-wave}};
        \node at (-3.456,3.648){\refnum{wang2021continuous,zhang2022lensless,liu2025total,tian2026terahertz}};
        \node at (-6.546,0.928){\refnum{hislop2009phase}};
        \node at (-5.256,1.828){\refnum{radivon2024expanding}};
        \node at (-3.966,1.288){\refnum{foldesy2012terahertz,xiang2024amplitude}};
        \node at (-3.966,0.968){\refnum{wan2019terahertz,xiang2024reconstructionpartiallyoccludedobjects}};
        \node at (-5.456,6.148){\refnum{penketh2024real-time,agour2022shear}};
        \node at (-5.456,5.848){\refnum{agour2022chocolate,agour2022terahertz}};
        \node at (-4.026,6.618){\refnum{li2024dual,choporova2015classical}};
        \node at (-0.926,1.528){\refnum{wienold2016real, qi2023terahertz, kashyap2023coherent}};
        \node at (-0.926,1.178){\refnum{qi2024terahertz,mohun2024terahertz,silva2025subwavelength}};
        \node at (-4.176,2.528){\refnum{ivaskeviciute-povilauskiene2024multi-frequency}};
        \node at (-5.306,0.608){\refnum{siemion2021terahertz}};
        \node at (-2.556,0.588){\refnum{giordano2018phase-sensitive}};
        \node at (-6.636,3.878){\refnum{sun2013continuous,xiang2022terahertz}};
        \node at (-5.576,4.598){\refnum{lu2008interferometric}};
        \node at (-6.586,2.428){\refnum{but2023sub-terahertz}};
        \node at (-5.346,3.148){\refnum{wang2010continuous-wave}};
        \node at (-2.726,6.598){\refnum{wang2011continuous-wave}};
\end{tikzpicture}}
\par\nointerlineskip\vspace{32pt} 
\makebox[\linewidth][c]{\includegraphics[width=188.0pt]{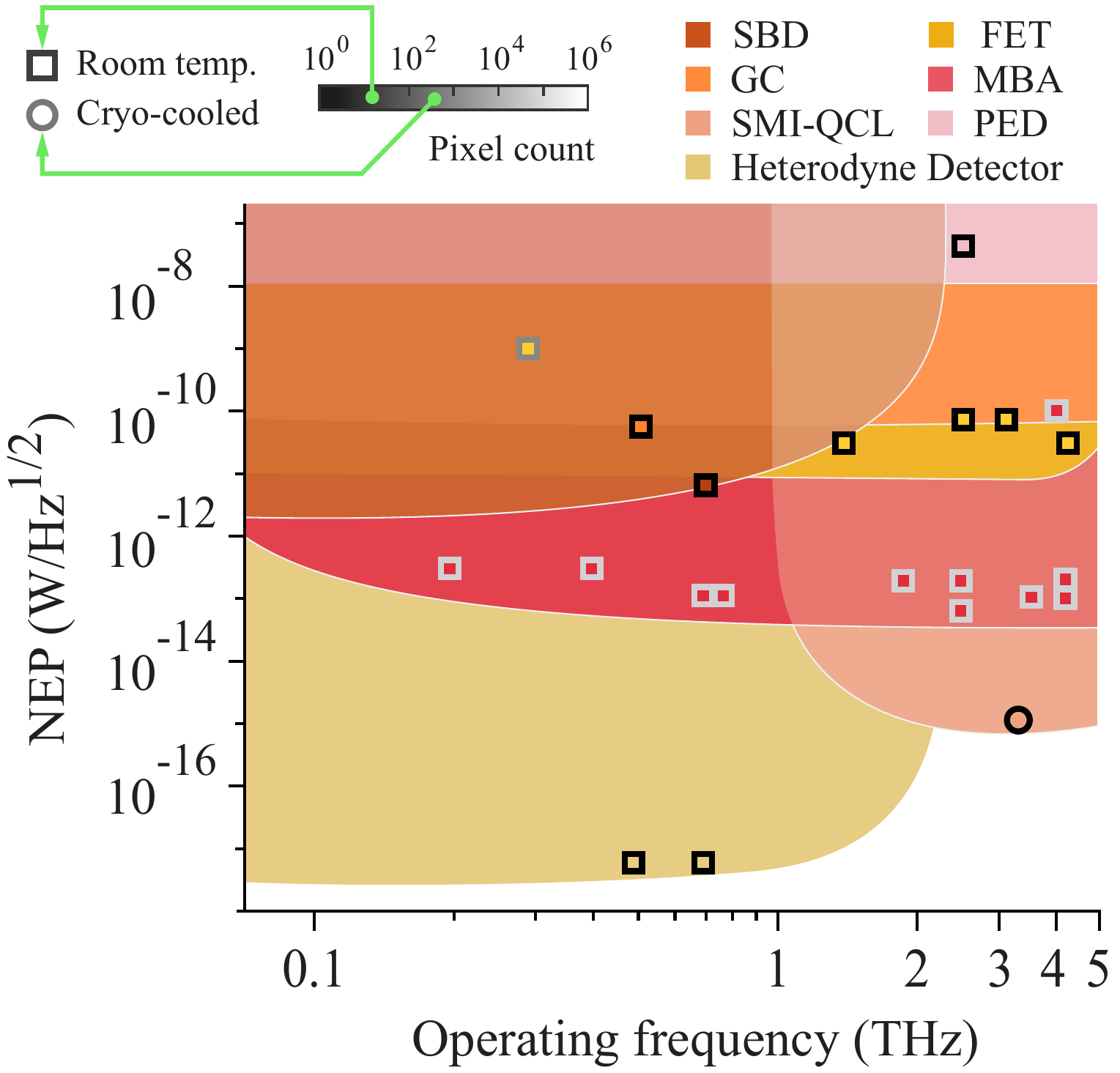}\begin{tikzpicture}[remember picture, overlay, x=0.9165cm, y=0.9165cm]
    \large
    \node at (-7.211,7.100){\jhlpanellabel{c}};  
    \scriptsize
    \node [fill=white, inner sep=0.9pt] at (-0.999,2.368) {\kern-2.7pt\citenum{keeley2019detection}};
    \node [fill=white, inner sep=0.9pt] at (-2.908,1.582) {\kern-2.7pt\citenum{heimbeck2015terahertz}};
    \node [fill=white, inner sep=0.9pt] at (-4.309,3.520) {\kern-2.7pt\citenum{terroux2021nep}};
    \node [fill=white, inner sep=0.9pt] at (-3.365,3.520) {\kern-2.7pt\citenum{terroux2021nep}};
    \node [fill=white, inner sep=0.9pt] at (-2.620,3.351) {\kern-2.7pt\citenum{terroux2021nep}};
    \node [fill=white, inner sep=0.9pt] at (-1.477,3.451) {\kern-2.7pt\citenum{terroux2021nep}};
    \node [fill=white, inner sep=0.9pt] at (-0.980,3.451) {\kern-2.7pt\citenum{terroux2021nep}};
    \node [fill=white, inner sep=0.9pt] at (-0.184,2.795) {\kern-2.7pt\citenum{terroux2021nep}};
    \node [fill=white, inner sep=0.9pt] at (-0.681,2.795) {\kern-2.7pt\citenum{kumar2025computational}};
    \node [fill=white, inner sep=0.9pt] at (-1.178,2.725) {\kern-2.7pt\citenum{dufour2015review}};
    \node [fill=white, inner sep=0.9pt] at (-0.433,3.451) {\kern-2.7pt\citenum{dufour2015review}};
    \node [fill=white, inner sep=0.9pt] at (-2.620,4.067) {\kern-2.7pt\citenum{heimbeck2011terahertz}};
    \node [fill=white, inner sep=0.9pt] at (-3.067,4.445) {\kern-2.7pt\citenum{naftaly2008simple}};
    \node [fill=white, inner sep=0.9pt] at (-3.817,4.942) {\kern-2.7pt\citenum{mrnka2024rapid}};
    \node [fill=white, inner sep=0.9pt] at (-1.775,4.316) {\kern-2.7pt\citenum{ivaskeviciute-povilauskiene2024multi-frequency}};
    \node [fill=white, inner sep=0.9pt] at (-0.880,4.465) {\kern-2.7pt\citenum{ivaskeviciute-povilauskiene2024multi-frequency}};
    \node [fill=white, inner sep=0.9pt] at (-0.433,3.819) {\kern-2.7pt\citenum{ivaskeviciute-povilauskiene2024multi-frequency}};
    \node [fill=white, inner sep=0.9pt] at (-0.403,4.514) {\kern-2.7pt\citenum{hack2016comparison}};
    \node [fill=white, inner sep=0.9pt] at (-0.632,5.359) {\kern-2.7pt\citenum{huang2019continuous-wave}};
\end{tikzpicture}}
\par\nointerlineskip\vspace{6pt}
    \caption{\textbf{THz sources and detectors for phase imaging.} Emission power (\textbf{a}); source-detector combinations (\textbf{b}); sensitivity of THz detectors across frequencies (\textbf{c}) 
    }
   \label{fig:sources-detectors}
\end{figure}

This subsection reviews the hardware for THz phase imaging systems based on electronic sources that employ either homodyne or direct detection schemes --- these systems are the primary subject of this work. It covers both THz sources and detectors, presenting a comparative analysis of their power and sensitivity characteristics across the THz spectrum (Fig.~\ref{fig:sources-detectors}a, c). Furthermore, it examines effective source-detector combinations found in literature (Fig.~\ref{fig:sources-detectors}b). Each of these components is discussed in detail below.

THz emitters used in the phase-imaging demonstrations covered by this review can be divided into three broad categories: electronic solid-state sources, vacuum electron devices, and laser-based systems. A significant number of imaging demonstrations utilize solid-state sources that include diode-based emitters such as GD~\cite{sun2013continuous,lu2008interferometric,wang2010continuous-wave,xiang2022terahertz} and IMPATTD~\cite{penketh2024real-time,agour2022shear,agour2022chocolate,agour2022terahertz}, alongside transistor-based oscillators implemented in CMOS~\cite{cizas2025simultaneous} and HEMT technologies, as well as HBT-based designs \textcolor{red}~\cite{but2023sub-terahertz}. Another group of techniques relies on FMC~\cite{huang2024terahertz_ellipsommetry, foldesy2012terahertz, siemion2021terahertz, jokubauskis2019terahertz, heimbeck2011terahertz, heimbeck2015terahertz, gao2013realization, petrov2020terahertz, tsiplakova2023terahertz, xiang2024amplitude, wan2019terahertz, petrov2020terahertz-DH, tsiplakova2024multiple, xiang2024reconstructionpartiallyoccludedobjects}, which are driven by various oscillators, including Gunn oscillators~\cite{huang2024terahertz_ellipsommetry,gao2013realization,petrov2020terahertz,tsiplakova2023terahertz,petrov2020terahertz-DH,tsiplakova2024multiple}, yttrium iron garnet tuned oscillators~\cite{heimbeck2011terahertz,heimbeck2015terahertz}, and Schottky diodes~\cite{siemion2021terahertz}. In this review, any system employing frequency multipliers, irrespective of its primary oscillator, is classified as FMC-based, while multiplier-free sources are discussed in the corresponding non-FMC categories. Another class of demonstrated systems is based on vacuum electron devices, namely BWO~\cite{hislop2009phase,wang2010continuous-wave,radivon2024expanding} and FEL~\cite{li2024dual,vanderzande2013felix,vinokurov2011free,choporova2015classical}. Finally, among laser sources, a substantial number of imaging implementations are based on QCL~\cite{yamagiwa2019visualization, giordano2018phase-sensitive, xie2023realization, qi2023terahertz, kashyap2023coherent, qi2024terahertz, mohun2024terahertz, silva2025subwavelength, hack2014terahertz, locatelli2015real-time, yamagiwa2018real, huang2017continuous-wave, chopard2022single-scan, tsiplakova2023algorithm, richter2012terahertz, huang2017terahertz, jiang2019fabrication, shi2019application,kumar2025computational} and FIRL~\cite{wang2011continuous-wave, ding2011continuous-wave, li2012research, zolliker2015thz, rong2014dragonfly, hu2016support-domain, hu2015research, li2012-experimental-resolution, xue2012continuous-wave, li2012experimental-concealed, li2014continuous-wave, huang2014experimental, hu2014research, rong2015terahertz, chen2015markov, huang2015application,zhao2019iterative, hack2016comparison, valzania2017topography, huang2018continuous-wave, wang2019expanding, wang2020continuous-wave, li2021resolution, li2016resolution, valzania2019coherent, rong2021transport, valzania2018terahertz, wang2020multi-layered, rong2020continuous-wave, li2022subwavelength, huang2019continuous-wave, li2019sparsity, tang2020terahertz, wang2021continuous, zhang2022lensless,ivaskeviciute-povilauskiene2024multi-frequency, kirkove2024admm-inspired, cheng2023application, yan2025flyscan, wang2023high, liu2025total, tian2026terahertz}.
The variation of the output power of these THz sources as a function of the operational frequency range is illustrated in Fig.~\ref{fig:sources-detectors}a, in a well-known graph~\cite{tonouchi2007cutting-edge,mukherjee2008terahertz,shumyatsky2011terahertz,armstrong2012truth,safian2019review,delfanazari2020integrated,asada2021terahertz}.

Quadratic THz detectors are another fundamental component of phase imaging systems. In Fig.~\ref{fig:sources-detectors}c we compare various THz detectors using parameters of SBP and noise equivalent power (NEP), which is defined as the number of resolvable pixels in a captured image and the minimum detectable power (MDP) per square root bandwidth that results in a signal-to-noise ratio (SNR) of unity, respectively. Low-NEP THz detectors are essential for accurate phase retrieval, as they effectively distinguish signal from noise, thereby ensuring robust and reliable reconstructions. A high SBP is equally critical, enabling high-resolution imaging across a large FOV and providing the dense sampling required to prevent aliasing and loss of detail.

In the context of single-pixel and 1-dimensional line sensors, Schottky-barrier diodes (SBD)~\cite{hislop2009phase, sun2013continuous, heimbeck2011terahertz, heimbeck2015terahertz, gao2013realization, petrov2020terahertz, xiang2022terahertz, petrov2020terahertz-DH,huang2024terahertz_ellipsommetry,tsiplakova2023terahertz,tsiplakova2024multiple} could detect THz radiation by exploiting the fast switching speed at semiconductor/metal junctions. They offer NEP up to $10^{-12}$ W/$\sqrt{\text{Hz}}$.
Their compact size and room temperature operation offer practical advantages, although their limited dynamic range and high dark current are notable challenges~\cite{han2014real-time,liu2017high-sensitivity}. For comparison, in ref.\,\cite{heimbeck2015terahertz} off-axis DH was performed using both an SBD and a heterodyne receiver. Despite not being the standard choice for DH, the heterodyne receiver achieved a superior NEP of $\sim$$10^{-17}$ W/$\sqrt{\text{Hz}}$, outperforming its square-law counterparts, as shown in Fig.~\ref{fig:sources-detectors}c.

Other common detectors, such as field-effect transistors (FETs)~\cite{foldesy2012terahertz, penketh2024real-time, ivaskeviciute-povilauskiene2024multi-frequency, giordano2018phase-sensitive, agour2022shear, agour2022chocolate, xiang2024amplitude, agour2022terahertz, wan2019terahertz, xiang2024reconstructionpartiallyoccludedobjects}, provide THz detection by using the stimulation of plasma waves in the transistor channel, which, via a nonlinear rectification process, produces a constant voltage across the transistor junctions~\cite{dyakonov1996detection,knap2002nonresonant,knap2002resonant,knap2004plasma,vitiello2012room-temperature,alhadi20121k-pixel}. Although FETs often work in conjunction with CMOS technology, they are the key component in the detection mechanism. 
These detectors operate at lower THz frequencies and offer higher NEP (> $10^{-11}$ W/$\sqrt{\text{Hz}}$), compared to SBD. The SBP of FET-based detectors ranges from 1 (single-pixel)~\cite{ivaskeviciute-povilauskiene2024multi-frequency} to $10^3$~\cite{mrnka2024rapid} for small arrays within the operational frequency range of 0.1--10 THz. FET sensors 
(including those operating in the heterodyne mode~\cite{yuan20193d,yuan2019300-GHz}) offer excellent room-temperature performance, scalability, and compatibility with CMOS technology
that could excel with high imaging speeds and fast response times. However, non-uniformity and cross-talk in large arrays can significantly impact detector performance. Moreover, their expensive fabrication processes present additional hurdles to make these detectors the common choice for THz phase imaging modalities. In addition to FETs, gate-free 2-dimensional electron gas detectors have also been used for THz imaging~\cite{jokubauskis2019terahertz}. These devices share the same material basis as FETs but rely on non-uniform electron heating rather than plasma waves.

Golay cell (GC)~\cite{wang2011continuous-wave, lu2008interferometric, radivon2024expanding, naftaly2008simple} is another room-temperature single-pixel detector that operates across a broad frequency range by transducing THz absorption into gas thermal expansion. Despite its relatively slow response time (tens of milliseconds), it provides a flat spectral response with a typical NEP of $\sim 10^{-10}$ W/$\sqrt{\text{Hz}}$.

THz SMI represents an unconventional 0-dimensional detection technique where the source serves a dual role as both emitter and detector. In this approach, QCLs are often used as highly sensitive detectors due to their narrow linewidth and tunability~\cite{wienold2016real,qi2023terahertz,kashyap2023coherent,qi2024terahertz,mohun2024terahertz,silva2025subwavelength}. The low NEP of QCLs, on the order of $10^{-15}-10^{-12}$ W/$\sqrt{\text{Hz}}$~\cite{keeley2019detection}, allows detecting weak signals, making them ideal for high-precision sensing in this feedback technique.

Other dominant detectors are recognized as micro\-bolometers (MBA)~\cite{zhao2019iterative, yamagiwa2019visualization, hack2014terahertz, zolliker2015thz, locatelli2015real-time, hack2016comparison, valzania2017topography, yamagiwa2018real, huang2017continuous-wave, valzania2019coherent, valzania2018terahertz, choporova2015classical, richter2012terahertz, huang2017terahertz, jiang2019fabrication, li2019sparsity,siemion2021terahertz, kirkove2024admm-inspired, li2021resolution, chopard2022single-scan, tsiplakova2023algorithm, li2024dual, yan2025flyscan, rong2020continuous-wave, li2022subwavelength, shi2019application, kumar2025computational, tang2020terahertz}, which offer 2-dimen-\\sional arrays and represent impactful technology in THz detection. These detectors operate by converting the temperature change induced by the THz radiation received into a change in conductivity of materials such as amorphous silicon and vanadium oxide (VO$_\text{x}$). The large 2-dimensional array size provides NEP levels down to $10^{-13}$ W/$\sqrt{\text{Hz}}$, SBP greater than 10$^6$ and facilitates video-rate imaging, compatible with integrated circuits at room or low temperatures
~\cite{hack2016comparison,terroux2021nep}. Despite their ease of integration, MBAs have a slow response time and relatively low responsivity~\cite{hack2016comparison,terroux2021nep,poglitsch2010photodetector,dufour2015review}.
Other than MBAs, pyroelectric-based detectors (PEDs) \cite{wang2010continuous-wave, ding2011continuous-wave, li2012research, hack2016comparison, huang2018continuous-wave, rong2014dragonfly, hu2016support-domain, hu2015research, li2016resolution, li2012-experimental-resolution, xue2012continuous-wave, li2012experimental-concealed, li2014continuous-wave, huang2014experimental, hu2014research, rong2015terahertz, chen2015markov, huang2015application,wang2019expanding,wang2020continuous-wave,cheng2023application,rong2021transport,wang2020multi-layered,wang2023high,huang2019continuous-wave,wang2021continuous,zhang2022lensless,liu2025total,tian2026terahertz} have emerged as a potential option that utilizes temperature-induced polarization changes in pyroelectric crystals. They offer a relatively greater NEP of $10^{-8}$ W/$\sqrt{\text{Hz}}$ and SBP ranging from $10^3 - 10^5$ within the 0.1 -- 10 THz frequency range. Despite the mechanical simplicity and room temperature operation of pyroelectric detectors, their relatively slow response time poses a significant challenge~\cite{wen2017photomechanical}.

\begin{figure*}[ht]
\vspace{-5mm}
\begin{minipage}[h]{0.24\textwidth}
\centering
\begin{tikzpicture}
\node[anchor=north west,inner sep=0] at (0,0)
{\includegraphics[width = 1\columnwidth]{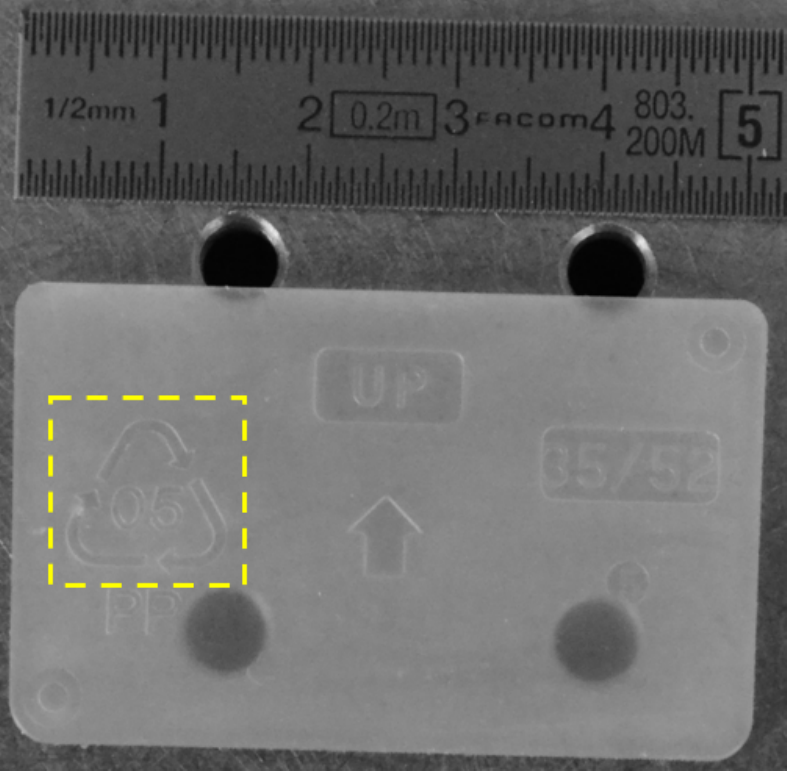}};
\large
\draw (0,-0.1) node [below right=1.25mm, circle, inner sep=0.3mm, fill = white]{\textbf{\textsf{a}}};
\end{tikzpicture}
\end{minipage}
\begin{minipage}[h]{0.45\textwidth}
\centering
\vspace*{0.6cm}
\begin{tikzpicture}
\node[anchor=north west,inner sep=0] at (0,0)
{\includegraphics[width = 1\columnwidth]{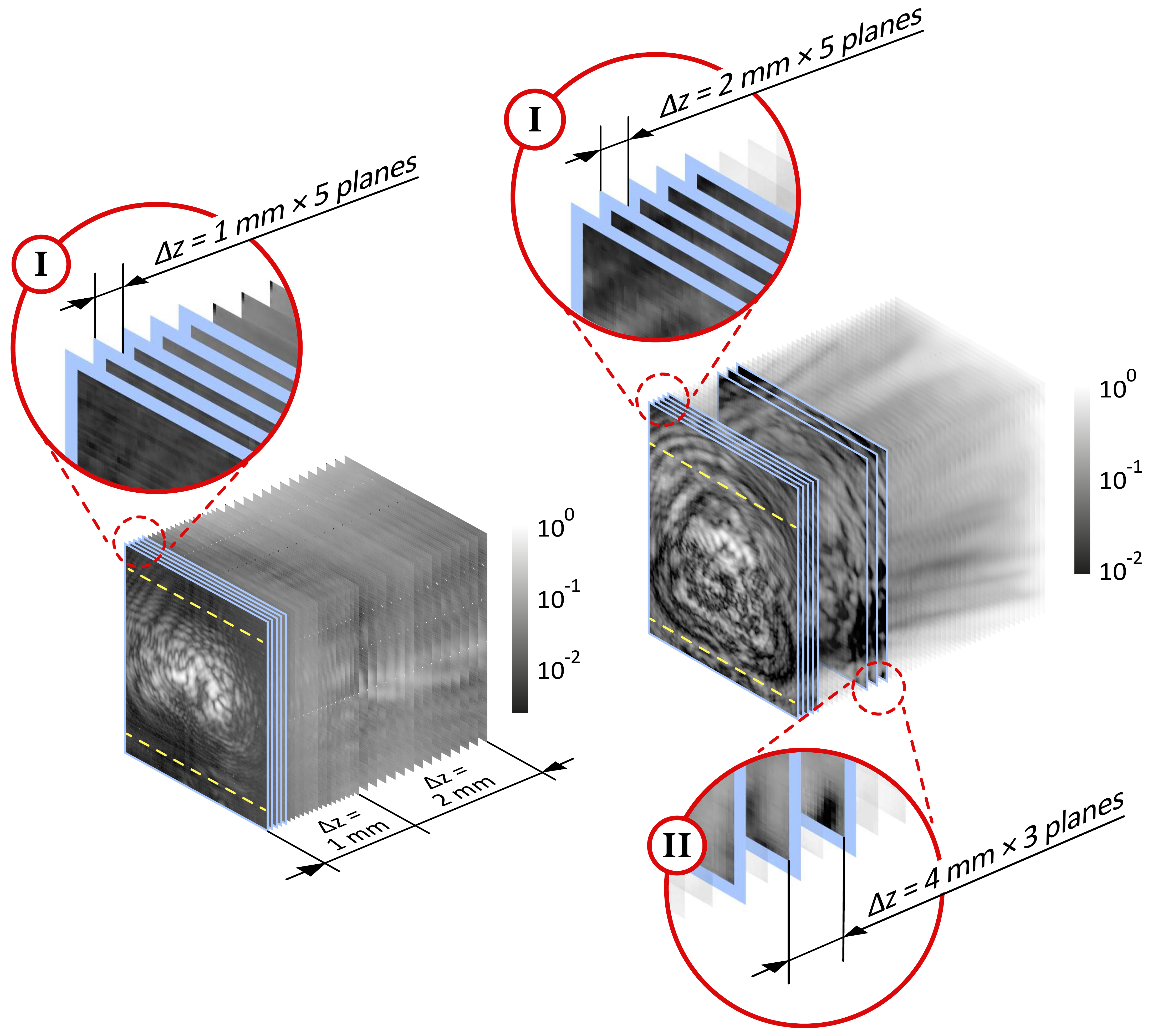}};
\draw (0,-3.4) node [below right=1.25mm, circle, inner sep=0.3mm, fill = white]{\textbf{\textsf{b}}};
\draw (3.3,-2.3) node [below right=1.25mm, circle, inner sep=0.3mm, fill = white]{\textbf{\textsf{c}}};
\end{tikzpicture}
\end{minipage}
\begin{minipage}[h]{0.3\textwidth}
\centering
\begin{tikzpicture}
\node[anchor=north west,inner sep=0] at (0,0)
{\includegraphics[width = 1\columnwidth]{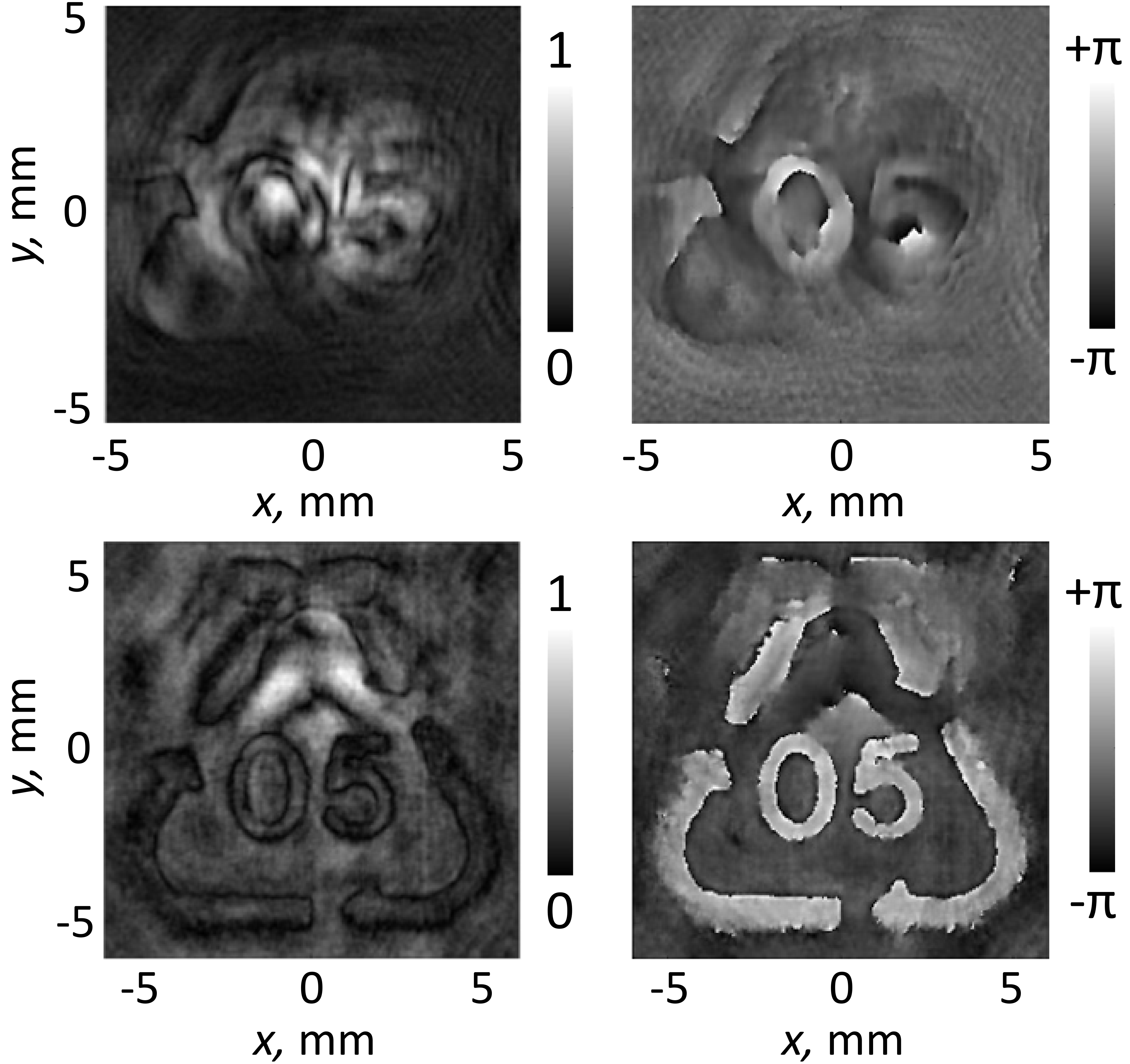}};
\small
\draw (0.48,-0.04) node [below right=1.25mm, circle, inner sep=0.3mm, fill = white]{\textbf{\textsf{d}}};
\draw (2.85,-0.04) node [below right=1.25mm, circle, inner sep=0.3mm, fill = white]{\textbf{\textsf{e}}};
\draw (0.48,-2.43) node [below right=1.25mm, circle, inner sep=0.3mm, fill = white]{\textbf{\textsf{f}}};
\draw (2.85,-2.43) node [below right=1.25mm, circle, inner sep=0.3mm, fill = white]{\textbf{\textsf{g}}};
\end{tikzpicture}
\end{minipage}
\caption{\textbf{Evaluation of selected detectors performance in multiple plane PR.} Photo of the object (\textbf{a}); recorded intensity sets (\textbf{b},\,\textbf{c}) and retrieved by SBMIR algorithm at 100 iterations amplitude (\textbf{d},\,\textbf{f}) and phase (\textbf{e},\,\textbf{g}) distributions, obtained in experiments with cameras from INO and I2S, respectively. Insets I and II clarify different possible plane selection in the post-processing}
\label{fig:INO_I2S}
\end{figure*}

There is growing interest in superconducting detectors as viable sensor alternatives for THz phase imaging, owing to their ultra-low NEP. Examples include transition-edge sensors (NEP~$\sim10^{-16}$ W/$\sqrt{\text{Hz}}$)~\cite{li2023high-throughput} that require cryogenic cooling and can achieve high imaging speeds, such as demonstrated by the SCUBA-2 camera, which operates at $\sim~180$\,fps~\cite{holland2013scuba-2}, though this performance is not typical for most superconducting detectors. Kinetic inductance detectors offer NEP as low as $10^{-19}$ W/$\sqrt{\text{Hz}}$~\cite{day2003broadband, baselmans2017kilo-pixel, bueno2018ultrasensitive}, while related kinetic inductance bolometers trade extreme sensitivity for a higher operating temperature, resulting in an NEP around $10^{-14}$W/$\sqrt{\text{Hz}}$~\cite{luomahaara2021passive, timofeev2013submillimeter-wave, timofeev2017optical}. Quantum capacitance detectors achieve an unparalleled NEP of ~$10^{-20}$W/$\sqrt{\text{Hz}}$ \cite{echternach2022large}, but they are also limited by cryogenic temperature requirements~\cite{echternach2022large}. Despite their low NEP and minimal noise output, these superconducting technologies are typically limited to an SBP of up to $10^4$ within the operational frequency range of 0.1 to 10 THz~\cite{day2003broadband, taino2006broadband, du2008terahertz} and offer imaging speeds typically on the order of 1-2 fps. Consequently, their application in THz phase imaging remains nascent.

To bridge the characterization of sources and detectors, Fig.~\ref{fig:sources-detectors}b presents a literature citation map for various source-detector combinations. This map logically links the source and detector characterizations in Fig.~\ref{fig:sources-detectors}, since the performance of a pair can be quantified by a unified figure of merit. This figure of merit is defined as the emission power incident on a detector pixel, which depends on the source power, divided by the detector’s NEP. It is proportional to the achievable SNR for that pixel and, being independent of pixel size, enables a direct comparison of different source-detector pairs. Consequently, the most effective combinations are those that maximize this ratio, while also accounting for the matching of parameters such as source wavelength and detector pixel pitch. Notable examples of such effective combinations are found in systems based on the FIRL. Its high output power at high frequencies, particularly at 2.52 THz, makes it a prevalent source for THz phase imaging with a wide beam, where power is essential. This is reflected in the numerous citations for the relevant source-detector combinations (FIRL$+$PED and FIRL$+$MBA) in Fig.~\ref{fig:sources-detectors}b. However, despite its high power output, the FIRL exhibits poor beam uniformity~\cite{gou2015detection} and is relatively unstable due to thermal fluctuations. This instability complicates MP PR imaging, which assumes the beam remains stable during the acquisition of a set of diffraction patterns (see a detailed discussion of the source features in the Supplementary).


The importance of the source-detector selection becomes especially evident in transmission-mode imaging. For example, when detecting polyethylene samples at 1~THz (absorption coefficient of $0.1\,\text{cm}^{-1}$), the maximum detectable thickness (the greatest depth at which a signal can still be measured) with FIRL$+$SBD combination is double that achievable with an FIRL$+$PED. In contrast, an FMC$+$PED system at this frequency can only image samples with half the thickness of those detectable by the FIRL$+$PED pair.


A complementary example is provided in Fig.~\ref{fig:INO_I2S}, which demonstrates the impact of the source-detector combination on PR imaging quality. The figure illustrates the use of a cryo-cooled QCL operating at 2.5 THz with two distinct array detectors. As shown in Fig.~\ref{fig:INO_I2S}a, a polypropylene plastic card is topographically engraved with an identification code that serves as the phase object. The corresponding transmitted intensity distribution of the diffracted wavefield is captured using two bolometer-based cameras: a first-generation IRXCAM-THz-384 camera ($35~\mu$m pitch and $288\times384$ pixels) developed by INO~\cite{bergeon2009flexible} (Fig.~\ref{fig:INO_I2S}b) and the TZCAM ($50~\mu$m pitch and $240\times320$ pixels) from
I2S~\cite{simoens2018towards} (Fig.~\ref{fig:INO_I2S}c). Furthermore, the amplitude and phase profiles in the object plane were retrieved by computationally processing only five intensity patterns. The conventional SBMIR algorithm was selected for this task. However, the far-field diffraction patterns in the dataset were recorded with a shallow numerical aperture (NA), a condition that hinders the convergence of SBMIR; therefore, these particular patterns were not used for the retrieval. 
In this example, when comparing both detectors, the IRXCAM-THz-384 exhibited a superior (lower) NEP ($0.19~\text{pW}/\sqrt{\text{Hz}}$) compared to the TZCAM upper limit ($<30~\text{pW}/\sqrt{\text{Hz}}$ according to manufacturer specifications). However, when comparing the MDP, which represents the more practical detection threshold by accounting for integration time, the value was higher for the IRXCAM-THz-384 than for the TZCAM camera ($78~\text{pW}/\sqrt{\text{Hz}}$ vs $20~\text{pW}/\sqrt{\text{Hz}}$) (see Supplementary). 
This meant that the low-intensity parts of the wavefield distributions were not fully resolved by the IRXCAM-THz-384. The detector's low sensitivity made extracting the amplitude and phase distributions in the object plane more challenging, as shown in Fig.~\ref{fig:INO_I2S}d, e. In contrast, the intensity data obtained with the I2S bolometric camera enabled remarkably accurate amplitude and phase retrieval in the object plane, clearly revealing the object's contours (Fig.~\ref{fig:INO_I2S}f, g). This comparison highlights the importance of the MDP parameter, indicating that it should be considered alongside the NEP. 


\subsection{Data acquisition}
\subsubsection{Data acquisition modes}

Several possible modes of data acquisition for THz PR can be implemented. Among them, we review: raster scan (RS) mode~\cite{hislop2009phase,xing2022enhanced,radivon2024expanding} with the application of single-pixel (0D) detectors that necessitate scanning along three axes ($X,Y$ transverse and $Z$ longitudinal); raster scan with high dynamic range detection (RS-HDR)~\cite{petrov2020terahertz, tsiplakova2023terahertz, petrov2020terahertz-DH}; 
raster line scan (RLS) mode with linear one dimensional (1D) detectors~\cite{agour2022chocolate} (scan along 2 axes $X,Z$ or $Y,Z$); and the application of array sensor detectors (2D, scan along $Z$ axis only). For the latter, we review the conventional stop motion (SM)~\cite{hu2015research,li2016resolution,valzania2019coherent,rong2021transport,chopard2022single-scan,li2022subwavelength} and on-the-go (OTG, continuous-motion-based
) detection~\cite{chopard2022single-scan,tsiplakova2023algorithm,yan2025flyscan}. SM represents the common method for the registration of intensity distributions, while the detector remains stationary at different distances from the object. Under the SM regime, two approaches are possible:
1) multiple exposure recording of a single scene followed by an averaging process (SM-A, where `A' denotes `averaging');
2) single intensity registration (SM-S, where `S' denotes `single'). The conventional SM regime assumes registration with a pixel pitch $\Delta$, which is determined by the utilized detector, while it is also possible to have a high resolution SM mode (SM-HR) with a grid size 
$\Delta_s < \Delta$~\cite{li2016resolution}. Additionally, the employment of 2D detectors opens up a possibility for phase imaging with synthetic aperture (SA)~\cite{li2024dual}, when data acquisition being carried out in the SM mode. In OTG mode, the registration is performed along with the continuous longitudinal movement of a sensor~\cite{chopard2022single-scan} or a sample~\cite{yan2025flyscan}. OTG-HWA$^*$ (half-wavelength averaging) denotes a novel technique~\cite{yan2025flyscan} that involves averaging multiple diffraction patterns acquired in OTG mode with a half-wavelength axial shift, performed to suppress the Fabry-Perot interference noise. Hereinafter, names (of data acquisition modes, algorithms, etc.) marked with an asterisk $^*$ differ from those introduced in the original works (or if the naming in the original article is absent), indicating the utilization of the same principles. This was done to provide a unified naming convention.

\subsubsection{Features and applicability of data acquisition techniques}

\begin{table*}[t!]
\renewcommand{\arraystretch}{1.25}
\setlength{\tabcolsep}{4.4pt}
\setlength{\aboverulesep}{0pt}\setlength{\belowrulesep}{0pt}
\colorlet{tA}{black!3}\colorlet{tB}{black!7}\colorlet{tC}{black!11}
\newcommand{\grp}[1]{\multicolumn{9}{l}{\textbf{\textsf{\scriptsize #1}}}\\}
\newcommand{\rf}[1]{\mbox{\citenum{#1}}}
\newcommand{\tE}[2]{#1\,\texttimes\,10\textsuperscript{#2}}
\newcommand{\tP}[1]{10\textsuperscript{#1}}
\newcommand{\ap}{$\sim$\,}
\centering
\caption{Comparison of data acquisition modes for MP PR}\label{tab:acquisition}\vspace{7.2pt} 
\begin{tabular}{C{0.3cm}C{1.45cm}C{1.55cm}C{2.4cm}C{0.95cm}C{2.5cm}C{0.95cm}C{1.9cm}C{2.1cm}}
\textbf{No.} & \textbf{Mode} & \textbf{Ref.} & \textbf{Source} & \textbf{$\lambda$, $\mu$m} & \textbf{Detector} & \textbf{Pix size, $\mu$m} & \textbf{FOV, pix} & \textbf{Speed, $\frac{\text{pix}}{\text{s}}$} \\
\specialrule{0.76pt}{0pt}{0pt} 
\grp{Single-pixel (0D)}
1 & RS & \rf{radivon2024expanding} & BWO (GPI RAS) & 882.35 & GC (GPI RAS) & 250 & 24\,\texttimes\,24 & 0.32 \\
2 & RS & \rf{hislop2009phase} & BWO (ELVA) & 516.88 & \cellcolor{tB} & \cellcolor{tA} & 100\,\texttimes\,100 & 8.3 \\
\cellcolor{tA} & \cellcolor{tB} & \rf{petrov2020terahertz,petrov2020terahertz-DH} & \cellcolor{tA} & \cellcolor{tC} & \cellcolor{tB} & \cellcolor{tA} & \cellcolor{tB} & \cellcolor{tA} \\
\cellcolor{tA}\multirow{-2}{*}{3} & \cellcolor{tB}\multirow{-2}{*}{RS-HDR} & \rf{tsiplakova2023terahertz,tsiplakova2024multiple},\,p.w. & \cellcolor{tA}\multirow{-2}{*}{GD FMC (WMMW)} & \cellcolor{tC}\multirow{-2}{*}{1044.57} & \cellcolor{tB}\multirow{-3}{*}{SBD (VDI)} & \cellcolor{tA}\multirow{-3}{*}{500} & \cellcolor{tB}\multirow{-2}{*}{240\,\texttimes\,240} & \cellcolor{tA}\multirow{-2}{*}{12} \\
\arrayrulecolor{black!20}\specialrule{0.24pt}{0pt}{0pt}\arrayrulecolor{black}
\grp{Line (1D)}
4 & RLS & \rf{agour2022chocolate} & IMPATTD (TeraSense) & 1071.4 & FET (TeraSense) & 500 & 256\,\texttimes\,512 & \ap\tP{3} (\tE{3.28}{4}) \\
\arrayrulecolor{black!20}\specialrule{0.24pt}{0pt}{0pt}\arrayrulecolor{black}
\grp{Matrix (2D)}
5 & SM-A & \rf{hu2015research} & \cellcolor{tC} & \cellcolor{tB} & \cellcolor{tA} & 100 & 124\,\texttimes\,124 & \ap\tP{3} (\tE{1.54}{4}) \\
6 & SM-A & p.w. & \cellcolor{tC}\multirow{-2}{*}{FIRL (Coherent)} & \cellcolor{tB} & \cellcolor{tA} & \cellcolor{tB} & \cellcolor{tC} & \tE{6.83}{3} \\
7 & SM-A & \rf{rong2021transport} & \cellcolor{tA} & \cellcolor{tB} & \cellcolor{tA} & \cellcolor{tB}\multirow{-2}{*}{80} & \cellcolor{tC}\multirow{-2}{*}{320\,\texttimes\,320} & \ap\tP{3} (\tE{2.56}{3}) \\
8 & SM & \cellcolor{tB} & \cellcolor{tA} & \cellcolor{tB} & \cellcolor{tA} & 100 & 124\,\texttimes\,124 & \ap\tP{2} \\
9 & SM-HR & \cellcolor{tB}\multirow{-2}{*}{\citenum{li2016resolution}} & \cellcolor{tA} & \cellcolor{tB} & \cellcolor{tA}\multirow{-5}{*}{PED (Ophir-Spiricon)} & 33 & 372\,\texttimes\,372 & \ap\tP{2}--\tP{3} \\
10 & SM-A & \rf{li2022subwavelength} & \cellcolor{tA} & \cellcolor{tB} & \cellcolor{tC} & \cellcolor{tA} & \cellcolor{tB} & \tE{1.09}{4} \\
11 & SM & \cellcolor{tB} & \cellcolor{tA} & \cellcolor{tB} & \cellcolor{tC} & \cellcolor{tA} & \cellcolor{tB} & \tE{3.17}{4} \\
12 & OTG-HWA$^{*}$ & \cellcolor{tB}\multirow{-2}{*}{\citenum{yan2025flyscan}} & \cellcolor{tA} & \cellcolor{tB}\multirow{-8}{*}{118.83} & \cellcolor{tC}\multirow{-3}{*}{MBA (IRay)} & \cellcolor{tA} & \cellcolor{tB}\multirow{-3}{*}{640\,\texttimes\,512} & \tE{16.38}{6} \\
13 & SM-S & \rf{valzania2019coherent} & \cellcolor{tA}\multirow{-7}{*}{FIRL (Edinburgh Instr.)} & 96.5 & MBA (Xenics) & \cellcolor{tA}\multirow{-4}{*}{17} & 480\,\texttimes\,640 & \ap\tP{4} (\tE{3.07}{5}) \\
\cellcolor{tA} & SM-A & \cellcolor{tB} & \cellcolor{tC} & \cellcolor{tA} & \cellcolor{tB} & \cellcolor{tC} & 160\,\texttimes\,120 & \cellcolor{tB} \\
\cellcolor{tA}\multirow{-2}{*}{14} & [SA] & \cellcolor{tB}\multirow{-2}{*}{\rf{li2024dual}} & \cellcolor{tC}\multirow{-2}{*}{FEL (CAEP)} & \cellcolor{tA}\multirow{-2}{*}{100} & \cellcolor{tB}\multirow{-2}{*}{MBA (LET Technology)} & \cellcolor{tC}\multirow{-2}{*}{25} & [360\,\texttimes\,320] & \cellcolor{tB}\multirow{-2}{*}{\ap\tP{2} (\tE{6.4}{2})} \\
15 & SM-A & \rf{kumar2025computational} & \cellcolor{tB} & 85.7 & MBA (INO) & 35 & 384\,\texttimes\,288 & \tE{1.0}{4} \\
16 & SM-A & \rf{chopard2022single-scan},\,p.w. & \cellcolor{tB} & \cellcolor{tA} & \cellcolor{tC} & \cellcolor{tA} & \cellcolor{tB} & \tE{2.10}{4} \\
17 & SM-S & \rf{chopard2022single-scan} & \cellcolor{tB} & \cellcolor{tA} & \cellcolor{tC} & \cellcolor{tA} & \cellcolor{tB} & \tE{3.45}{4} \\
18 & OTG & \rf{chopard2022single-scan,tsiplakova2023algorithm} & \cellcolor{tB}\multirow{-4}{*}{QCL (Lytid)} & \cellcolor{tA}\multirow{-3}{*}{119.91} & \cellcolor{tC}\multirow{-3}{*}{MBA (I2S)} & \cellcolor{tA}\multirow{-3}{*}{50} & \cellcolor{tB}\multirow{-3}{*}{240\,\texttimes\,320} & \tE{1.92}{6} \\
\specialrule{0.76pt}{0pt}{0pt}
\end{tabular}
\vspace{19pt}  
\end{table*}

In this subsection, we present an overview of the data acquisition modes used in THz MP PR, involving different combinations of sources and detectors (0D, 1D, 2D). Table~\ref{tab:acquisition} provides a comprehensive summary of THz MP PR research, detailing the registration modes employed, data acquisition specifics (operating wavelength, pixel pitch, captured FOV), and estimated data acquisition speed.
The speed (in pix$/$s) was calculated as the ratio of the total number of pixels registered across all planes to the total acquisition time (which includes the time spent recording multiple images for averaging, longitudinal translations, etc. depending on the mode). The approximate estimation of data acquisition speed is denoted by the symbol ``$\thicksim$''. In these cases, the exact values are provided in brackets; however, they do not account for the time spent on the longitudinal translation of the detector between planes in the absence of this information, resulting in a slower actual speed.

\begin{figure*}[t!]
\begin{minipage}[h]{1\linewidth}
\centering
\vspace*{0.1cm}
\begin{tikzpicture}
\node[anchor=north west,inner sep=0] at (0,0)
{\includegraphics[trim = -1cm 0cm 0cm 0cm, width = 0.74\textwidth]{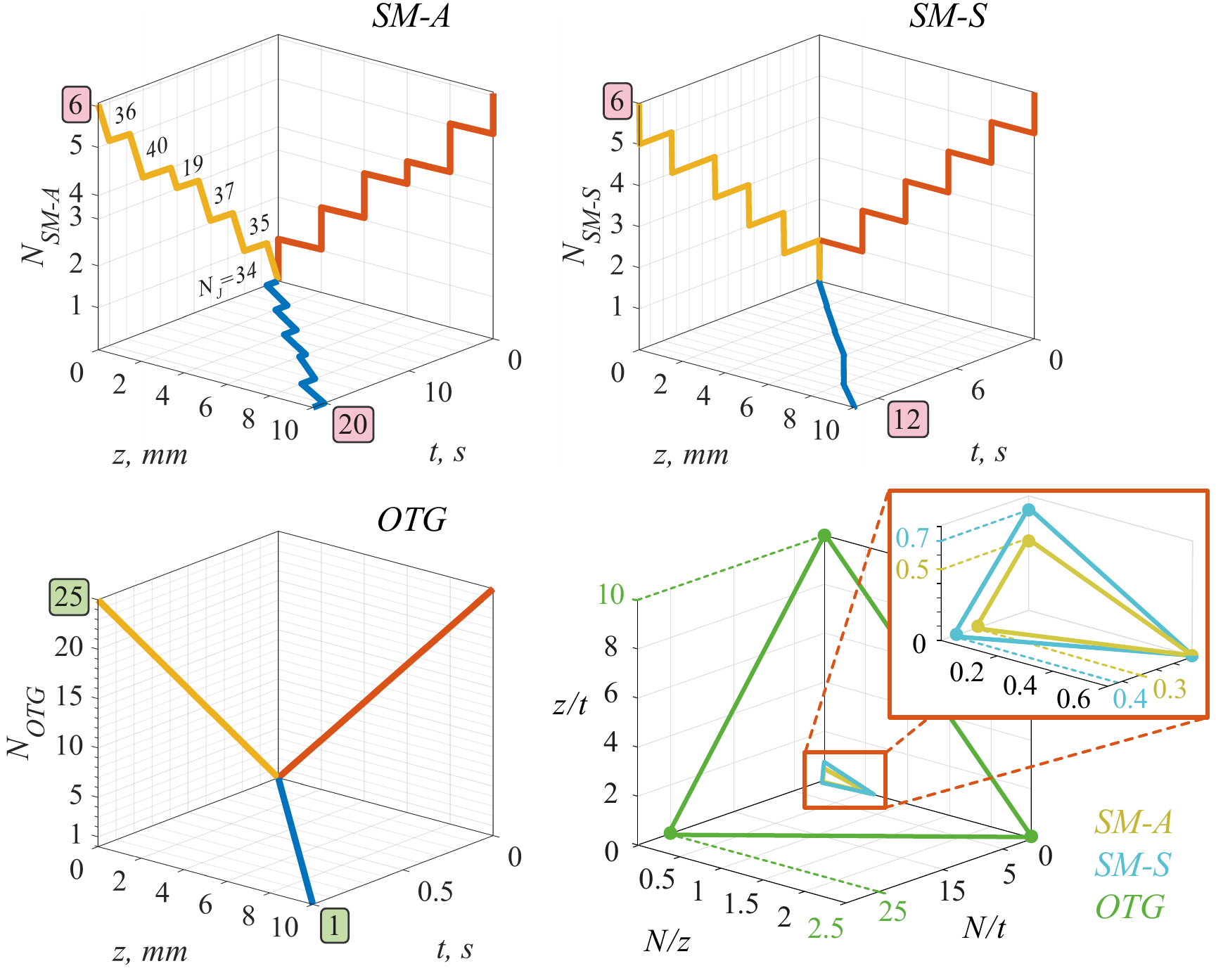}};
\large
    \draw (-0.1,-0.0) node [below right=1.25mm, circle, inner sep=0.2mm, fill = white]{\textbf{\textsf{\small{a}}}};
    \draw (5.6,-0.0) node [below right=1.25mm, circle, inner sep=0.2mm, fill = white]{\textbf{\textsf{\small{b}}}};
    \draw (-0.1,-4.8) node [below right=1.25mm, circle, inner sep=0.2mm, fill = white]{\textbf{\textsf{\small{c}}}};
    \draw (5.6,-4.8) node [below right=1.25mm, circle, inner sep=0.2mm, fill = white]{\textbf{\textsf{\small{d}}}};
\end{tikzpicture}
\end{minipage}
\vspace*{-0.15cm}
\caption{\textbf{Comparison of data acquisition modes using 2D detectors.} Dependence of the number of intensity distributions on time $t$ and receiver coordinates $z$, captured in: SM-A mode with registration of $N_J$ distributions in each $N_{SM-A}$ plane for averaging (\textbf{a}); SM-S mode (\textbf{b}); OTG mode (\textbf{c}). The inset (\textbf{d}) presents a performance triangle quantifying three metrics for each acquisition regime: operating speed ($z/t$), sampling speed ($N/t$) and sampling density ($N/z$). These metrics are derived from the experimental data shown in insets (\textbf{a}-\textbf{c}). Partially adapted from~\cite{tsiplakova2023algorithm} (CC BY 4.0)}
\label{fig:rec_time}
\end{figure*}

RS and RLS modes of data acquisition are commonly used with emitters operating at low frequencies such as GD FMC, BWO and IMPATTD, since single-pixel and linear receivers feature pixel sizes that align well with these frequencies. The effective combinations of sources and detectors for the RS mode are outlined in Table~\ref{tab:acquisition}, rows~1-3.
The application of MBAs with low-frequency THz sources is often ineffective due to their small pixel sizes. In this case, combining neighboring pixels is necessary for a solution to the diffraction integral. Using array detectors with merged pixels offers a time advantage over RS but comes at a higher cost. In this context, linear receivers are a good alternative to single-pixel ones. They possess the same pixel pitches but produce data acquisition in RLS mode (Table~\ref{tab:acquisition}, row~4), offering acquisition rates ($\thicksim10^3$~pix/s) that are comparable in order of magnitude to the lower end of rates achievable by MBAs in SM modes (which range from $\thicksim10^2$ to $10^4$~pix/s; Table~\ref{tab:acquisition}, rows~10,11,13-17). Thus, RLS registration strikes a balance between cost and equipment performance when working with low-frequency sources. However, although single-pixel RS mode results in extended registration durations than RLS, data acquisition with a predeterminable grid size for different planes can be introduced, allowing the wavefront propagation based on the angular spectrum (AS) with compact space bandwidth product (CSBP), proposed by Tomasz Kozacki and Konstantinos Falaggis~\cite{kozacki2015angular,kozacki2016angular}. Then, PR can be performed without loss of useful data outside the registration area in the far diffraction zones.

Another data acquisition mode possible within RS registration is RS-HDR (Table~\ref{tab:acquisition}, row~3), used for detecting low-intensity signals and employing Lock-In Amplifiers (LIAs). This approach was implemented in work with a reflection setup~\cite{petrov2020terahertz}, however, its application is not limited to this setup configuration.
Typically, the dynamic range of a single LIA is limited to around $30$ dB due to inherent hardware constraints. Therefore, two distinct LIAs with complementary sensitivity settings connected with the sensor are employed to overcome this limitation, providing dynamic range up to $100$~dB~\cite{petrov2020terahertz}. Utilizing LIA with a high sensitivity setting allows for the recording of weak signal at the periphery but introduces saturation in the center of distributions, while using LIA with low sensitivity setting enables the capture of the central part of intensity patterns; however the periphery is lost in noise. By merging these two datasets, an optimal dynamic range can be achieved. Alternatively, if only one LIA is available, SBMIR-I algorithm can be employed for reconstruction~\cite{tsiplakova2023terahertz}.

Data acquisition in SM and OTG modes is conducted using PEDs, MBAs with small pixel pitches, which require coupling with high-frequency THz sources, namely FIRLs, FEL and QCLs (Table~\ref{tab:acquisition}, rows 5-18). The advantage of SM mode is the stable data capture without vibrations. SM-A can enhance the SNR of individual diffraction distributions during averaging, resulting in improved reconstructions~\cite{hu2015research}. However, when using highly sensitive MBAs (Table~\ref{tab:acquisition}, rows 15-18), averaging multiple images in SM-A mode does not necessarily lead to better quality phase retrieval compared to cases without averaging~\cite{chopard2022single-scan}. Thus, there is a trade-off between imaging performance and acquisition time, typical for regimes using 2D detectors. To achieve high-quality recordings in the faster SM-S and OTG modes, highly sensitive MBAs should be employed; otherwise, the more time-consuming SM-A regime is needed.

Although SM-S mode offers higher acquisition speeds than SM-A mode, a significant portion of the time is still spent moving the detector rather than capturing diffraction patterns. This is quantitatively evident in Fig.~\ref{fig:rec_time}a, b (with color-highlighted axis values for regime comparison), showing that complete acquisition of 6 frames requires 20~s (SM-A) and 14~s (SM-S), respectively. The OTG mode eliminates the detector idle periods (manifested as steps in Fig.\,\ref{fig:rec_time}a, b) inherent to SM-A/S modes by enabling continuous-motion data recording. This offers a notable enhancement, capturing 25 frames in 1 second (Fig.\,\ref{fig:rec_time}c), effectively removing mechanical delay limitations and allowing for rapid recording of comprehensive datasets with small longitudinal pitch. Moreover, OTG acquisitions yield datasets with substantially higher information density compared to SM or RS modes~\cite{tsiplakova2023algorithm}. The performance superiority of OTG is most evident in Fig.\,\ref{fig:rec_time}d, which displays three metrics along orthogonal axes: operating speed ($z/t$), sampling speed ($N/t$), and sampling frequency ($N/z$). The inset of Fig.\,\ref{fig:rec_time}d reveals SM acquisition regimes with values an order of magnitude lower than those of OTG in the primary visualization, clearly distinguishing between these acquisition approaches.

The feasibility of OTG data acquisition in the THz range relies on the fact that blurring effects caused by vibrations during continuous sensor or sample movement are less apparent at these longer wavelengths, unlike in the visible range.
Similar time-reducing continuous scan methods have been applied in other imaging techniques, such as THz phase-shifting digital holography~\cite{mrnka2024rapid} and \textcolor{black}{X-ray ptychography~\cite{deng2015continuous}}. While Table~\ref{tab:acquisition} focuses on data acquisition solely in THz MP PR, there is also a well-known approach called ``on-the-fly'', which is applicable in radio astronomy~\cite{hu2016fast}. This technique has its roots in the earliest observations from 1932~\cite{jansky1932directional}, and over the decades, ``on-the-fly’’ has evolved into a fundamental fast data acquisition method in radio astronomy~\cite{mangum2007on}.

Regardless of the data acquisition mode, choosing the appropriate longitudinal step is crucial for the convergence of MP PR algorithms.
In RS and SM modes, adjusting the longitudinal step is necessary during physical measurements. It is essential to ensure that the scanning step does not exceed the longitudinal speckle size of the diffracted wavefront to avoid excessive field decorrelation. Although information on the longitudinal speckle size may not always be available, one can consider using the circular aperture of equivalent to the object size as a scattering sample. Then, the longitudinal speckle size is calculated as $\delta z = 6.7 \lambda (z/D)^2$~\cite{goodman2007speckle}, where $z$ represents the distance from the object, $D$ is the diameter of the circular aperture. Expanding upon these principles, the work~\cite{petrov2012thefeatures} describes the procedure for determining the optimal longitudinal step, which is essential for achieving effective measurements in RS and SM modes. Simultaneously, another investigation~\cite{xing2022enhanced} also confirms the idea that the use of unequal increasing intervals between recordings leads to accelerated convergence. In addition to that, if the acquisition time of a frame significantly exceeds the source coherence time, a multimode analysis similar to that used in ptychography~\cite{deng2015continuous} would be necessary, although this approach has not yet been implemented in the THz range.

Unlike RS and SM modes, OTG enables the selection of the most appropriate distributions from an extensive dataset during the post-processing stage, ensuring high-quality reconstruction by SBMIR~\cite{chopard2022single-scan}. Additionally, applying SBMIR with unordered propagation to dense datasets recorded in OTG mode~\cite{tsiplakova2023algorithm} eliminates the requirement for meticulous data selection: convergence is achieved through employing diffraction patterns in a random order (section “Algorithms examination”).

\subsection{Setup configurations}
\label{sec:setup_configurations}

\begin{figure*}[!t]
\centering
\textbf{\small{Conventional configurations, collimated irradiation}} \\
\sffamily \fontsize{8pt}{11pt}\selectfont
\tabular{m{5.2cm} m{5.2cm} m{5.2cm}}
\cmidrule(r{2mm}){1-3}
\textbf{\small{a1}} in transmission \newline
(initially mastered in THz \cite{petrov2020terahertz-DH})
\newline
\includegraphics[width=5.2cm]{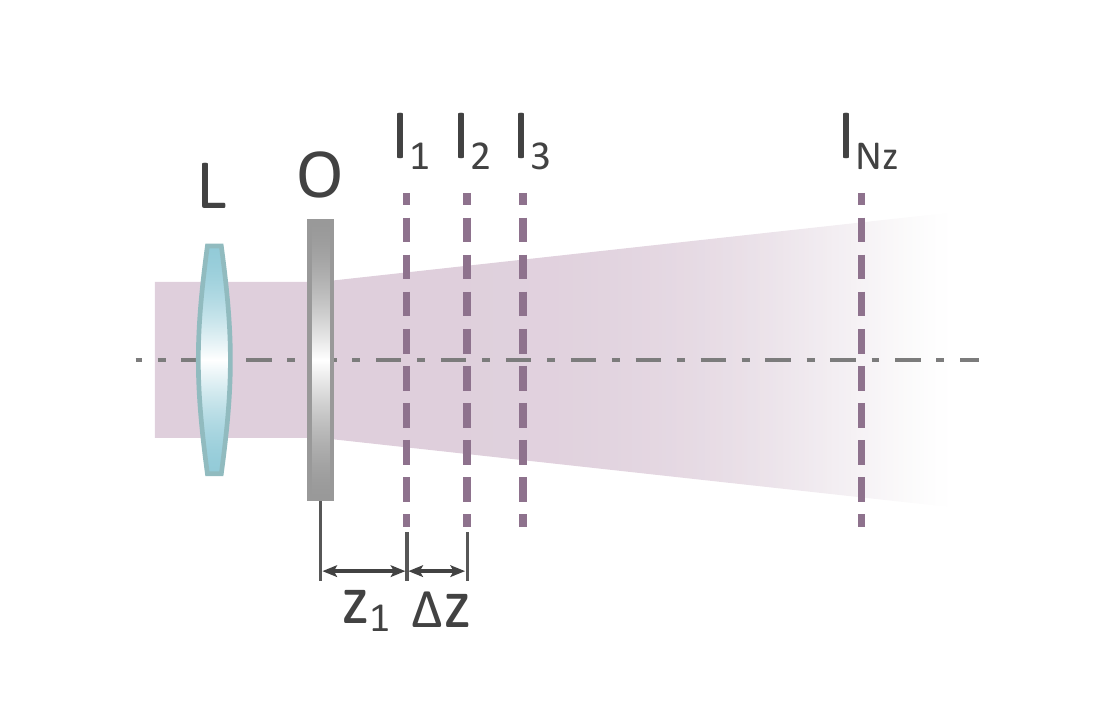}
\newline 
\fullcircSNR: single optical path; \newline 
\fullcircResol: high NA; \newline
\fullcircSimplicity: widespread~\cite{chopard2022single-scan,agour2022chocolate,tsiplakova2023algorithm} 
&

\textbf{\small{b1}} in reflection, normal illumination \newline (with HDR~\cite{petrov2020terahertz}; SBMIR-I~\cite{tsiplakova2023terahertz}) \newline
\includegraphics[width=5.2cm]{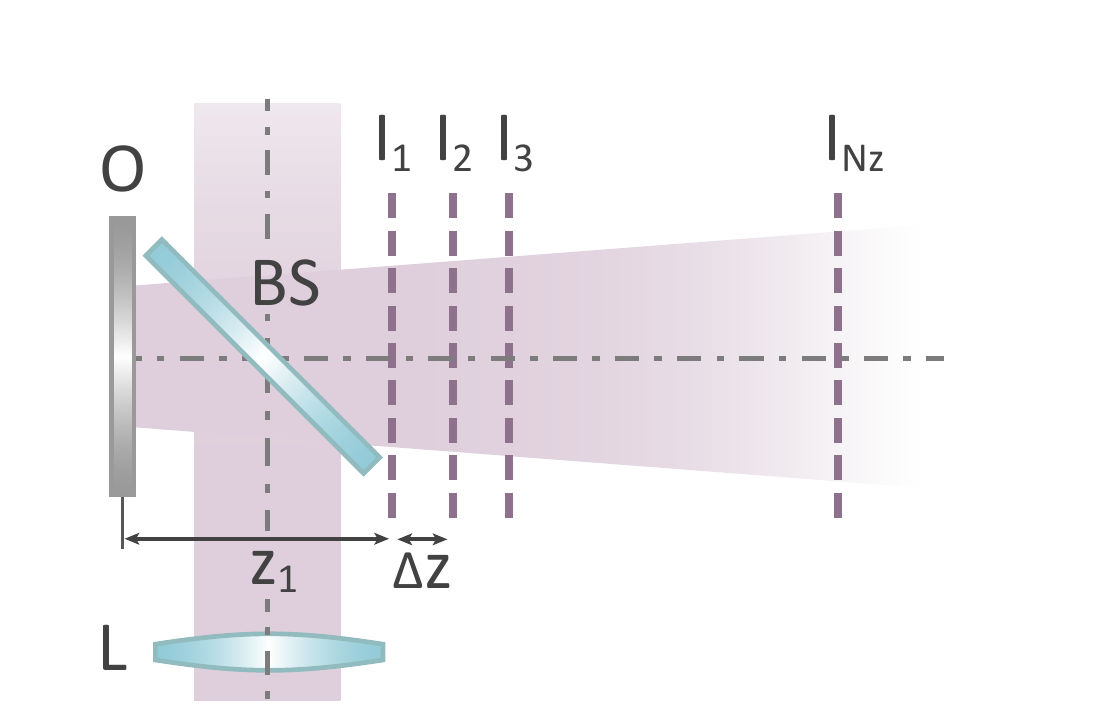} \newline 
\emptycircSNR: power loss from beamsplitter (BS); \newline
\emptycircResol: low NA; \newline
\halfcircSimplicity: needs signal amplification, HDR &

\textbf{\small{c1}} in reflection, inclined illumination \newline 
(implemented in ptychography~\cite{tang2020terahertz})
\newline \includegraphics[width=5.2cm]{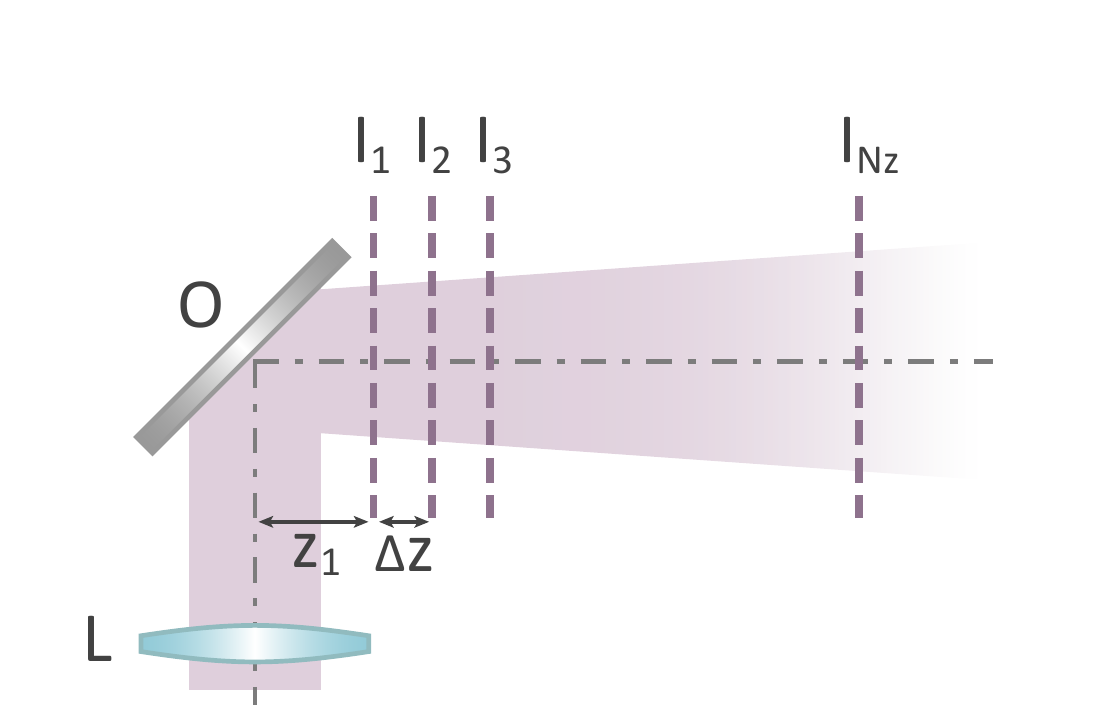} \newline 
\halfcircSNR: relief shadows; \newline
\emptycircResol: low NA; \newline
\halfcircSimplicity: shrinkage correction~\cite{zolliker2015thz,zhang2022lensless} \\
\endtabular

\vspace{0.2 cm}
\textbf{\small{Unconventional configurations}} \\

\tabular{m{5.2cm} m{5.2cm} m{5.2cm}}
\cmidrule(r{2mm}){1-3}
\textbf{\small{a2}} divergent beam~\cite{wagatsuma2020phase} \newline\includegraphics[width=5cm]{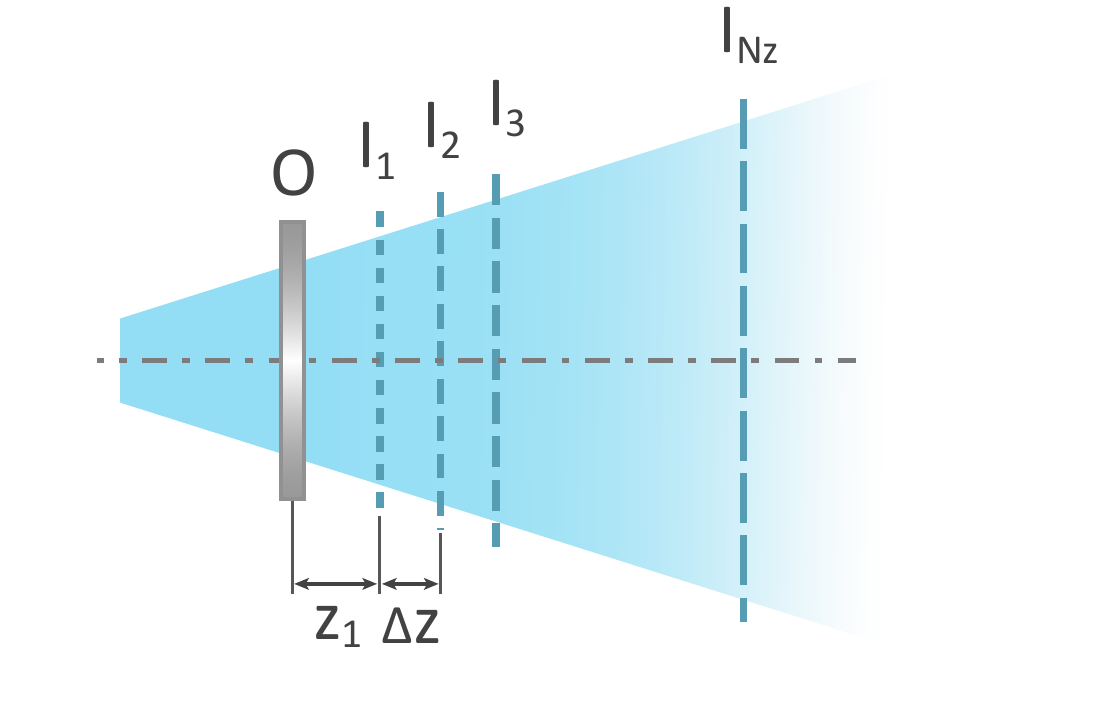} \newline 
\emptycircSNR: decreased power density \newline 
\fullcircResol: effective use of SBP\newline 
\halfcircSimplicity: no collimating lens but unconventional methods (AS CSBP~\cite{kozacki2015angular,kozacki2016angular}) 
& \textbf{\small{b2}} with focus-tunable lens~\cite{mosso2015complex}\newline\includegraphics[width=5cm]{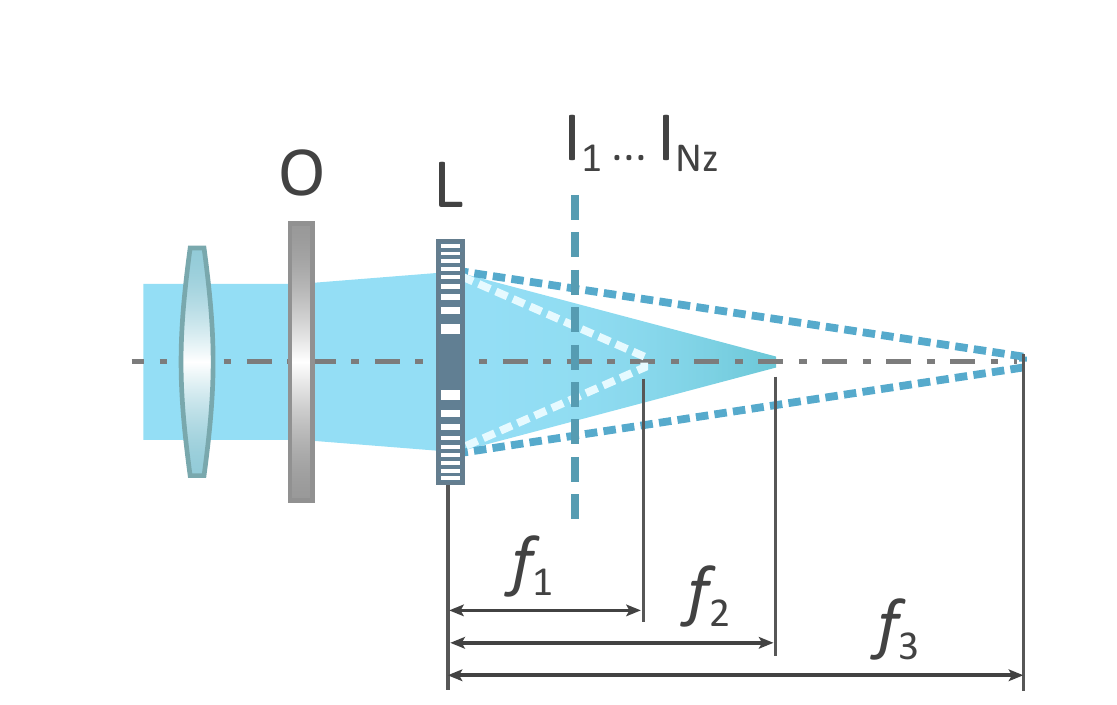} \newline 
\fullcircSNR: in focus \newline 
\notstatedcircResol: resolution is undetermined \newline 
\halfcircSimplicity: compact but needs THz tunable lens~\cite{radivon2024expanding,katyba2023tunable} and images scaling
& \textbf{\small{c2}} 4f telecentric system~\cite{papazoglou2008in-line,abdollahpour2011four-dimensional}\newline\includegraphics[width=5cm]{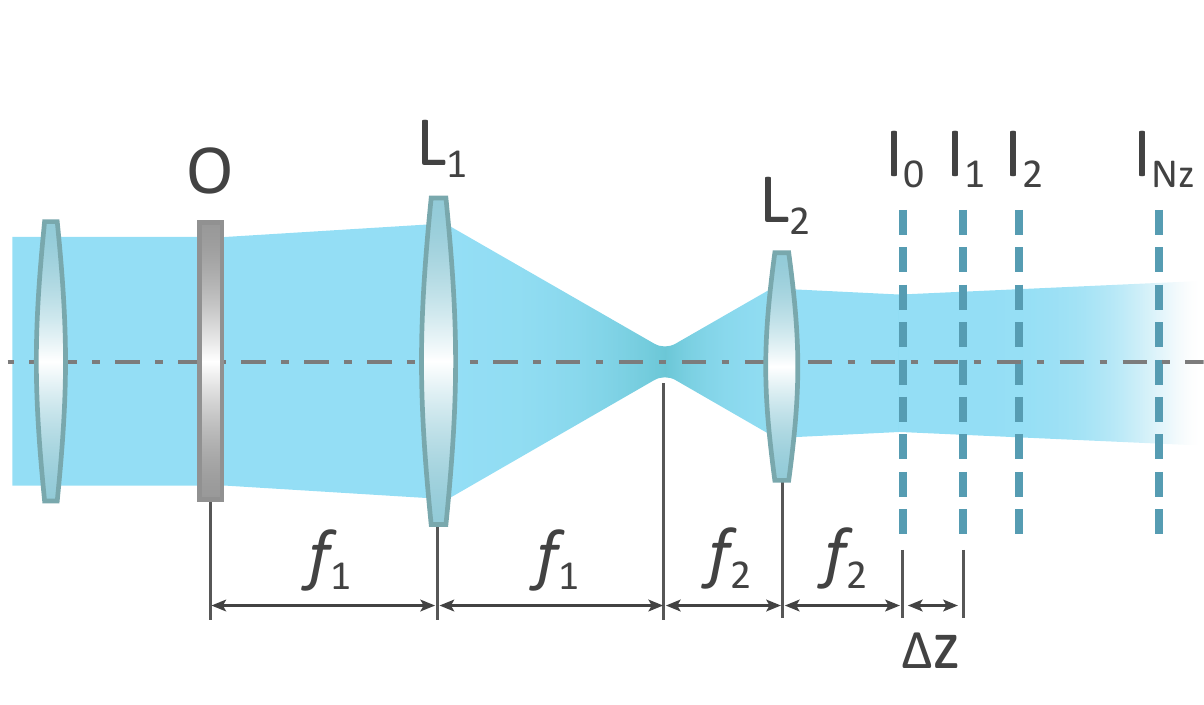} \newline 
\halfcircSNR: energy-demanding \newline 
\fullcircResol: scalable, depends on magnification factor $\frac{f_1}{f_2}$~\cite{papazoglou2008in-line,abdollahpour2011four-dimensional} \newline 
\emptycircSimplicity: non-compact, wide-aperture lens
\\
\endtabular
\caption{\label{fig:setup_configurations} \textbf{Features of setup configurations in THz MP PR.} Colored circles indicate the degree (high~\fullcirc, medium~\halfcirc, low~\emptycirc, and the undetermined information by~\notstatedcirc, respectively) of \textcolor{mySNR}{energy-efficiency} \fullcircSNR, \textcolor{myResolution}{resolution} \fullcircResol{} and \textcolor{mySimplicity}{simplicity}~\fullcircSimplicity{} for these configurations}
\end{figure*}

Among the various experimental arrangements for THz MP PR data acquisition, conventional and unconventional setup configurations can be distinguished (Fig.~\ref{fig:setup_configurations}). The conventional setups (upper row in Fig.~\ref{fig:setup_configurations}) have been successfully implemented in THz range, while the unconventional ones (lower row) have thus far been employed within the visible spectrum only.

Conventional setups, utilized for the examination of both transmissive and reflective objects, represent common solutions that employ a collimated wavefront for illumination. The transmission configuration is easy to implement, which has led to its widespread mastering within the THz range~\cite{chopard2022single-scan,agour2022chocolate,tsiplakova2023algorithm,radivon2024expanding,petrov2020terahertz-DH}. In contrast, the reflective setup configurations encounter several issues such as reduced resolution, signal losses, and the necessity for shrinkage correction.
The references ~\cite{zolliker2015thz,zhang2022lensless}, also provided in Fig.~\ref{fig:setup_configurations} concerning reflective setup configurations offer effective strategies to address these challenges. 

\begin{figure*}[!t]
  \centering
\begin{minipage}[h]{0.21\linewidth}
    \begin{tikzpicture}
     \node[anchor=north west,inner sep=0] at (0,0) {\includegraphics[width=1.00\columnwidth]{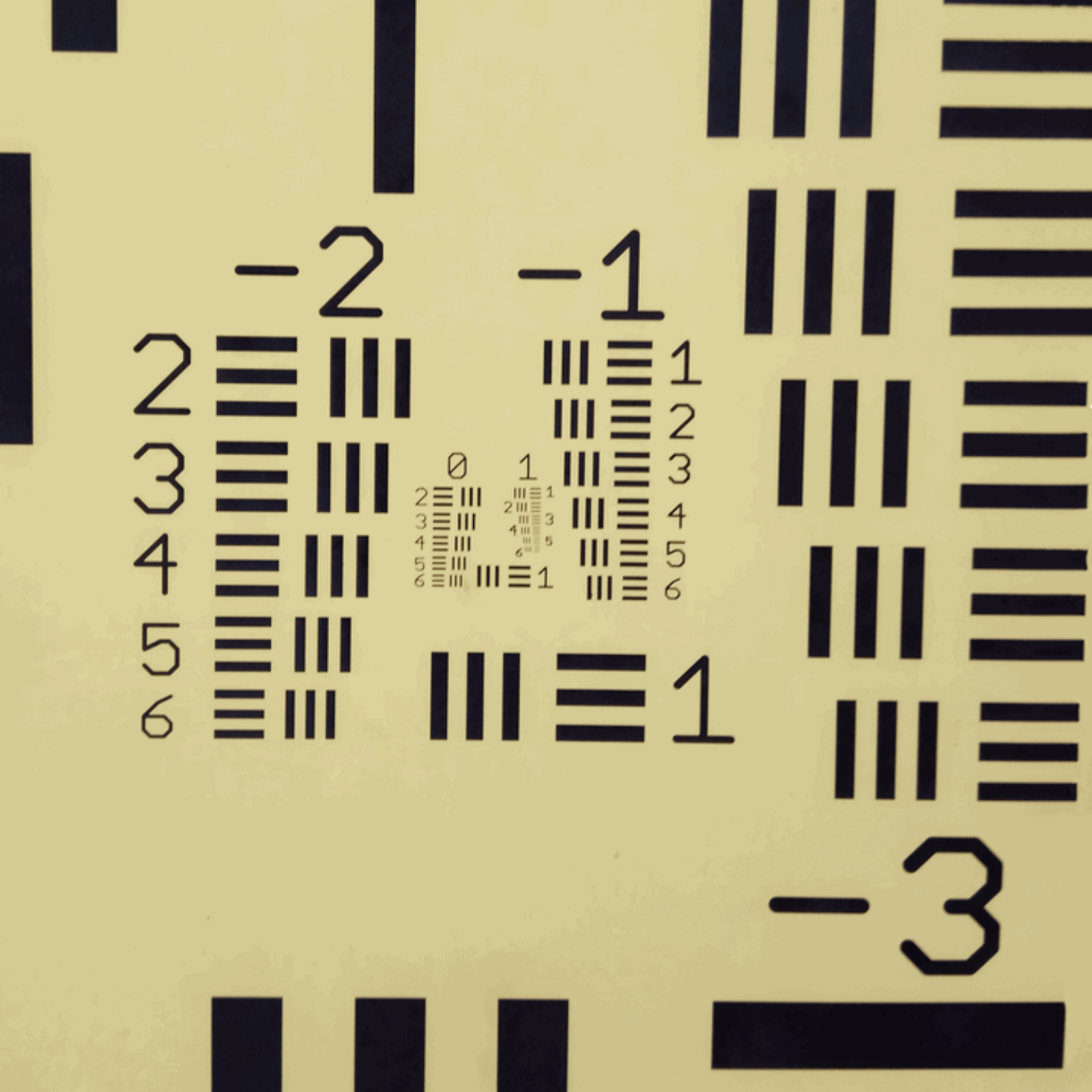}};
      \draw (0.1,-0.1) node [below right=1.25mm, circle, inner sep=0.25mm, fill = white]{\textbf{\textsf{\small{a1}}}};
     \end{tikzpicture}
\end{minipage}
\begin{minipage}[h]{0.43\linewidth}
    \begin{tikzpicture}
     \node[anchor=north west,inner sep=0] at (0,0) {\includegraphics[width=1.00\columnwidth]{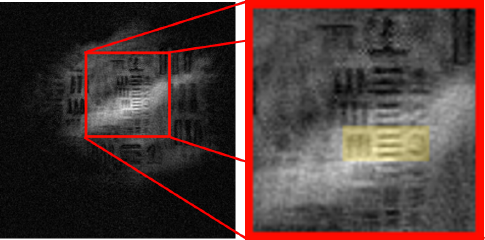}};
      \draw (0.1,-0.15) node [below right=1.25mm, circle, inner sep=0.25mm, fill = white]{\textbf{\textsf{\small{b1}}}};
      \draw (3.81,-0.15) node [below right=1.25mm, circle, inner sep=0.25mm, fill = white]{\textbf{\textsf{\small{c1}}}};
     \end{tikzpicture}
\end{minipage}
\vfill
\begin{minipage}[h]{0.208\linewidth}
    \begin{tikzpicture}
     \node[anchor=north west,inner sep=0] at (0,0) {\includegraphics[width=1.00\columnwidth]{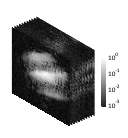}};
      \draw (-0.1,0) node [below right=1.25mm, circle, inner sep=0.25mm, fill = white]{\textbf{\textsf{\small{d1}}}};
     \end{tikzpicture}
\end{minipage}
\begin{minipage}[h]{0.212\linewidth}
\begin{tikzpicture}
    \node[anchor=north west,inner sep=0] at (0,0) {\includegraphics[width=0.99\columnwidth]{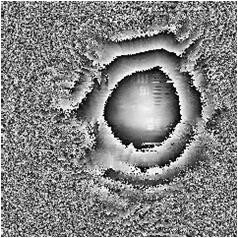}};
    \draw (0.13,-0.13) node [below right=1.25mm, circle, inner sep=0.25mm, fill = white]{\textbf{\textsf{\small{e1}}}};
    \def\xoffset{-0.16}  
    \def\yoffset{0.275}  
    \filldraw[fill=white] (0.3+\xoffset,-3.35+\yoffset) rectangle (3.5+\xoffset,-3.65+\yoffset);
    \draw (0.6+\xoffset,-3.52+\yoffset) node {$-\pi$};
    \draw (3.3+\xoffset,-3.52+\yoffset) node {$\pi$};
    \shadedraw[left color=black,right color=white,draw=yellow] (0.95+\xoffset,-3.45+\yoffset) rectangle (3.05+\xoffset,-3.55+\yoffset);
\end{tikzpicture}
\end{minipage}
\begin{minipage}[h]{0.212\linewidth}
\begin{tikzpicture}
    \node[anchor=north west,inner sep=0] at (0.25, 0) {\includegraphics[width=0.99\columnwidth]{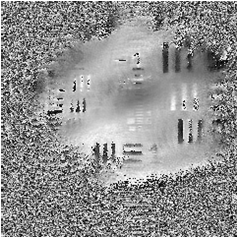}};
    \draw (0.38,-0.13) node [below right=1.25mm, circle, inner sep=0.25mm, fill = white]{\textbf{\textsf{\small{f1}}}};
    \def\xoffset{0.095}  
    \def\yoffset{0.28}  
    \filldraw[fill=white] (0.3+\xoffset,-3.35+\yoffset) rectangle (3.5+\xoffset,-3.65+\yoffset);
    \draw (0.6+\xoffset,-3.52+\yoffset) node {$-\pi$};
    \draw (3.3+\xoffset,-3.52+\yoffset) node {$\pi$};
    \shadedraw[left color=black,right color=white,draw=yellow] (0.95+\xoffset,-3.45+\yoffset) rectangle (3.05+\xoffset,-3.55+\yoffset);
\end{tikzpicture}
\end{minipage}

\begin{minipage}[h]{0.25\linewidth}
    \begin{tikzpicture}
     \node[anchor=north west,inner sep=0] at (0.2,-0.2) {\includegraphics[width=1.00\columnwidth]{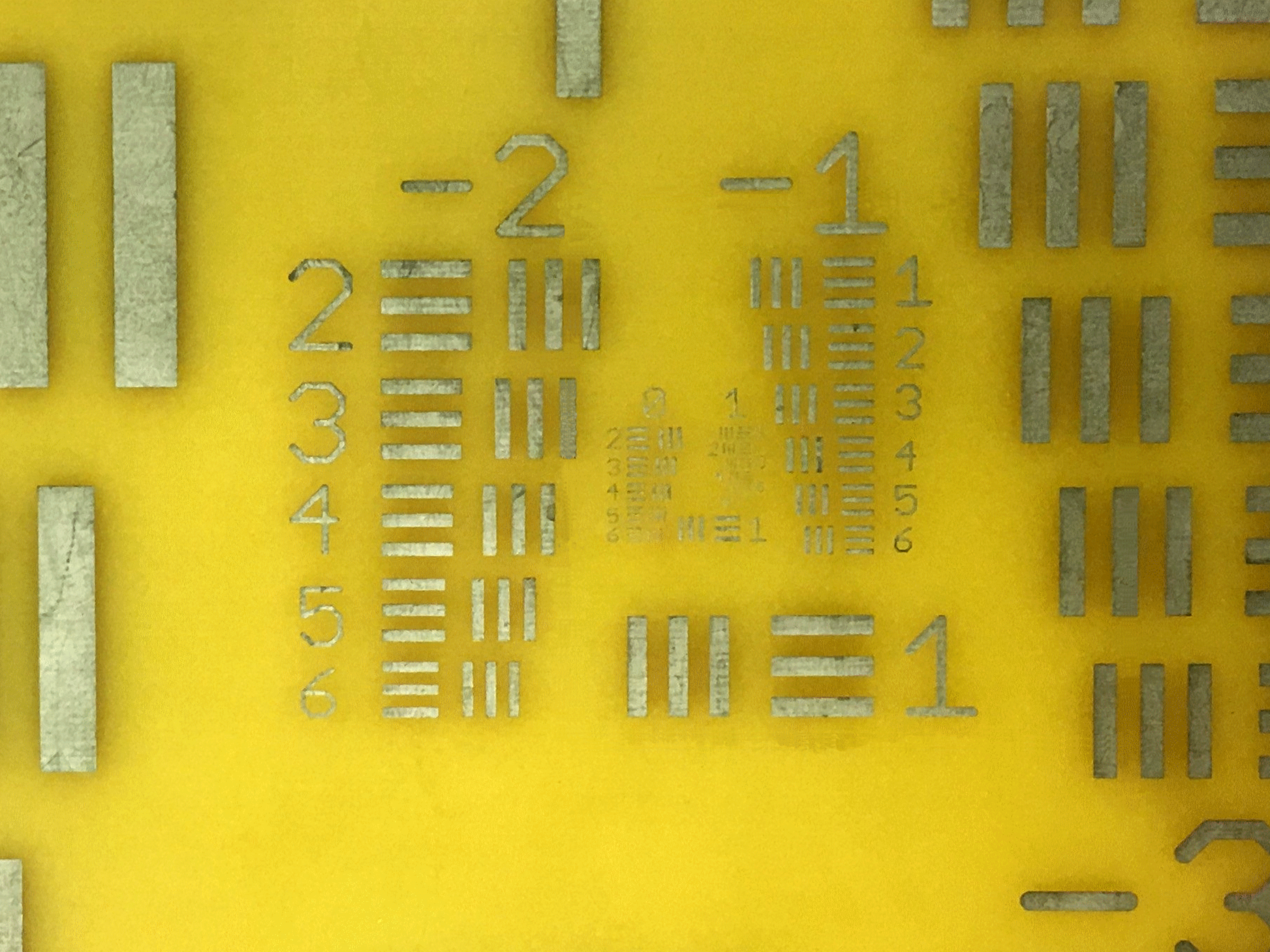}};
      \draw (0.1,-0.1) node [below right=4mm, circle, inner sep=0.25mm, fill = white]{\textbf{\textsf{\small{a2}}}};
     \end{tikzpicture}
\end{minipage}
\begin{minipage}[h]{0.45\linewidth}
    \begin{tikzpicture}
     \node[anchor=north west,inner sep=0] at (0,0) {\includegraphics[width=1.00\columnwidth]{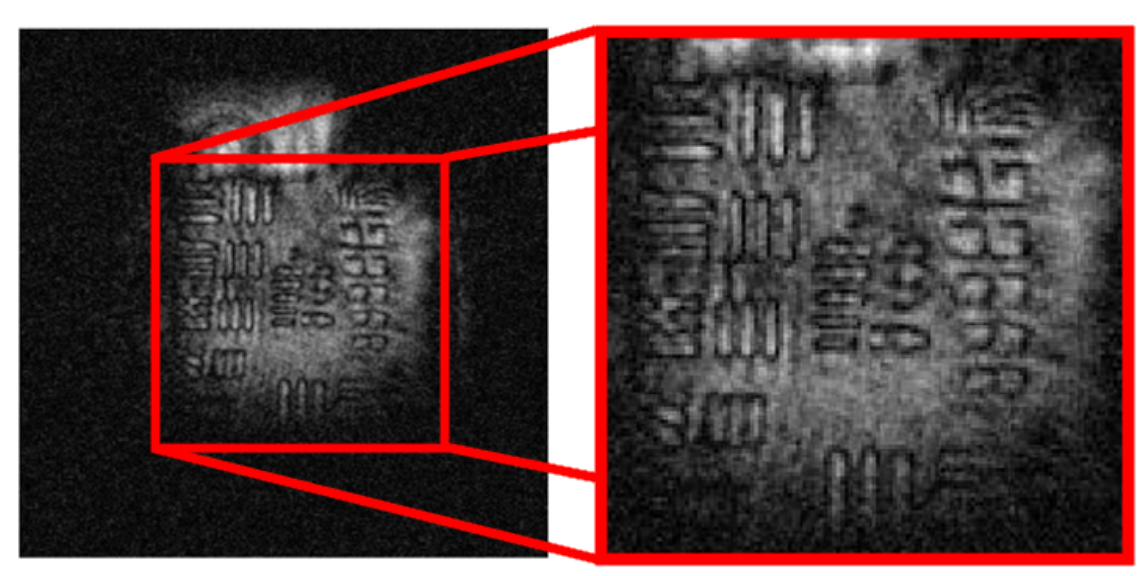}};
      \draw (0.16,-0.27) node [below right=2mm, circle, inner sep=0.25mm, fill = white]{\textbf{\textsf{\small{b2}}}};
      \draw (4.15,-0.33) node [below right=1.25mm, circle, inner sep=0.25mm, fill = white]{\textbf{\textsf{\small{c2}}}};
     \end{tikzpicture}
\end{minipage}
\vfill
\begin{minipage}[h]{0.25\linewidth}
    \begin{tikzpicture}
     \node[anchor=north west,inner sep=0] at (0,0) {\includegraphics[width=1.00\columnwidth]{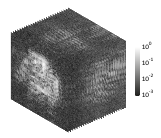}};
      \draw (0,0.15) node [below right=1.25mm, circle, inner sep=0.25mm, fill = white]{\textbf{\textsf{\small{d2}}}};
     \end{tikzpicture}
\end{minipage}
\begin{minipage}[h]{0.45\linewidth}
\begin{tikzpicture}
     \node[anchor=north west,inner sep=0] at (0,0) {\includegraphics[width=0.99\columnwidth]{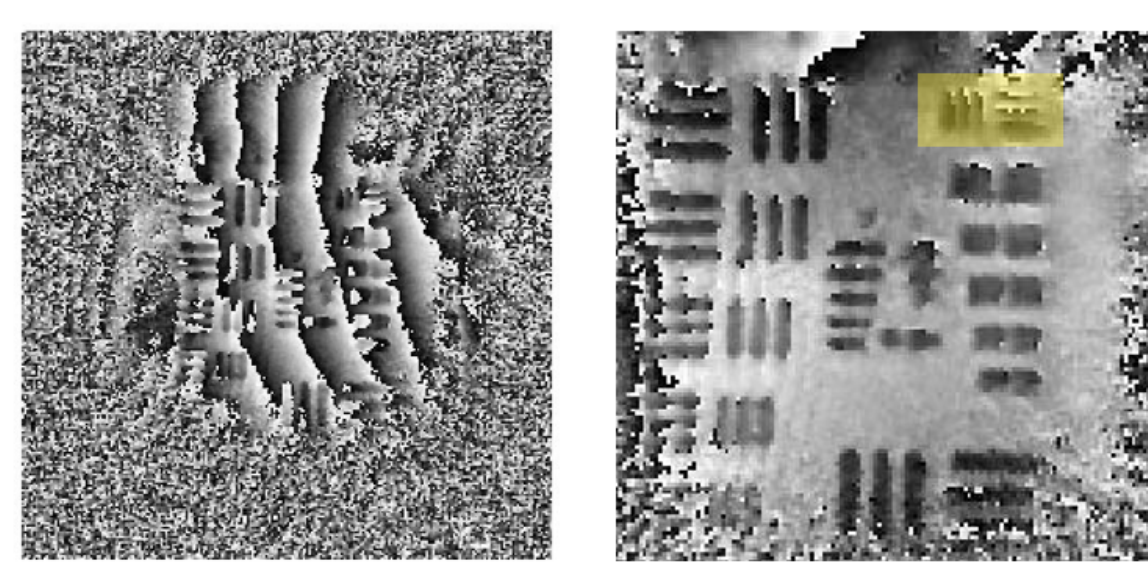}};
      \draw (0.23,-0.33) node [below right=1.25mm, circle, inner sep=0.25mm, fill = white]{\textbf{\textsf{\small{e2}}}};
      \draw (4.15,-0.33) node [below right=1.25mm, circle, inner sep=0.25mm, fill = white]{\textbf{\textsf{\small{f2}}}};
      \filldraw[fill=white] (0.245,-3.19) rectangle (3.445,-3.49);
      \draw (0.545,-3.36) node {$-\pi$};
      \draw (3.245,-3.36) node {$\pi$};
           \shadedraw[left color=black,right color=white,draw=yellow] (0.895,-3.29) rectangle (2.995,-3.39);
      \filldraw[fill=white] (0.3+3.78,-3.215) rectangle (3.5+3.78,-3.515);
      \draw (0.6+3.78,-3.385) node {$-\pi$};
      \draw (3.3+3.78,-3.385) node {$\pi$};
           \shadedraw[left color=black,right color=white,draw=yellow] (0.95+3.78,-3.315) rectangle (3.05+3.78,-3.415);
\end{tikzpicture}
\end{minipage}
\caption{
\textbf{Phase retrieval experimental results with GD FMC source and SD detector.} Photo of the investigated test chart in transmission (\textbf{a1}) and reflection (\textbf{a2}) modes;
reconstructed amplitudes (\textbf{b1},\,\textbf{b2}) with enlarged fragments (\textbf{c1},\,\textbf{c2}); measured datasets of intensities (\textbf{d1},\,\textbf{d2}); reconstructed phases: before (\textbf{e1},\,\textbf{e2}) and after (\textbf{f1},\,\textbf{f2}) beam collimation via physical adjustment (\textbf{e1},\,\textbf{f1}) or numerical processing (\textbf{e2},\,\textbf{f2}). Yellow boxes in (\textbf{c1},\,\textbf{f2}) designate maximally resolvable element on the reconstructed images and determine the resolution. Images  (\textbf{a1},\,\textbf{b1},\,\textbf{c1},\,\textbf{e1},\,\textbf{f1}) are adapted from~\cite{petrov2020terahertz-DH} with the permission of Optica Publishing Group}
\label{fig:GD_FMC}\vspace*{-5.8pt} 
\end{figure*}

Layouts of unconventional data acquisition setups, displayed in Fig.~\ref{fig:setup_configurations}, exemplify the transmissive mode; however, these concepts can also be applied to the investigation of reflective objects. A setup with divergent beam illumination~\cite{claus2017iterative, wagatsuma2020phase} allows effective utilization of the SBP by specifying optimal FOV for each registration plane, thereby providing improved resolution. In this case, AS~CSBP~\cite{kozacki2015angular, kozacki2016angular} can be implemented, allowing for optimal sampling and FOV for each diffraction pattern without the need for zero padding, which minimizes computational complexity. This setup is particularly advantageous when the emitted THz wavefront is initially divergent (as illustrated in Fig.~\ref{fig:GD_FMC}e1), as it simplifies data acquisition by eliminating the need for beam collimation.
Another unconventional setup configuration involves replacing the mechanical translation stage with a focus-tunable lens~\cite{mosso2015complex}. This approach has great potential for application with tunable lenses~\cite{katyba2023tunable} and stretchable devices~\cite{radivon2024expanding,li2022stopdms,guo2024tunable} designed for THz range operation. Among the benefits are increased resistance to axial misalignments and expedited data acquisition compared to systems relying on mechanical translation. However, an additional scaling procedure for the recorded diffraction patterns is required.
Finally, a 4f telecentric system can be implemented to examine large objects in the THz range, particularly when detectors with a limited FOV are utilized. In this approach, the longitudinal step of detector displacement can be determined through a scaling transformation $\Delta \tilde{z} = \Delta z (\frac{f_2}{f_1})^2$~\cite{papazoglou2008in-line,abdollahpour2011four-dimensional}. The 4f-setup is energy-demanding, requiring an expanded THz beam and a wide-aperture lens. While designing a wide-aperture lens with high precision and minimal surface roughness presents challenges in the visible range, these requirements are less strict in the THz range.

\subsubsection{Resolution in transmission and reflection modes}
\label{sec:resolution}

A series of experiments on THz PR using GD FMC as the source and SBD as the detector were carried out in both transmission and reflection modes. The parameters of the equipment used are detailed in the Table~\ref{tab:acquisition}, row 3. These experiments utilized a 1951 USAF test chart to quantitatively estimate the resolution level of the reconstructed field. The photos of the investigated object taken in transmission and reflection are respectively shown in Fig.~\ref{fig:GD_FMC}a1 and Fig.~\ref{fig:GD_FMC}a2. The resolution, $R$, in line pair per mm, is related to the element ($El$) and group numbers ($Gr$) as given by the following equation~\cite{petrov2020terahertz-DH}: 
\begin{equation}
    R [\text{mm}^{-1}] = 2^{\left(Gr + \frac{El-1}{6}\right)}
    \label{eq:resolution}
\end{equation}

In transmission mode, 11 intensity patterns (Fig.~\ref{fig:GD_FMC}d1) were captured with the first measurement plane located at a distance of $z_1 = 15$ mm from the object, and subsequent planes spaced by $\Delta z = 13$ mm~\cite{petrov2020terahertz-DH}. 
The emitted beam was expanded to approximately $80\times80$~mm to illuminate the object. Initial phase extraction indicated a divergence of the illuminating beam with a quasi-spherical phase distribution (Fig.~\ref{fig:GD_FMC}e1), necessitating further adjustments to achieve a collimated wavefront. By using a beam-shaping unit between the emission source and the object plane, a series of gradual corrections were made to control the beam divergence. This process resulted in obtaining the collimated wavefront, enabling the reconstruction shown in Fig.~\ref{fig:GD_FMC}b1, c1, f1 with a resolution of $R = 0.63$ lines$\slash$mm ($1.52\lambda$) achieved by distinguishing element 3 in group $-1$ of the test chart.  


In reflection configuration of a setup with BS and with the application of HDR detection~\cite{petrov2020terahertz}, 27 intensity distributions were recorded with $z_1 = 72$~mm and $\Delta z = 5$~mm (Fig.~\ref{fig:GD_FMC}d2). With the increased distance $z_1$ induced by the presence of BS (Fig.~\ref{fig:setup_configurations}b1), achievement of alignment of the object perpendicular to the optical axis becomes challenging. This misalignment leads to imperfect phase profiles, as shown in Fig.~\ref{fig:GD_FMC}e2. Subsequently, numerical post-processing can be utilized for tilt correction (Fig.~\ref{fig:GD_FMC}f2). In the reflection setup, element 1 in group $-1$ was resolved, providing a lateral resolution of $R =  0.5$~lines/mm ($1.92\lambda$), what is caused by more distant location of the detection planes, in which the proportion of high spatial frequencies decreases.


\section{Numerical data processing}


\subsection{PR Algorithms overview}

\begin{table*}[t!]
\footnotesize\linespread{1.40}\selectfont
\centering
\caption{\label{tab:overview_THz_MP} Overview of MP PR algorithms implemented in the THz range}\vspace{-8.65pt} 
\begin{tabular}{p{1.6 cm} p{1 cm} c p{6.8 cm} p{4.8 cm}}

\specialrule{0.57pt}{0pt}{0pt} 
\textbf{Enhancement} & \textbf{Ref.} & \textbf{Year} & \textbf{Algorithm Essence \& Features} & \textbf{Object \& Application} \\
\specialrule{0.23pt}{0pt}{0pt}

\scalebox{0.8}{\textcircled{\hspace{0.15em}$\checkmark$}} & \refnum{hislop2009phase} & 2009 & 2 measurement planes &
Thumbtack
\\

\fullcircConvergence & \refnum{xing2021improved} & 2021 & SBMIR-U$^{*}$: unordered propagations, similar to~\cite{binamira2019accelerated}
& Polystyrene circular
ring
\\
\fullcircConvergence \quad |~\fullcircSimplicity~\fullcircAcqRate & \refnum{tsiplakova2023algorithm} & 2023 & SBMIR-U$^{*}$, OTG data acquisition
& Polypropylene phase object %
\\
\fullcircConvergence & \refnum{xing2022enhanced} & 2022 & UE-MP PR$^{*}$: unequal intervals between measurement planes
&  High-density polyethylene phase objects 
\\
\fullcircPrecision \quad |~\fullcircSNR
& \refnum{hu2015research} & 2015 & Positive absorption constraint; 2 measurement planes
& Metal engravings on Teflon plate
\\
\fullcircPrecision \quad |~\fullcircContrast
& \refnum{rong2021transport} & 2021 & US-TIE: universal solution to transport of intensity equation
& Polypropylene phase object, cicada wing\\
\fullcircPrecision \quad |~\fullcircElimination
& \refnum{tian2026terahertz} & 2025 & US-TIE
& Structured THz beams with singularities \\
\multirow[t]{2}{*}{\fullcircPrecision \quad |~\fullcircConvergence~\fullcircCompEff~\fullcircElimination~\fullcircSNR~\fullcircContrast} & \refnum{kumar2025computational} & \multirow[t]{2}{*}{2025} & \multirow[t]{2}{*}{Modified Quasi-Newton optimization} & Polypropylene phase object, dragonfly and wasp wings, leaf, metallic gear wheel \\
\fullcircResol & \refnum{li2016resolution} & 2016 & Sub-pixel sampling; 2 measurement planes
& Resolution chart, pattern on quartz slide
\\
\multirow[t]{2}{*}{\fullcircResol \quad |~\fullcircFOV~\fullcircElimination} 
& \refnum{li2022subwavelength} & \multirow[t]{2}{*}{2022} & \multirow[t]{2}{*}{SBMIR\,$+$\,ePIE: ptychography via longitudinal shifts} 
& Dragonfly wing, resolution chart, \newline polypropylene phase object
\\
\multirow[t]{2}{*}{\fullcircResol \quad |~\fullcircFOV~\fullcircElimination~\fullcircSNR} & \refnum{li2024dual} & \multirow[t]{2}{*}{2024} & Dual-plane synthetic aperture PR with pulsed 
THz FEL; regularization by total variation and absorption constraint & \multirow[t]{2}{*}{Tail fin, dragonfly wing, resolution chart}
\\
\fullcircElimination \quad |~\fullcircResol 
& \refnum{valzania2019coherent} & 2019 & SBMIR, separation of transmission functions
& Hidden objects behind glass fiber
\\
\fullcircElimination \quad |~\fullcircSimplicity 
& \refnum{tsiplakova2023terahertz,tsiplakova2024multiple} & 2023 & SBMIR-I: saturated data inpainting
& Metallic shuriken, in reflection
\\
\multirow[t]{2}{*}{\fullcircElimination \quad |~\fullcircAcqRate} & \refnum{yan2025flyscan} & \multirow[t]{2}{*}{2025} & Regular MP alternating projection; total variation regularized optimization; OTG-HWA data acquisition
& \multirow[t]{2}{*}{Tail fin, resolution chart, mouse brain}
\\
\fullcircSimplicity \quad |~\fullcircPrecision & \refnum{petrov2012thefeatures} & 2012 & Object transit plane,
measurement planes selection criteria &
Numerical simulation
\\
\specialrule{1.02pt}{0pt}{0pt}
\end{tabular} 
\begin{minipage}{\linewidth}
\vspace{0.5\baselineskip}  
\setlength{\parindent}{0pt}
{\scriptsize\sffamily\linespread{1.6}\selectfont
Symbol 
{\textcircled{\hspace{0.15em}$\checkmark$}} means first implementation. Colored circles represent the enhanced features:
\textcolor{myConvergence}{convergence rate}~\fullcircConvergence, 
\textcolor{myPrecision}{accuracy}~\fullcircPrecision,
\textcolor{myResolution}{resolution}~\fullcircResol,
\textcolor{myContrast}{contrast}~\fullcircContrast,
\textcolor{myElimination}{undesirable effects elimination (cross-talks, wavefront perturbations, etc.)}~\fullcircElimination,
\textcolor{myParamAuto}{parameters auto-/pre-selection}~\fullcircParamAuto, 
\textcolor{myCompEff}{computational efficiency}~\fullcircCompEff,
\textcolor{myFOV}{FOV}~\fullcircFOV,
\textcolor{mySNR}{SNR}~\fullcircSNR,
\textcolor{myAcqRate}{acquisition rate}~\fullcircAcqRate, and
\textcolor{mySimplicity}{measurements optimization}~\fullcircSimplicity. 
\par}
\end{minipage}
\end{table*}

\begin{table*}[t!]
\footnotesize\linespread{1.30}\selectfont
\centering
\caption{\label{tab:overview_THz_non_MP} Overview of non-MP PR algorithms implemented in the THz range}\vspace{-8.35pt} 

\begin{tabular}{p{1.6 cm} p{1 cm} >{\centering\arraybackslash}p{0.62 cm} p{6.8 cm} p{4.8 cm}} 
\specialrule{0.57pt}{0pt}{0pt} 
\textbf{Enhancement} & \textbf{Ref.} & \textbf{Year} & \textbf{Algorithm Essence $\&$ Features} & \textbf{Object \& Application} \\
\specialrule{0.28pt}{0pt}{0pt}
\scalebox{0.8}{\textcircled{\hspace{0.15em}$\checkmark$}}
& \refnum{gao2013realization} & 2013 & Modified Fienup Fourier PR algorithm
& Metallized pattern on plastic card 
\\
\multirow[t]{2}{*}{\scalebox{0.8}{\textcircled{\hspace{0.15em}$\checkmark$}} ~\,|~\fullcircFOV~\fullcircResol~\fullcircElimination}
& \refnum{valzania2018terahertz} & \multirow[t]{2}{*}{2018} & \multirow[t]{2}{*}{ePIE: extended ptychographic iterative engine}
& In transmission; Siemens star,\newline  Polypropylene slab with engravings
\\


\scalebox{0.8}{\textcircled{\hspace{0.15em}$\checkmark$}} ~\,|~\fullcircElimination~\fullcircPrecision~\fullcircContrast
& \refnum{cheng2023application} & 2023 & Support PR YOLOv5-ROI*
& Image segmentation 
\\


\fullcircPrecision \quad |~\fullcircSNR
& \refnum{hu2014research} & 2014 &
PR with object-plane constraints and expansion methods
& Metal engravings on Teflon plate
\\
\fullcircPrecision \quad |~\fullcircConvergence 
~\fullcircParamAuto
~\fullcircElimination 
~\fullcircResol 
~\fullcircSNR 
& \refnum{zhao2019iterative} & 2019 & Off-axis DH with PR
& Polypropylene plate with resolution chart
\\
\fullcircPrecision 
& \refnum{xiang2024amplitude} & 2024 & (Un)supervised physics-informed deep learning PR 
& Metal apertures and objects in transmission 
\\
\fullcircPrecision \quad |~\fullcircElimination~\fullcircSNR & \refnum{xiang2024reconstructionpartiallyoccludedobjects} & 2024 & Physics-informed deep learning
& Objects which partially obscure each other
\\
\fullcircResol \quad |~\fullcircFOV & \refnum{rong2014dragonfly} & 2014 & Extrapolation beyond the detection area
& Dragonfly hindwing
\\
\fullcircResol \quad |~\fullcircFOV & \refnum{rong2015terahertz} & 2015 & Extrapolation beyond the detection area, sub-pixel sampling 
& Biological samples, steel screwdriver blade
\\
\fullcircResol \quad |~\fullcircFOV~\fullcircElimination 
& \refnum{huang2017continuous-wave, huang2017terahertz} & 2017 & PR with synthetic aperture and autofocusing
& Two-stacked object: pins on a foam plate
\\

 \multirow{1}{*}{\fullcircResol \quad |~\fullcircElimination} & \multirow{1}{*}{\refnum{li2019sparsity}} & \multirow{1}{*}{2019} & Sub-wavelength sparsity-based basic \& multiple constraints & \multirow{1}{*}{Dragonfly wing, bauhinia leaf}
\\

 \multirow{1}{*}{\fullcircResol  \quad |~\fullcircPrecision~\fullcircConvergence} & \multirow{1}{*}{\refnum{li2021resolution}} & \multirow{1}{*}{2021} & Sub-wavelength sparse positive absorption \& extrapolation & \multirow{1}{*}{Dragonfly wing}
\\

\multirow{1}{*}{\fullcircResol \quad |~\fullcircElimination} & \multirow{1}{*}{\refnum{wang2023high}} & \multirow{1}{*}{2023} & PR with weight frequency-domain diagonal extension 
& \multirow{1}{*}{Copper foil rings on Teflon board}
\\

\multirow[t]{2}{*}{\fullcircResol \quad |~\fullcircElimination} & \refnum{liu2025total} & \multirow[t]{2}{*}{2025} & \multirow[t]{2}{*}{In-line DH with total variation extrapolation PR} & Siemens
star, polypropylene phase object, \newline dragonfly wing \\
\multirow[t]{2}{*}{\fullcircParamAuto 
\quad |~\fullcircContrast}
& \refnum{hu2016support-domain} & \multirow[t]{2}{*}{2016} & Support-domain constrained PR: threshold segmentation and morphological filtering & \multirow[t]{2}{*}{Nonisolated objects}
\\
\multirow[t]{2}{*}{\fullcircCompEff 
\quad |~\fullcircParamAuto 
~\fullcircConvergence
~\fullcircSNR}
& \refnum{junkin2013planar} & \multirow[t]{2}{*}{2013} & Plane-to-Plane~\cite{anderson1985new} $+$ Hybrid-Input-Output~\cite{fienup1982phase} $+$ \newline Successive Over-Relaxation, Graphics card utilization & Antenna phase pattern retrieval \newline 186\,GHz, numerical modelling 
\\
\fullcircFOV & \refnum{rong2020continuous-wave,tang2020terahertz} & 2020 & ePIE
& In reflection; Metallic ruler, embossed coin
\\
\fullcircFOV \quad |~\fullcircElimination
& \refnum{wang2020multi-layered} & 2020 & ePIE extended to a pair of stacked planar objects & Multi-layered object
\\
 

\fullcircSNR \quad |~\fullcircSimplicity & \refnum{xiang2022terahertz} & 2022 & ePIE using a diffraction-free beam & Polymer phase object, THz axicon
\\
\specialrule{1.02pt}{0pt}{0pt}
\end{tabular}
\begin{minipage}{\linewidth}
\vspace{0.5\baselineskip}  
\setlength{\parindent}{0pt}
{\scriptsize\sffamily\linespread{1.6}\selectfont
Symbol 
{\textcircled{\hspace{0.15em}$\checkmark$}} means first implementation. Colored circles represent the enhanced features:
\textcolor{myConvergence}{convergence rate}~\fullcircConvergence, 
\textcolor{myPrecision}{accuracy}~\fullcircPrecision,
\textcolor{myResolution}{resolution}~\fullcircResol,
\textcolor{myContrast}{contrast}~\fullcircContrast,
\textcolor{myElimination}{undesirable effects elimination (cross-talks, wavefront perturbations, etc.)}~\fullcircElimination,
\textcolor{myParamAuto}{parameters auto-/pre-selection}~\fullcircParamAuto, 
\textcolor{myCompEff}{computational efficiency}~\fullcircCompEff,
\textcolor{myFOV}{FOV}~\fullcircFOV,
\textcolor{mySNR}{SNR}~\fullcircSNR,
\textcolor{myAcqRate}{acquisition rate}~\fullcircAcqRate, and
\textcolor{mySimplicity}{measurements optimization}~\fullcircSimplicity. 
\par}
\end{minipage}
\end{table*}

\begin{figure*}[ht]
\centering
\scalebox{0.7775}{
\begin{tikzpicture}\node[anchor=north west,inner sep=0] at (0,0)
{\includegraphics[width = 0.90\textwidth]{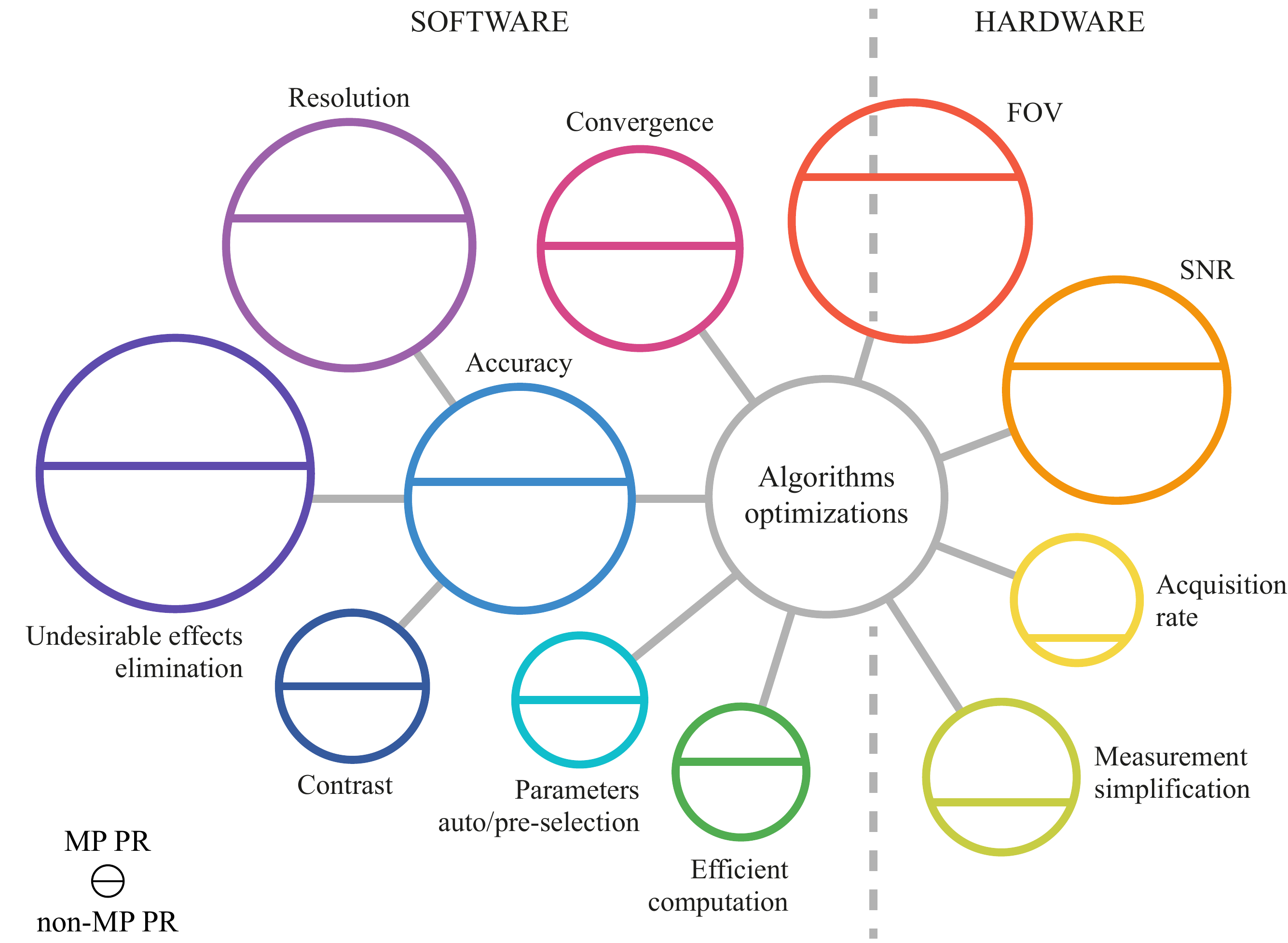}};

\draw (6.83,-1.76) node [below right=1.25mm]{\kern1.65pt\refnum{xing2021improved}};
\draw (6.21,-2.20) node [below right=1.25mm]{\kern1.65pt\refnum{xing2022enhanced,tsiplakova2023algorithm,kumar2025computational}};

\draw (6.61,-2.83) node [below right=1.25mm]{\kern1.65pt\refnum{gan2021phaseless,zhao2019iterative}};
\draw (6.61,-3.27) node [below right=1.25mm]{\kern1.65pt\refnum{li2021resolution,junkin2013planar}};

\draw (1.44,-3.90) node [below right=1.25mm]{\kern1.65pt\refnum{valzania2019coherent}};
\draw (0.82,-4.34) node [below right=1.25mm]{\kern1.65pt\refnum{tsiplakova2023terahertz,li2024dual,yan2025flyscan}};
\draw (0.52,-4.78) node [below right=1.25mm]{\kern1.65pt\refnum{li2022subwavelength,tsiplakova2024multiple,kumar2025computational,tian2026terahertz}};

\draw (0.52,-5.41) node [below right=1.25mm]{\kern1.65pt\refnum{zhao2019iterative, huang2017continuous-wave, cheng2023application, valzania2018terahertz}};
\draw (0.60,-5.85) node [below right=1.25mm]{\kern1.65pt\refnum{wang2020multi-layered,wang2023high,xiang2024reconstructionpartiallyoccludedobjects,huang2017terahertz}};
\draw (1.13,-6.29) node [below right=1.25mm]{\kern1.65pt\refnum{li2019sparsity,liu2025total}};

\draw (3.15,-1.46) node [below right=1.25mm]{\kern1.65pt\refnum{li2016resolution,valzania2019coherent}};
\draw (3.15,-1.90) node [below right=1.25mm]{\kern1.65pt\refnum{li2024dual,li2022subwavelength}};

\draw (2.85,-2.54) node [below right=1.25mm]{\kern1.65pt\refnum{gan2021phaseless, zhao2019iterative, rong2014dragonfly, huang2017continuous-wave}};
\draw (2.54,-2.98) node [below right=1.25mm]{\kern1.65pt\refnum{li2021resolution,valzania2018terahertz,wang2023high,huang2017terahertz}};
\draw (2.93,-3.41) node [below right=1.25mm]{\kern1.65pt\refnum{rong2015terahertz, li2019sparsity, liu2025total}};

\draw (5.12,-4.54) node [below right=1.25mm]{\kern1.65pt\refnum{petrov2012thefeatures,hu2015research}};
\draw (4.82,-4.98) node [below right=1.25mm]{\kern1.65pt\refnum{rong2021transport,kumar2025computational,tian2026terahertz}};

\draw (4.99,-5.57) node [below right=1.25mm]{\kern1.65pt\refnum{gan2021phaseless, zhao2019iterative, xiang2024reconstructionpartiallyoccludedobjects}};
\draw (4.82,-6.01) node [below right=1.25mm]{\kern1.65pt\refnum{
li2021resolution,cheng2023application,xiang2024amplitude}};
\draw (5.43,-6.45) node [below right=1.25mm]{\kern1.65pt\refnum{hu2014research}};

\draw (5.91,-7.48) node [below right=1.25mm]{\kern1.65pt\refnum{zhao2019iterative, hu2016support-domain}};
\draw (6.12,-8.13) node [below right=1.25mm]{\kern1.65pt\refnum{junkin2013planar}};

\draw (7.99,-8.22) node [below right=1.25mm]{\kern1.65pt\refnum{kumar2025computational}};

\draw (7.77,-8.88) node [below right=1.25mm]{\kern1.65pt\refnum{gan2021phaseless,junkin2013planar}};

\draw (3.19,-7.32) node [below right=1.25mm]{\kern1.65pt\refnum{rong2021transport,kumar2025computational}};
\draw (3.19,-7.95) node [below right=1.25mm]{\kern1.65pt\refnum{hu2016support-domain,cheng2023application}};

\draw (9.95,-1.46) node [below right=1.25mm]{\kern1.65pt\refnum{li2024dual,li2022subwavelength}};

\draw (9.1,-2.15) node [below right=1.25mm]{\kern1.65pt\refnum{rong2014dragonfly}};
\draw (9.1,-2.59) node [below right=1.25mm]{\kern1.65pt\refnum{rong2015terahertz}};

\draw (9.95,-2.10) node [below right=1.25mm]{\kern1.65pt\refnum{huang2017continuous-wave,valzania2018terahertz}};
\draw (9.95,-2.54) node [below right=1.25mm]{\kern1.65pt\refnum{wang2020multi-layered, rong2020continuous-wave}};
\draw (9.95,-2.98) node [below right=1.25mm]{\kern1.65pt\refnum{huang2017terahertz, tang2020terahertz}};

\draw (12.35,-3.22) node [below right=1.25mm]{\kern1.65pt\refnum{hu2015research}};
\draw (12.04,-3.66) node [below right=1.25mm]{\kern1.65pt\refnum{li2024dual,kumar2025computational}};

\draw (11.82,-4.27) node [below right=1.25mm]{\kern1.65pt\refnum{gan2021phaseless,zhao2019iterative,junkin2013planar}};
\draw (12.13,-4.76) node [below right=1.25mm]{\kern1.65pt\refnum{xiang2022terahertz,xiang2024reconstructionpartiallyoccludedobjects}};
\draw (12.35,-5.20) node [below right=1.25mm]{\kern1.65pt\refnum{hu2014research}};

\draw (11.58,-6.59) node [below right=1.25mm]{\kern1.65pt\refnum{tsiplakova2023algorithm,yan2025flyscan}};

\draw (10.70,-8.25) node [below right=1.25mm]{\kern1.65pt\refnum{petrov2012thefeatures,tsiplakova2023algorithm}};
\draw (10.70,-8.68) node [below right=1.25mm]{\kern1.65pt\refnum{tsiplakova2023terahertz,tsiplakova2024multiple}};

\draw (11.01,-9.22) node [below right=1.25mm]{\kern1.65pt\refnum{xiang2022terahertz}};

\end{tikzpicture}}
\caption{\textbf{Library of PR algorithms implemented in the THz range.} The algorithms are categorized by the specific enhancements they provide. The upper and lower sections of the circles represent the MP and non-MP PR algorithms, respectively } 
\label{fig:algorithms_comparison}
\end{figure*}

Table~\ref{tab:overview_THz_MP} summarizes MP PR algorithms implemented in the THz frequency range~\cite{hislop2009phase,hu2015research,li2016resolution,xing2021improved,rong2021transport,xing2022enhanced,tsiplakova2023algorithm,li2024dual,li2022subwavelength,kumar2025computational,tian2026terahertz,petrov2012thefeatures,valzania2019coherent,tsiplakova2023terahertz,yan2025flyscan,tsiplakova2024multiple}, while Table~\ref{tab:overview_THz_non_MP} presents non-MP ones~\cite{gao2013realization,cheng2023application,valzania2018terahertz,zhao2019iterative,rong2014dragonfly,hu2016support-domain,huang2017continuous-wave,li2021resolution,junkin2013planar,wang2020multi-layered,rong2020continuous-wave,xiang2022terahertz,wang2023high,xiang2024amplitude,xiang2024reconstructionpartiallyoccludedobjects,huang2017terahertz,hu2014research,rong2015terahertz,li2019sparsity,tang2020terahertz,liu2025total}.\\ Some of these algorithms are based on or inherit principles from classic works~\cite{anderson1985new,fienup1982phase}. Selected non-MP PR algorithms, including single-plane (SP) and ptychographic methods, are noteworthy, as many enhancement principles were initially demonstrated through them and can be further adapted for application to THz MP PR methods. Both tables list algorithm enhancements (listed in order of significance for each work), the year of implementation, and a brief description of the algorithm along with the types of objects it was applied to. 
To enhance reader-friendliness, we highlight one main enhancement (shown in the left column of these tables) and sort works by this significant improvement. The icon ``first implementation'' highlights works that demonstrate the technique's initial application  or introduce fundamentally novel directions in THz PR imaging. Additionally, we provide a bibliographic map (Fig.~\ref{fig:algorithms_comparison}) referencing all works related to each enhancement.

In Table~\ref{tab:overview_Vis}, we introduce additional MP PR algorithms originally developed for the visible range~\cite{wagatsuma2020phase,mosso2015complex,zhang2007phase,falaggis2013accelerated,falaggis2014reduction,falaggis2015hybrid,buco2019enhanced,xu2022enhanced,xu2021enhancing,guo2018fast-converging,shen2018complex,rodrigo2010multi-stage,liu2015iterative,chen2021improving,sha2024multi,zhou2022fast,zhang2017adaptive,shen2018noise,huang2021multiplane,yeo2021super,wang2018phase,wei2018frequency,wen2022phase,jamal2020practical,guo2018method,guo2018adaptive,zhang2024robust,chang2021large-scale,zhang2020noise,shen2017two,petrov2010phase,petrov2011image,noom2014lensless,lingel2014benchmark} that are promising for THz implementation, selected due to their reported algorithmic improvements and straightforward adaptations to standard PR setups. 

\begin{table*}[!ht]
\footnotesize
\centering
\caption{\label{tab:overview_Vis} Overview of multiple intensity PR algorithms in the visible range, prospective for implementation in the THz range}
\vspace{-7.35pt} 
\tabfourtrue 
\begin{tabular}{p{1.6 cm} c c p{11 cm} } 
\specialrule{0.57pt}{0pt}{0pt} 
\textbf{Enhancement} & \textbf{Ref.} & \textbf{Year} & \textbf{Algorithm and Features} \\
\specialrule{0.23pt}{0pt}{0pt}\

\vspace{-8pt}\fullcircConvergence & \citenum{zhang2007phase} & 2007 & Wave-front-modulation-based PR algorithm \\

\fullcircConvergence & \citenum{falaggis2013accelerated} & 2013 & R-SBMIR (relaxation strategy), MR-SBMIR (multi-resolution strategy) \\ 

\fullcircConvergence & \citenum{falaggis2014reduction,falaggis2015hybrid} & 2014, 2015 & Deterministic-iterative MP PR \\

\fullcircConvergence & \citenum{buco2019enhanced} & 2019 & SBMIR-ASC (with adaptive support constraint) \\
 
\fullcircConvergence & \citenum{xu2022enhanced} & 2022 & SBMIR using holographic illumination instead of plane wave; smooth objects\\
 
\fullcircConvergence & \citenum{xu2021enhancing} & 2023 & SBMIR-UE (unequal intervals); implemented in THz~\cite{xing2022enhanced} \\

\fullcircConvergence \quad |~\fullcircContrast & \citenum{guo2018fast-converging} & 2018 & Weighted feedback MP PR \\

\fullcircConvergence \quad |~\fullcircSNR~\fullcircContrast & \citenum{shen2018complex} & 2018 & PR with reference; weighted estimation formula to suppress speckle noise \\


\fullcircPrecision & \citenum{rodrigo2010multi-stage,liu2015iterative} & 2010, 2015 & Gyrator transform multiple intensity PR \\

\fullcircPrecision \quad |~\fullcircElimination & \citenum{chen2021improving} & 2021 &  SBMIR-PE (physical parameters estimation) \\

\fullcircPrecision \quad |~\fullcircSNR~\fullcircElimination & \citenum{sha2024multi} & 2024 & Multi-Frame Holograms Batched Optimization \\

\fullcircPrecision \quad |~\fullcircParamAuto~\fullcircConvergence~\fullcircSNR & \citenum{zhou2022fast} &2022 & Auto-positioning algorithm based on subdivision search; increasing intervals measurements\\

\fullcircPrecision \quad |~\fullcircParamAuto~\fullcircConvergence & \citenum{wagatsuma2020phase} & 2020 & PR using axial diffraction patterns and PIE; planar and spherical illuminations; unordered propagations \\



\fullcircResol \quad |~\fullcircParamAuto~\fullcircSNR~\fullcircElimination & \citenum{zhang2017adaptive} & 2017& Adaptive pixel-super-resolved PR: adaptive relaxation strategy $+$ auto positional error correction \\ 

\fullcircResol \quad |~\fullcircSNR~\fullcircParamAuto & \citenum{shen2018noise} & 2018 & Pixel-super-resolved multi-image PR; autofocusing \\

\fullcircResol \quad |~\fullcircFOV & \citenum{huang2021multiplane} & 2021 & Self-extrapolation beyond the detection area 
\\

\fullcircResol \quad |~\fullcircCompEff & \citenum{yeo2021super} & 2021 & Amplitude flow variant update scheme $+$ shifted Fresnel propagator; similar to~\cite{wang2018phase, wei2018frequency} \\ 

\fullcircResol \quad |~\fullcircContrast & \citenum{wen2022phase} & 2022 & Dynamic linear combination of images; weight coefficients; similar to \cite{jamal2020practical},~\cite{falaggis2013accelerated} \\


\fullcircElimination \quad |~\fullcircSimplicity & \citenum{guo2018method} & 2018 & MP PR based on Fourier alignment to correct tilted illumination effect \\


\fullcircParamAuto \quad |~\fullcircContrast~\fullcircResol & \citenum{guo2018adaptive} & 2018 & MP PR with auto-focusing: 
speckle imaging with sharpness quantification function \\

\fullcircParamAuto \quad |~\fullcircConvergence~\fullcircSNR & \citenum{zhang2024robust} & 2024 & CSD-HIO (Compressed support detection and hybrid input-output algorithm) \\


\fullcircCompEff & \citenum{jamal2020practical} & 2020 & SBMIR-SP$^{*}$ (simultaneous propagation); Graphics card \\

\fullcircCompEff \quad |~\fullcircSNR & \citenum{chang2021large-scale} &2021 & Extension of PNP-GAP (plug-and-play, generalized-alternating-projection); large scale PR \\


\fullcircSNR \quad |~\fullcircContrast & \citenum{zhang2020noise} & 2020 &  Multiple intensity PR based on structural patch decomposition \\

\fullcircSNR & \citenum{shen2017two}  & 2017 & PR based on the Pauta criterion and the smoothness constraint \\


\fullcircAcqRate \quad |~\fullcircSimplicity & \citenum{petrov2010phase,petrov2011image} & 2010, 2011 & Multiple wavelengths $+$ MP PR \\

\fullcircAcqRate \quad |~\fullcircSimplicity & \citenum{noom2014lensless} & 2014 &  Multiple wavelengths PR \\

\fullcircAcqRate & \citenum{mosso2015complex} & 2015 &  Focus-tunable lens, SBMIR \\

\fullcircSimplicity & \citenum{lingel2014benchmark} & 2014 & A benchmark system for the evaluation of selected phase retrieval methods \\

\specialrule{1.02pt}{0pt}{0pt}
\end{tabular}
\begin{minipage}{\linewidth}
\vspace{0.95\baselineskip} 

\setlength{\parindent}{0pt}
{\scriptsize\sffamily\linespread{1.15}\selectfont
Colored circles represent the enhanced features:
\textcolor{myConvergence}{convergence rate}~\fullcircConvergence, 
\textcolor{myPrecision}{accuracy}~\fullcircPrecision,
\textcolor{myResolution}{resolution}~\fullcircResol,
\textcolor{myContrast}{contrast}~\fullcircContrast,
\textcolor{myElimination}{undesirable effects elimination (cross-talks, wavefront perturbations, etc.)}~\fullcircElimination,
\textcolor{myParamAuto}{parameters auto-/pre-selection}~\fullcircParamAuto, 
\textcolor{myCompEff}{computational efficiency}~\fullcircCompEff,
\textcolor{myFOV}{FOV}~\fullcircFOV,
\textcolor{mySNR}{SNR}~\fullcircSNR,
\textcolor{myAcqRate}{acquisition rate}~\fullcircAcqRate~, and
\textcolor{mySimplicity}{measurements optimization}~\fullcircSimplicity.}
\end{minipage}
\vspace*{12pt} 
\end{table*}

\subsection{Family of SBMIR algorithms}
In this section, we will focus on one of the iterative MP PR algorithms, SBMIR introduced in ref.~\cite{pedrini2005digital}, along with a review of its modifications. All SBMIR-type algorithms rely on iterating three main steps to retrieve the object transmission or reflection function $\boldsymbol{o} \in \mathbb{C}^N$.\looseness=-1 

\begin{enumerate}
    \item \textit{Propagation of the object function to one of the $\boldsymbol{K}$ measurement planes.} This can be obtained with the matrix implementing the scalar Green's function for propagation in a homogeneous medium (typically air). If $N$ pixels of the object function have to be recovered and propagated to $M$ points on the measurement plane, the Green's matrix is a complex matrix of size $M \times N$. The matrix element propagating between the point $\boldsymbol{r_o}$ on the object plane and $\boldsymbol{r_k}$ on the $k$-th measurement plane reads:

    \begin{equation}
        \boldsymbol{G}_k[\boldsymbol{r_k}, \boldsymbol{r_o}] \equiv \frac{\exp \left( i2\pi ||\boldsymbol{r_k} - \boldsymbol{r_o}|| /\lambda \right)}{4 \pi ||\boldsymbol{r_k} - \boldsymbol{r_o}||} \, 
    \end{equation}

    where $||\boldsymbol{x}||$ denotes the norm of the generic vector $\boldsymbol{x}$ and $\lambda$ is the wavelength in the propagation medium. Note, that such a matrix formalism allows propagating the field between any pair of arbitrarily oriented planes, and is therefore suited to both transmission and reflection setups.
    The propagation of the estimate $\boldsymbol{\tilde{o}}$ of the object function is modeled by the matrix-vector multiplication

    \begin{equation}
        \boldsymbol{f}_k = \boldsymbol{G}_k \boldsymbol{\tilde{o}} \in \mathbb{C}^{M} \, 
    \end{equation}

    \item \textit{Application of intensity constraint.} In this step, the amplitude of the pixels of $\boldsymbol{f}_k$ whose intensity has been measured is replaced by the measured amplitude $\boldsymbol{g}_k$, while keeping their phase unchanged, as follows:

    \begin{equation}
        \boldsymbol{f}'_k =
        \boldsymbol{f}_k \oslash |\boldsymbol{f}_k| \odot \boldsymbol{g}_k \text{  in the measured region} \, ,
    \end{equation}

    where $|\cdot|$, $\odot$ and $\oslash$ denote the element-wise modulus, product and division operations, respectively.

    \item \textit{Back-propagation to object plane.} After the information available from the $k$-th measurement plane has been applied, the new estimate $\boldsymbol{\tilde{o}'}$ now reads:

    \begin{equation}
        \boldsymbol{\tilde{o}'} = \boldsymbol{G}_k^{\dagger} \boldsymbol{f}'_k \, 
    \end{equation}

    where $\boldsymbol{G}_k^{\dagger}$ is a generalized inverse of $\boldsymbol{G}_k$.
\end{enumerate}

It is noteworthy to stress that the propagated field $\boldsymbol{f}_k$ to the $k$-th plane can be computed for an arbitrary number of pixels and across an arbitrary FOV. While the seminal SBMIR computes $\boldsymbol{f}_k$ solely within the measured FOV, an alternative version of the algorithm (SBMIR-S, `S' means `self-extrapolation') has been proposed~\cite{huang2021multiplane}, which yields an enlarged $\boldsymbol{f}_k$ and results in improved resolution (Table~\ref{tab:overview_THz_MP}). Moreover, intensity constraints can be applied in any arbitrary sequence. It has been demonstrated that using diffraction patterns in a random order improves imaging performance and helps overcome stagnation, leading to the SBMIR-U (`U' means `unordered') algorithm~\cite{xing2021improved,binamira2019accelerated}. Further details on these algorithms, including complete workflow diagrams and implementation specifics, are provided in the Supplementary.

In later years, SBMIR-type algorithms have been supplemented with additional data-analysis routines. The SMBIR-I algorithm~\cite{tsiplakova2023terahertz} was developed to handle saturated pixels --- a typical issue given the low dynamic range of THz detection systems --- in the same fashion as pixels out of the FOV in the SBMIR-S algorithm;  their correct intensity is extrapolated from the information carried by unsaturated pixels. In ref.~\cite{li2022subwavelength}, a SBMIR routine was combined with the PIE algorithm to retrieve both the object transmission function and the wavefront impinging on it.

\begin{table*}[t]
\renewcommand{\arraystretch}{1.3}
\setlength{\aboverulesep}{0pt}\setlength{\belowrulesep}{0pt}
\colorlet{tA}{black!3}\colorlet{tB}{black!7}\colorlet{tC}{black!11}
\centering
\caption{\label{tab:alg_GD+SD} Algorithms examination} 
\vspace{7.5pt} 
\tabfivetrue 
\resizebox{360pt}{!}{%
\begin{tabular}{@{}cccccccccccc@{}}
\toprule
\multirow{2}{*}{No.} & \multicolumn{2}{c}{Distance, mm} & \multirow{2}{*}{$N_z$} & \multirow{2}{*}{$\mathit{NA}$} & \multirow{2}{*}{Method} & \multicolumn{3}{c}{Resolution} & \multicolumn{2}{c}{Convergence} & \multirow{2}{*}{Figure} \\
\cmidrule(lr){2-3}\cmidrule(lr){7-9}\cmidrule(lr){10-11}
 & $z_1$ & $\Delta z$ & & & & $Gr$ & $El$ & $R$, lines/mm & Speed & Iterations & \\
\midrule
1 & \cellcolor{tB} & \cellcolor{tA} & \cellcolor{tC} & \cellcolor{tA} & SBMIR   & \textminus1 & 1 & 0.5 & Slow      & 3000 & \ref{fig:GD_FMC}\,\textbf{(2)} \\
2 & \cellcolor{tB} & \cellcolor{tA} & \cellcolor{tC} & \cellcolor{tA} & SBMIR-U & \textminus1 & 1 & 0.5 & Very Fast & 150  & -- \\
3 & \cellcolor{tB} & \cellcolor{tA} & \cellcolor{tC}\multirow{-3}{*}{27} & \cellcolor{tA}\multirow{-3}{*}{0.83--0.30} & SBMIR-S & \textminus1 & 1 & 0.5 & Moderate & 800 & -- \\
4 & \cellcolor{tB} & \cellcolor{tA} & \cellcolor{tB} & \cellcolor{tC} & SBMIR   & -- & -- & -- & --   & --  & \ref{fig:alg_GD+SD}\,\textbf{d1,\,g1} \\
5 & \cellcolor{tB} & \cellcolor{tA} & \cellcolor{tB} & \cellcolor{tC} & SBMIR-U & \textminus1 & 1 & 0.5 & Fast & 350 & \ref{fig:alg_GD+SD}\,\textbf{c1,\,f1} \\
6 & \cellcolor{tB} & \cellcolor{tA} & \cellcolor{tB}\multirow{-3}{*}{10} & \cellcolor{tC}\multirow{-3}{*}{0.83--0.51} & SBMIR-S & -- & -- & -- & -- & -- & -- \\
7 & \cellcolor{tB} & \cellcolor{tA} & \cellcolor{tC} & \cellcolor{tA} & SBMIR   & -- & -- & -- & -- & -- & \ref{fig:alg_GD+SD}\,\textbf{d2,\,g2} \\
8 & \cellcolor{tB} & \cellcolor{tA} & \cellcolor{tC} & \cellcolor{tA} & SBMIR-U & -- & -- & -- & -- & -- & -- \\
9 & \cellcolor{tB}\multirow{-9}{*}{72} & \cellcolor{tA}\multirow{-9}{*}{5} & \cellcolor{tC}\multirow{-3}{*}{27} & \cellcolor{tA}\multirow{-3}{*}{0.42--0.15} & SBMIR-S & \textminus1 & 1 & 0.5 & Moderate & 500 & \ref{fig:alg_GD+SD}\,\textbf{c2,\,f2} \\
\bottomrule
\end{tabular}}
\par\vspace{18.7pt}
{\scriptsize\raggedright Processing data acquired in reflection setup with GD FMC and SBD\par}
\vspace*{33.9pt} 
\end{table*}

\begin{figure*}[t]
\begin{minipage}[h]{1\linewidth}
\centering
\begin{tikzpicture}
\node[anchor=north west,inner sep=0] at (0,0)
{\includegraphics[width = 0.98\textwidth]{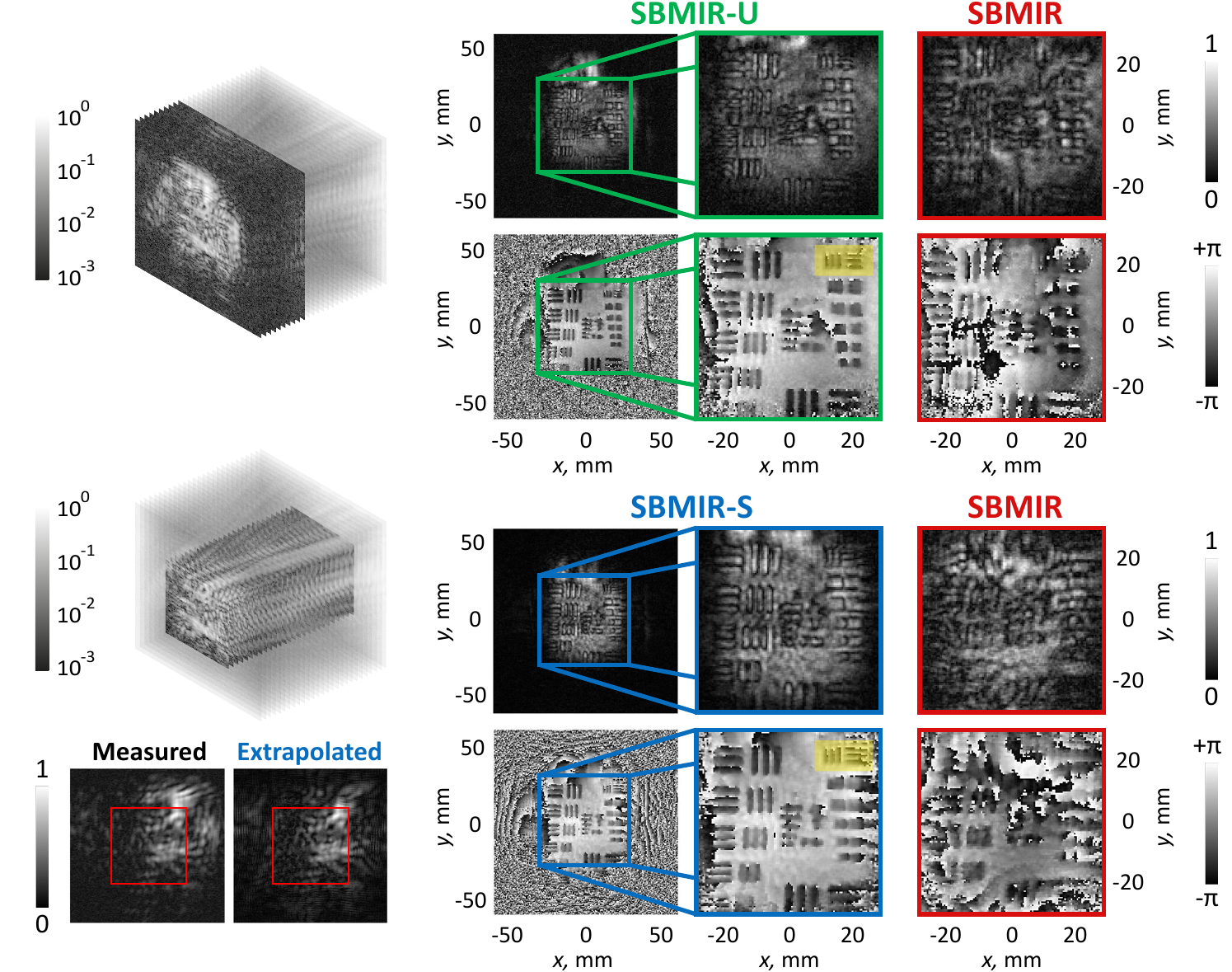}};
\draw (1.12,-0.20) node [below right=1.25mm, circle, inner sep=0.3mm, fill = white]{\textbf{\textsf{a1}}};
\draw (1.12,-5.42) node [below right=1.25mm, circle, inner sep=0.3mm, fill = white]{\textbf{\textsf{a2}}};
\small
\draw (6.53,-0.49) node [below right=1.25mm, circle, inner sep=0.3mm, fill = white]{\textbf{\textsf{b1}}};
\draw (9.20,-0.49) node [below right=1.25mm, circle, inner sep=0.3mm, fill = white]{\textbf{\textsf{c1}}};
\draw (12.16,-0.49) node [below right=1.25mm, circle, inner sep=0.3mm, fill = white]{\textbf{\textsf{d1}}};
\draw (6.53,-3.14) node [below right=1.25mm, circle, inner sep=0.3mm, fill = white]{\textbf{\textsf{e1}}};
\draw (9.20,-3.14) node [below right=1.25mm, circle, inner sep=0.3mm, fill = white]{\textbf{\textsf{f1}}};
\draw (12.16,-3.14) node [below right=1.25mm, circle, inner sep=0.3mm, fill = white]{\textbf{\textsf{g1}}};
\draw (6.53,-7.03) node [below right=1.25mm, circle, inner sep=0.3mm, fill = white]{\textbf{\textsf{b2}}};
\draw (9.20,-7.03) node [below right=1.25mm, circle, inner sep=0.3mm, fill = white]{\textbf{\textsf{c2}}};
\draw (12.16,-7.03) node [below right=1.25mm, circle, inner sep=0.3mm, fill = white]{\textbf{\textsf{d2}}};
\draw (6.53,-9.66) node [below right=1.25mm, circle, inner sep=0.3mm, fill = white]{\textbf{\textsf{e2}}};
\draw (9.20,-9.66) node [below right=1.25mm, circle, inner sep=0.3mm, fill = white]{\textbf{\textsf{f2}}};
\draw (12.16,-9.66) node [below right=1.25mm, circle, inner sep=0.3mm, fill = white]{\textbf{\textsf{g2}}};
\draw (0.93,-10.16) node [below right=1.25mm, circle, inner sep=0.3mm, fill = white]{\textbf{\textsf{h2}}};
\draw (3.10,-10.16) node [below right=1.25mm, circle, inner sep=0.3mm, fill = white]{\textbf{\textsf{i2}}};
\end{tikzpicture}
\end{minipage}
\caption{\textbf{Algorithm evaluation in reflection geometry with GD FMC and SBD.} The resolution test chart, shown in Fig.~\ref{fig:GD_FMC}a2, was utilized as the study object. \textbf{a} Datasets used for MPPR: \textbf{a1} plane-limited (10$/$27 distributions) and \textbf{a2} spatially-constrained ($240 \times 240$ cropped to $120 \times 120$ pixels); \textbf{b--d} amplitude and \textbf{e--g} phase, reconstructed by SBMIR-U, SBMIR-S, and SBMIR from corresponding datasets (1 or 2); the measured and SBMIR-S extrapolated amplitudes in the 27th plane are shown in (\textbf{h2},\,\textbf{i2}) respectively, with the red line indicating the spatially-constrained region
}
\label{fig:alg_GD+SD}
\end{figure*}

\begin{figure*}[ht]
\centering
\begin{minipage}[h]{1\linewidth}
\begin{tikzpicture}
\node[anchor=north west,inner sep=0] at (0,0)
{\includegraphics[width = 0.98\textwidth]{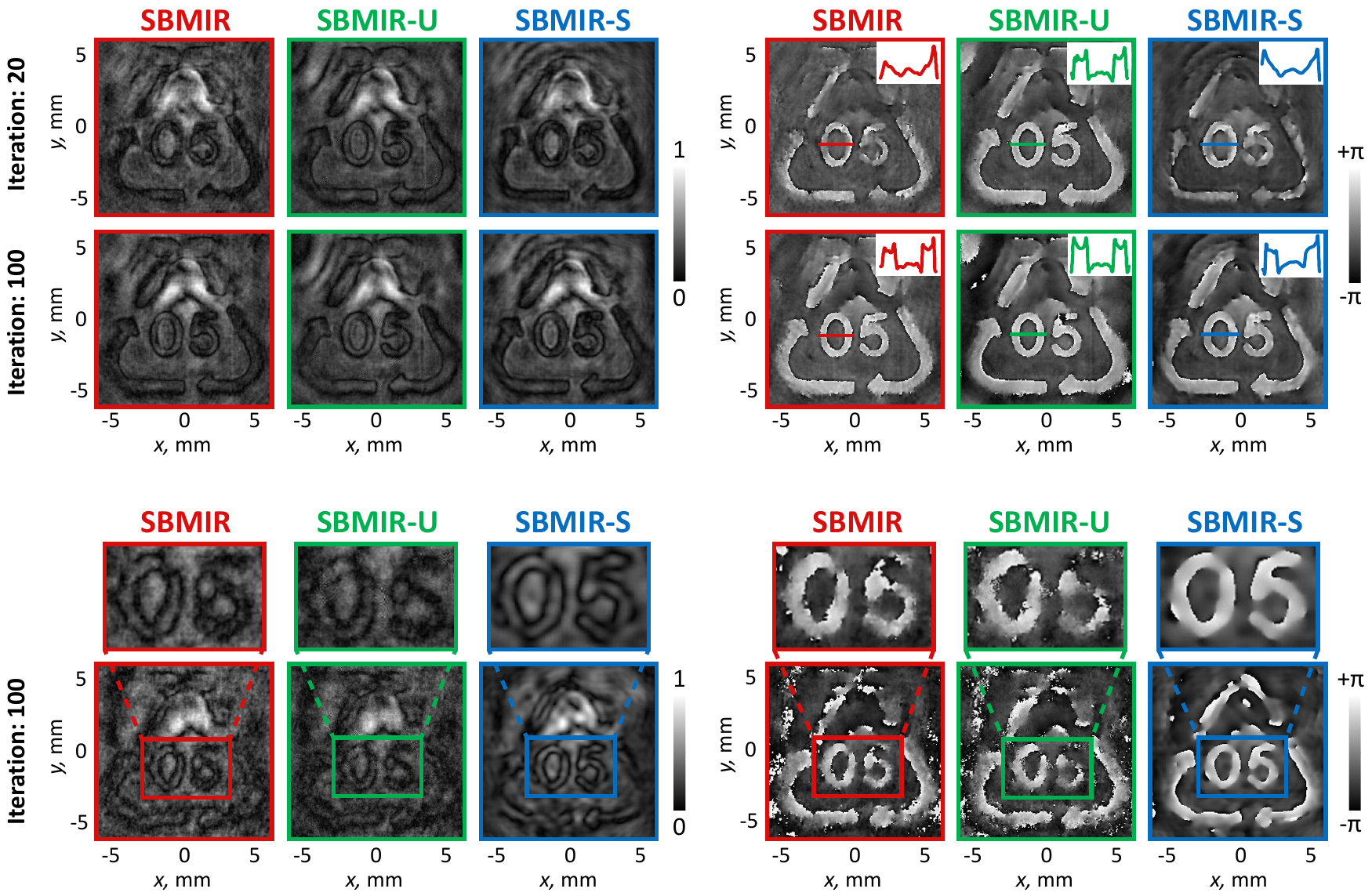}};
\small
\draw (1.22,-0.54) node [below right=1.25mm, circle, inner sep=0.3mm, fill = white]{\textbf{\textsf{a1}}};
\draw (3.46,-0.54) node [below right=1.25mm, circle, inner sep=0.3mm, fill = white]{\textbf{\textsf{b1}}};
\draw (5.75,-0.54) node [below right=1.25mm, circle, inner sep=0.3mm, fill = white]{\textbf{\textsf{c1}}};
\draw (1.22,-2.78) node [below right=1.25mm, circle, inner sep=0.3mm, fill = white]{\textbf{\textsf{a2}}};
\draw (3.46,-2.78) node [below right=1.25mm, circle, inner sep=0.3mm, fill = white]{\textbf{\textsf{b2}}};
\draw (5.75,-2.78) node [below right=1.25mm, circle, inner sep=0.3mm, fill = white]{\textbf{\textsf{c2}}};
\draw (1.22,-7.90) node [below right=1.25mm, circle, inner sep=0.3mm, fill = white]{\textbf{\textsf{a3}}};
\draw (3.46,-7.90) node [below right=1.25mm, circle, inner sep=0.3mm, fill = white]{\textbf{\textsf{b3}}};
\draw (5.75,-7.90) node [below right=1.25mm, circle, inner sep=0.3mm, fill = white]{\textbf{\textsf{c3}}};

\draw (9.11,-0.54) node [below right=1.25mm, circle, inner sep=0.3mm, fill = white]{\textbf{\textsf{d1}}};
\draw (11.38,-0.54) node [below right=1.25mm, circle, inner sep=0.3mm, fill = white]{\textbf{\textsf{e1}}};
\draw (13.64,-0.54) node [below right=1.25mm, circle, inner sep=0.3mm, fill = white]{\textbf{\textsf{f1}}};
\draw (9.11,-2.78) node [below right=1.25mm, circle, inner sep=0.3mm, fill = white]{\textbf{\textsf{d2}}};
\draw (11.38,-2.78) node [below right=1.25mm, circle, inner sep=0.3mm, fill = white]{\textbf{\textsf{e2}}};
\draw (13.64,-2.78) node [below right=1.25mm, circle, inner sep=0.3mm, fill = white]{\textbf{\textsf{f2}}};
\draw (9.11,-7.90) node [below right=1.25mm, circle, inner sep=0.3mm, fill = white]{\textbf{\textsf{d3}}};
\draw (11.38,-7.90) node [below right=1.25mm, circle, inner sep=0.3mm, fill = white]{\textbf{\textsf{e3}}};
\draw (13.64,-7.90) node [below right=1.25mm, circle, inner sep=0.3mm, fill = white]{\textbf{\textsf{f3}}};
\end{tikzpicture}
\end{minipage}
\caption{\textbf{Algorithm evaluation in transmission geometry with QCL and MBA.} The polypropylene card, shown in Fig.~\ref{fig:INO_I2S}a, was utilized as the study object. Results: \textbf{a--c} amplitude and \textbf{d--f} phase distributions retrieved by SBMIR, SBMIR-U, and SBMIR-S. Rows 1,\,2 present the reconstructions from intensity patterns shown in Fig.~\ref{fig:INO_I2S}\mbox{c-I} at 20 and 100 iterations, respectively; row 3 presents the reconstructions from intensity patterns shown in Fig.~\ref{fig:INO_I2S}\mbox{c-II} at 100 iterations}
\label{fig:alg_QCL+MBA}
\end{figure*}

\subsection{Algorithms examination: spatial resolution and convergence estimation}
\label{sec:algorithms}

\begin{table*}[h!]
\renewcommand{\arraystretch}{1.2}
\setlength{\aboverulesep}{0pt}\setlength{\belowrulesep}{0pt}
\colorlet{tA}{black!3}\colorlet{tB}{black!7}\colorlet{tC}{black!11}
\centering
\caption{\label{tab:alg_QCL+MBA} Algorithms examination} 
\vspace{7.5pt} 
\tabsixtrue 
\resizebox{360pt}{!}{%
\begin{tabular}{C{0.5cm}C{0.9cm}C{0.9cm}cC{3.2cm}ccc}
\toprule
\multirow{2}{*}{No.} & \multicolumn{2}{c}{Distance, mm} & \multirow{2}{*}{$N_z$} & \multirow{2}{3.2cm}{\centering$\mathit{NA}$} & \multirow{2}{*}{Method} & \multirow{2}{*}{Superiority over SBMIR} & \multirow{2}{*}{Figure}\\
\cmidrule(lr){2-3}
 & $z_1$ & $\Delta z$ & & & & & \\
\midrule
1 & \cellcolor{tB} & \cellcolor{tA} & \cellcolor{tC} & 0.46--0.29 & SBMIR-U & Faster convergence & \ref{fig:alg_QCL+MBA}\,\textbf{b1,2;\,e1,2}\\
\cellcolor{tA} & \cellcolor{tB} & \cellcolor{tA} & \cellcolor{tC} & \cellcolor{tA}$\mathit{NA}_x$: 0.46--0.29 & \cellcolor{tB} & \cellcolor{tA} & \cellcolor{tB} \\
\cellcolor{tA}\multirow{-2}{*}{2} & \cellcolor{tB}\multirow{-3}{*}{13} & \cellcolor{tA}\multirow{-3}{*}{2} & \cellcolor{tC}\multirow{-3}{*}{5} & \cellcolor{tA}$\mathit{NA}_y$: 0.62--0.38 & \cellcolor{tB}\multirow{-2}{*}{SBMIR-S} & \cellcolor{tA}\multirow{-2}{*}{No difference} & \cellcolor{tB}\multirow{-2}{*}{\ref{fig:alg_QCL+MBA}\,\textbf{c1,2;\,f1,2}} \\
3 & \cellcolor{tA} & \cellcolor{tC} & \cellcolor{tB} & 0.15--0.12 & SBMIR-U & No difference & \ref{fig:alg_QCL+MBA}\,\textbf{b3,\,e3}\\
\cellcolor{tB} & \cellcolor{tA} & \cellcolor{tC} & \cellcolor{tB} & \cellcolor{tA}$\mathit{NA}_x$: 0.15--0.12 & \cellcolor{tB} & \cellcolor{tA} & \cellcolor{tB} \\
\cellcolor{tB}\multirow{-2}{*}{4} & \cellcolor{tA}\multirow{-3}{*}{41} & \cellcolor{tC}\multirow{-3}{*}{4} & \cellcolor{tB}\multirow{-3}{*}{3} & \cellcolor{tA}$\mathit{NA}_y$: 0.20--0.16 & \cellcolor{tB}\multirow{-2}{*}{SBMIR-S} & \cellcolor{tA}\multirow{-2}{*}{Enhanced resolution} & \cellcolor{tB}\multirow{-2}{*}{\ref{fig:alg_QCL+MBA}\,\textbf{c3,\,f3}} \\
\bottomrule
\end{tabular}}
\par\vspace{17.6pt}
{\scriptsize\raggedright Processing data acquired in transmission setup with QCL and MBA\par}
\vspace*{16.4pt} 
\end{table*}

In this section,  the benchmarking of SBMIR-U and SBMIR-S in the THz range is discussed. The analysis is based on processing data, acquired with: the low-frequency combination of GD\,FMC\,$+$\,SBD, applied in the reflection setup (Fig.~\ref{fig:setup_configurations}b1), and the high-frequency combination of QCL\,$+$\,MBA, applied in the transmission setup (Fig.~\ref{fig:setup_configurations}a1). Details regarding the equipment and utilized data acquisition modes are provided in Table\,\ref{tab:acquisition}, rows\,3\,and\,16, 
respectively. Intensity datasets were collected using these two experimental setups, after which a series of reconstructions was conducted to examine the performance of these algorithms under various conditions. Specifically, constraints on the number of intensity patterns, FOV, and the position of the first intensity distribution $z_1$ were imposed.

The summary of the convergence rates and resolution achieved by SBMIR-U, SBMIR-S and conventional SBMIR are presented in Tables~\ref{tab:alg_GD+SD} and~\ref{tab:alg_QCL+MBA}, corresponding to setups using GD\,FMC\,$+$\,SBD and QCL\,$+$\,MBA, respectively. These tables provide the parameters used for phase retrieval datasets, such as $z_1$, $\Delta z$, $N_z$, and $NA$. The amplitude and phase reconstructed by the examined algorithms are given in Figs.~\ref{fig:alg_GD+SD} and~\ref{fig:alg_QCL+MBA}. The following conclusions regarding algorithms performance in THz range can be drawn:

\begin{conclusions}
\item SBMIR-U demonstrates faster convergence than conventional SBMIR.
This is confirmed by rows~\mbox{1--2} 
of Table~\ref{tab:alg_GD+SD}: SBMIR-U achieves convergence in 150 iterations, while conventional SBMIR requires 3000 iterations for GD FMC\,$+$\,SBD combination. Additionally, row~1 
of Table~\ref{tab:alg_QCL+MBA} supports this finding. In the reconstruction from the closest to object 5 intensity patterns, measured in the setup with QCL\,$+$\,MBA, SBMIR-U achieves five times faster convergence than both the conventional SBMIR and SBMIR-S algorithms, which is evident from the phase distributions and cross-sections in Fig.~\ref{fig:alg_QCL+MBA}d1,2--f1,2.

\item SBMIR-U enables convergence with a reduced number of intensity patterns. This is supported by rows~4-6 
of Table~\ref{tab:alg_GD+SD} and Fig.~\ref{fig:alg_GD+SD}a1–g1. With the employment of fewer intensity patterns, SBMIR-U attained the same resolution as conventional SBMIR, which requires the full dataset for a similar result (Table~\ref{tab:alg_GD+SD}, row~1
. Notably, SBMIR-U also converged in far fewer iterations: 350 compared to 3000 for SBMIR.

\item SBMIR-S provides improved resolution in PR from intensity distributions characterized by low $NA$. In reconstruction from the intensity patterns with spatial constraints (Fig.~\ref{fig:alg_GD+SD}a2–g2), SBMIR-S allowed retrieving the complex amplitude for dataset recorded with GD\,FMC\,$+$\,SBD combination, while the application of ordinary SBMIR and SBMIR-U was ineffective (Table~\ref{tab:alg_GD+SD}, rows~7-9
. Additionally, SBMIR-S has shown improvements in contour restoration of the image in the object plane when reconstructing from intensity patterns recorded at long distances in the setup with QCL\,$+$\,MBA, compared to other algorithms (Fig.~\ref{fig:alg_QCL+MBA},~row~3; Table~\ref{tab:alg_QCL+MBA}, rows~3-4.

\item SBMIR-S enables detection within a smaller spatial area, significantly enhancing the speed of data acquisition in RS mode by minimizing the time needed for registration. This capability also allows for the use of simpler and more cost-effective detectors, e.g. 2D sensors with a smaller number of sensing elements and single-pixel detectors in RS mode.
These advantages are supported by the numerical experiment utilizing cropped distributions (Table~\ref{tab:alg_GD+SD}, rows~7-9
. In this particular experiment, distributions with a spatial size of $240 \times 240$ pixels were cropped to $120 \times 120$ pixels, which could provide a fourfold decrease in data acquisition time in RS mode. Simultaneously, SBMIR-S, utilizing a spatially-constrained dataset, achieved a resolution of 0.5 lines/mm, matching that obtained using uncropped intensity patterns in SBMIR.

\item SBMIR-S effectively utilizes the whole spatial area of diffraction patterns captured by MBAs with the rectangular sensors, by integrating these patterns into an expanded square grid. In contrast, when processing is performed by SBMIR and SBMIR-U, rectangular-sized intensity distributions must be cropped to a square shape (Fig.~\ref{fig:INO_I2S}b, c) to allow wavefront propagation using conventional equations, which, however, can result in a loss of resolution. Consequently, Table~\ref{tab:alg_QCL+MBA} shows distinct $NA$ ($NA_x \neq NA_y$) for SBMIR-S (rows 2,\,4
, resulting from handling an asymmetric detection grid (Fig.~\ref{fig:INO_I2S}c) that permits independent $NA$ values along orthogonal axes. 
\end{conclusions}

\section{Applications}

\begin{figure*}[ht!]
\centering
\vspace*{2.2pt} 
\begin{tikzpicture}
\node[anchor=north west,inner sep=0] at (0,0)
{\includegraphics[width = 461.9pt, trim = 34.0bp 37.3bp 36.6bp 34.0bp, clip]{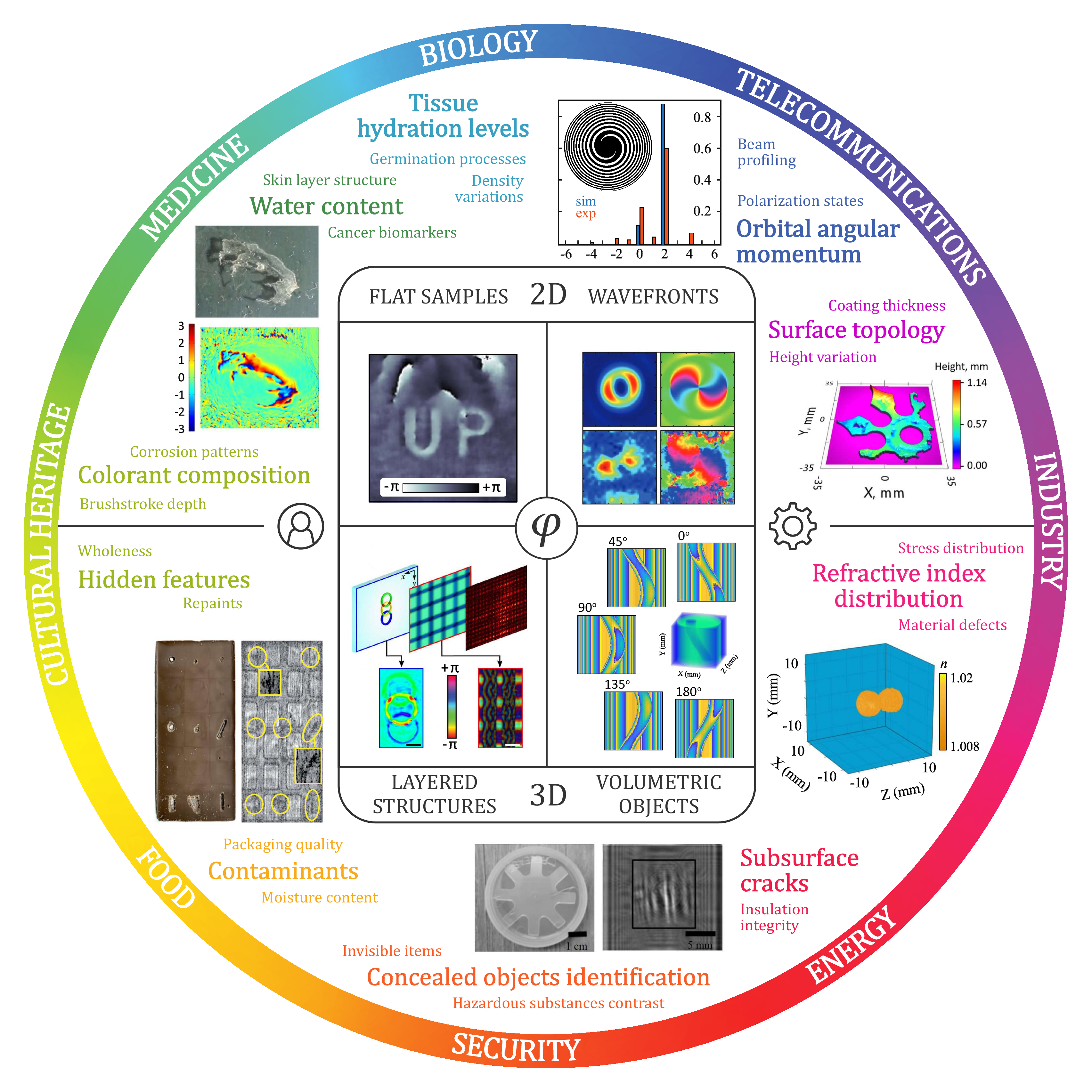}}; 

\large
\draw (8.007,-4.682) node [below right=1.25mm, circle, inner sep=0.1mm, fill = white]{\textbf{\textsf{a}}};
\draw (4.774,-4.631) node [below right=1.25mm, circle, inner sep=0.1mm, fill = white]{\textbf{\textsf{b}}};
\draw (4.815,-10.820) node [below right=1.25mm, circle, inner sep=0.1mm, fill = white]{\textbf{\textsf{c}}};
\draw (8.027,-10.768) node [below right=1.25mm, circle, inner sep=0.1mm, fill = white]{\textbf{\textsf{d}}};
\draw (8.007,-0.642) node [below right=1.25mm, circle, inner sep=0.1mm, fill = white]{\textbf{\textsf{e}}};
\draw (1.931,-3.731) node [below right=1.25mm, circle, inner sep=0.1mm, fill = white]{\textbf{\textsf{f}}};
\draw (1.337,-9.418) node [below right=1.25mm, circle, inner sep=0.1mm, fill = white]{\textbf{\textsf{g}}};
\draw (6.217,-12.415) node [below right=1.25mm, circle, inner sep=0.1mm, fill = white]{\textbf{\textsf{h}}};
\draw (11.546,-8.825) node [below right=1.25mm, circle, inner sep=0.1mm, fill = white]{\textbf{\textsf{i}}};
\draw (11.300,-5.531) node [below right=1.25mm, circle, inner sep=0.1mm, fill = white]{\textbf{\textsf{j}}};
\end{tikzpicture}
\par\vspace{2.4pt} 
\caption{\textbf{Applications of THz phase imaging.} Diversity of the phase information is manifested in the measurement of wavefronts itself~\cite{radivon2024expanding} (\textbf{a}) and modulated by flat~\cite{chopard2022single-scan} (\textbf{b}), layered~\cite{valzania2019coherent} (\textbf{c}), and volumetric (our work) (\textbf{d}) objects. Examples of THz imaging applications in measurement of THz field parameters~\cite{radivon2024expanding} (\textbf{e}), water content~\cite{locatelli2015real-time} (\textbf{f}), impurities~\cite{agour2022chocolate} (\textbf{g}), cracks~\cite{shi2019application} (\textbf{h}), optical material attributes~\cite{wang2021continuous} (\textbf{i}), and surface characteristics~\cite{petrov2020terahertz} (\textbf{j}). 
Image sources: \textbf{a}, \textbf{e} adapted from~\cite{radivon2024expanding} \copyright~Wiley; \textbf{b} adapted from~\cite{chopard2022single-scan} \copyright~Springer Nature; \textbf{c}, \textbf{g} adapted from~\cite{valzania2019coherent,agour2022chocolate} \copyright~Optica Publishing Group (reused with permission); \textbf{f} from~\cite{locatelli2015real-time} under CC BY 4.0; \textbf{h} from~\cite{shi2019application} editorial office of Journal of Terahertz Science and Electronic Information Technology (reused with permission); \textbf{i} adapted from~\cite{wang2021continuous} \copyright~Chinese Laser Press (reused with permission); \textbf{j} adapted from~\cite{petrov2020terahertz} \copyright~Optica Publishing Group.}
\label{fig:applications}
\end{figure*}

THz phase imaging is a versatile technology that finds applications across numerous domains. Figure~\ref{fig:applications} illustrates these applications, organized in a polar coordinate system where examples progress azimuthally from simpler to more complex imaging scenarios. Images \textbf{a}–\textbf{d} visualize this progression, while \textbf{e}–\textbf{j} exemplifies distinct application areas.
\textbf{a} depicts the wavefont parameters (amplitude and phase), highlighting their relevance for comparing simulations with experimental results; \textbf{b} demonstrates how integral phase shifts, accumulated during propagation through relatively thin samples, enable quantitative visualization of their topology; \textbf{c} introduces more complex case of the studying of layered samples, and finally \textbf{d} showcases the reconstruction of 3D phase distributions from a series of 2D unwrapped phase projections, illustrating advanced phase diversity techniques. 
Applications placed on the top of the wheel (telecommunications, biology, medicine) primarily involve studying two-dimensional, flat, or topological samples, such as thin biological tissues or optical components. In contrast, application areas depicted in the bottom (food, security, energy) focus rather on layered, or volumetric objects, including packaged goods, hidden features, or composite materials. Industry and cultural heritage occupy intermediate positions, bridging both 2D and 3D use cases --- from surface metrology and defect detection to subsurface artifact analysis. This spatial arrangement reflects a thematic distinction: the left side of the wheel emphasizes human-centric fields (e.g., medicine, biology), while the right side prioritizes technological applications (e.g., telecommunications, industrial systems). Below, we discuss each application area in detail, highlighting how THz phase imaging addresses their unique challenges.



\subsection{Telecommunications}
THz phase imaging offers a unique possibility in the design and inspection of THz-wave components for the contemporary~\cite{koenig2013wireless} and future wireless networks:
single~\cite{mrnka2024rapid,bowen2013interferometric} and arrays~\cite{bisognin2017ball} of antennas. It provides information about field structure after its interaction with designed components (Fig.~\ref{fig:applications}a), ensuring optimal signal integrity in THz transceivers and serves as both a valuable numerical tool for element design~\cite{richter2012terahertz,ren2021development,petrov2022design-I,petrov2022design-II,dai20243} and a critical step in field verification~\cite{tian2026terahertz,grachev2021open-source,ben-atar2025amplitude}.

Further development of wireless telecommunications requires an increase in throughput and the use of THz frequencies~\cite{nagatsuma2016advances,sen2022nulti-kilometre,jiang2024terahertz} and an additional degree of freedom, such as polarization states and orbital angular momentum (OAM)~\cite{djordjevic2017oam-based, minoofar2022experimental,su2022receiver,willner2022high}. MP PR serves as an efficient tool for the analysis of the OAM spectrum (Fig.~\ref{fig:applications}e)~\cite{radivon2024expanding} for the vortex beam modulators designed in this way~\cite{radivon2024expanding,petrov2022design-I,petrov2022design-II}, thus directly supporting the design of OAM multiplexing networks. Engineered vortex modulators~\cite{petrov2022design-I,petrov2022design-II} and phase gratings~\cite{ren2021development} enhance channel separation in multi-beam receivers, a key requirement for next-generation wireless systems, and can also be applied for information encoding~\cite{petrov2020features,tsiplakova2021interference,tsiplakova2021investigation}. 

\subsection{Biology}
THz phase imaging is a powerful tool for studying biological objects, offering unique insights into their structural and compositional properties. THz radiation is highly sensitive to intermolecular bonds in water.  In plant biology, it has been widely used to analyze hydration levels in leaves, seeds, and pollen, enabling researchers to study drought resistance, germination processes, and stress responses~\cite{kashyap2023coherent,kumar2025computational,li2019sparsity}. Beyond hydration, THz imaging has also been applied to characterize wood, where it assesses moisture content, structural integrity, and the presence of decay or contaminants~\cite{krugener2019thz}. Future developments may involve applications for plant root systems inspection and soil differentiation. 

In animal studies, THz phase imaging has proven invaluable for analyzing tissues, probing hydration, protein content, and structural properties. A notable example is its application in imaging the mouse brain, where it reveals fine structural details, hydration levels, and potential abnormalities in neural tissues~\cite{yan2025flyscan}. Additionally, THz imaging has been used to study insects and small animals, providing detailed morphological and biomechanical insights. The technique’s noninvasive nature and real-time monitoring capabilities~\cite{locatelli2015real-time}, combined with its ability to extract refractive index and thickness information from biological samples~\cite{zhang2020continuous-wave}, further enhance its utility in advancing biological research.

\subsection{Medicine}
THz radiation is highly sensitive to N--H bonds in proteins, making it strongly absorbed by biological tissues --- a property that enables precise tissue characterization but limits penetration depth in hydrated samples. This sensitivity allows THz imaging systems to detect subtle changes in tissue composition, facilitating real-time full-field phase imaging through techniques like THz DH~\cite{penketh2024real-time,locatelli2015real-time}, which is critical for intraoperative or bedside diagnostics. THz phase imaging has shown significant promise in medical applications, such as tracking tissue dehydration. For instance, it has been used to study human tissues like epidermis, dermis skin layers~\cite{qi2023terahertz,qi2024terahertz}, enamel, cartilage, and stratum corneum, providing valuable insights for medical analysis~\cite{wan2019terahertz,wang2021continuous}. Additionally, THz imaging has demonstrated potential in detecting breast cancer by monitoring water content in tissues (Fig.~\ref{fig:applications}f)~\cite{locatelli2015real-time,wang2021terahertz,gezimati2023advances}. While amplitude images can differentiate between diseased and normal tissues, phase imaging offers additional information on optical path length and sample homogeneity, enhancing diagnostic accuracy and analysis~\cite{wan2020terahertz}.

\subsection{Cultural heritage}
THz imaging allows for the examination of paintings, sculptures, historical manuscripts, and excavation items (e.g. vases, scrolls) without physical contact, preserving the integrity of the sample and making it compatible with delicate and fragile artifacts and artworks~\cite{jackson2011survey}. Its applications in cultural heritage encompass two primary roles: analyzing surface details and probing deeperlayers to reveal hidden features.

For surface analysis, THz phase imaging provides precise characterization of topological features such as brushstrokes, cracks, and corrosion patterns. Discernible phase shifts caused by different pigments allow amplitude and phase information to be correlated with the optical properties of materials from a database, enabling the identification of colorants like lead white, vermilion, and carmine. For example, metallic pigments (e.g., lead-based) exhibit distinct phase shifts and reflectivity compared to non-metallic ones, while binders (e.g., oil vs. egg tempera) alter amplitude or phase depending on the pigment~\cite{doria2020alternative}. This non-invasive approach also detects superficial alterations or repairs, crucial for authentication.

Beyond surface features, THz phase imaging reveals subsurface defects (e.g., delaminations in wooden panels), repaints, and hidden features, such as underdrawings or concealed artworks beneath layers of gesso or plaster. THz reflection imaging of a wood substrate covered by a 0.5 mm gesso layer, for instance, resolved gold patterns and natural pigments hidden beneath the surface, demonstrating its ability to non-destructively probe layered structures~\cite{gallerano2009phase-sensitive}. High-resolution 3D reconstructions further resolve stratigraphy in multi-layered artworks, distinguishing preparatory sketches from final layers. For frescoes and wall paintings, THz phase imaging monitors internal structures (e.g., detached areas) by detecting refractive index variations within dielectric materials~\cite{doria2020alternative}, guiding minimally invasive repairs during restoration planning. Looking ahead, the development of mobile, quasi-real-time THz setups could revolutionize art restoration by enabling continuous monitoring of restoration progress and ensuring interventions are both effective and reversible while deepening understanding of the artist’s creative process.

\subsection{Food inspection}
THz phase imaging is a valuable tool in food safety for detecting foreign bodies in food products, such as metal, plastic, and insects~\cite{yan2006research,lee2012detection,gowen2012terahertz,mathanker2013terahertz,ren2019state-of-the-art,ok2019large-scan-area}. Monitoring for contaminants is crucial to ensure food quality and safety~\cite{afsahhejri2019comprehensive}. However, low-density organic materials present challenges for conventional detection under safe conditions. One of the key advantages of THz sensing is its ability to identify these materials in food products~\cite{ok2014high-speed} and ensure a secure inspection process. Typical examples include monitoring the quality of food items such as chocolate (Fig.~\ref{fig:applications}g)~\cite{agour2022chocolate,jordens2008detection}, powdered milk, and peanuts in a shell~\cite{ok2014high-speed}. 

Additionally, within the current paradigm of smart agriculture~\cite{greco2022studies}, terahertz (THz) imaging technology represents a significant tool for agricultural monitoring. Using its imaging scales and the inherent sensitivity of THz waves to water, this technology enables the non-destructive detection of water content within agricultural plants. This capability facilitates precise irrigation management and enhances the monitoring of crop growth status~\cite{singh2023comparison}. 


\subsection{Security} 
THz phase imaging is a promising tool for security screening, enabling non-invasive detection of concealed threats~\cite{sun2014fast} (e.g., weapons, explosives) through fabrics, plastics, and layered materials. Its sensitivity to material-specific phase shifts enhances identification of hazardous substances: phase signatures of explosives like HMX, RDX, and DNT are distinguishable from benign materials~\cite{zhang2008terahertz}.

For low-loss dielectrics (e.g., plastics, ceramics), phase imaging achieves 22$\times$ higher contrast than amplitude methods, resolving internal structures invisible to conventional systems. For example, such a common materials in packaging as polypropylene exhibit negligible amplitude attenuation but significant phase shifts, enabling precise detection of hidden objects~\cite{miyake2021amplitude}. Coherent reconstruction techniques further improve threat detection in multi-layered scenarios. For instance, phase imaging retrieves objects hidden behind obscuring layers (e.g., textile, Fig.~\ref{fig:applications}c), critical for identifying stacked or buried threats~\cite{valzania2019thz}.

To address the material diversity problem, a complementary approach combining phase and amplitude imaging is essential: phase information excels for low-loss materials, while amplitude data remains robust for high-loss objects (e.g., metals)~\cite{miyake2021amplitude}. Real-time systems using portable THz sources are now being developed for high-throughput security checkpoints~\cite{penketh2024real-time}.

\subsection{Energy} 
Recently, THz phase imaging was applied to advance energy technologies by enabling non-invasive inspection of critical components such as solar cells and lithium-ion batteries. For solar cell manufacturing, THz holographic imaging detects micro-cracks in silicon wafers and broken metal grids --- defects that degrade photovoltaic efficiency and increase production losses. Phase and amplitude reconstructions distinguish cracked and intact wafers with high clarity, even through plastic packaging~(Fig.~\ref{fig:applications}h),  ensuring quality control in high-throughput industrial facilities~\cite{shi2019application}. 
For lithium-ion battery production, THz phase imaging resolves coating thickness profiles and detects hidden defects in electrodes, such as divots, agglomerates, and metal contaminants. These structural irregularities --- imperceptible to conventional methods --- directly impair cycle efficiency, discharge capacity, and safety by increasing risks of thermal runaway. By correlating phase shifts with volumetric electrode degradation, THz imaging provides real-time feedback in roll-to-roll manufacturing, optimizing coating uniformity and insulation integrity at production speeds unattainable with other techniques~\cite{li2024plasmonic}.

\subsection{Industry}

THz phase imaging is prospective for modern industrial quality control, bridging 2D surface analysis and 3D volumetric inspection to address diverse manufacturing challenges.

For precision evaluation of exterior layers and coatings, THz phase imaging resolves surface topology with micron-scale precision, quantifying height variations in critical components such as finely-machined parts, polymer films, and composite laminates. It  enables the measurement of high-relief inhomogeneities with wavelengths exceeding visible light, eliminating the need for synthetic wavelength techniques~\cite{wang2019expanding,petrov2020terahertz,tsiplakova2023terahertz,rong2020continuous-wave}. Recent advancements in THz source power and matrix detectors have accelerated the technique’s adoption, enabling fast data acquisition~\cite{chopard2022single-scan} and real-time imaging for inline quality control~\cite{locatelli2015real-time,tsiplakova2023algorithm}.

For internal structure characterization, THz phase imaging utilizes the inherent penetration capability of THz radiation to pass through dielectric materials such as 
fabrics, plastics~\cite{miyake2021amplitude}, and building materials~\cite{nillson2008through-the-wall}. It enables volumetric inspection of industrial samples, including foam spheres and composite insulators. The sensitivity of the mentioned materials to phase variations caused by inherent inhomogeneities resolves subsurface defects like voids and delaminations in carbon-fiber-reinforced polymers, which is critical for structural integrity assessment. Stress distribution analysis in multi-layered architectures further benefits from THz tomography, a non-contact method that reconstructs 3D volumes from multi-angle transmission data~\cite{Guillet2014}. MP PR enriches this process with phase information (Fig.~\ref{fig:applications}d), thus allowing the composition of a three-dimensional image from 2D projections (Fig.~\ref{fig:applications}i)~\cite{wang2021continuous}. Further advancing this approach, physics-enhanced deep neural networks (PhysenNet) achieve high-fidelity 3D refractive index mapping~\cite{jin2023continuous-wave-PR}, enhancing additive manufacturing analysis.

\section{Conclusion and outlook}

Terahertz phase imaging is a rapidly developing research area. Twenty years have passed since the first implementation of THz holography in the THz frequency range~\cite{mahon2006digital}, and during this period, this field has evolved from its nascent stage through the conceptualization phase, methodology and tool base development, to the inception of frontline exploration and practical operationalization. The last decade was especially rich in experimental works and contributed to the appearance of a great diversity of advanced equipment, implemented approaches and techniques, and mastery of new applications.

To date, against the background of insufficient power from THz sources, single beam multiple plane phase retrieval provides a significant advantage over most of the interferometric techniques, spending energy to form a carrier wave. This benefit and the recent leap in the development of phase retrieval algorithms motivated our survey. Concurrently, we have also summarized the up-to-date possibilities of hardware (sources, detectors, acquisition modes) and its diverse applications across disciplines, spanning the full scope of THz phase imaging. The most widespread established prevalent combinations of sources and detectors are FIRL-PED and FIRL-MBA. The use of QCL-MBA and GD FMC-SSB is also popular. The latter pair offers broader spectral coverage, making it more suitable for scanning larger, less detailed objects; though it requires more time-consuming raster scanning.

Despite the significant advancements in this branch of research, additional progress is anticipated in the methodologies themselves, as well as in the associated hardware and data processing approaches. 
THz SMI with feedback~\cite{qi2023terahertz,qi2024terahertz} demonstrates interesting trends in biomedical applications where external detectors are limited in phase noise. 
Rapidly advancing techniques such as THz ghost imaging~\cite{ismagilov2022ghost}, single-pixel imaging~\cite{zanotto2020single,orlov2025single-pixel}, and THz confocal imaging~\cite{wan2020terahertz-confocal} can now be extended to phase imaging~\mbox{(refs.~\suprefs{saqueb2016phase,sephton2023revealing,silva2024detectorless1})} through PR, further enriching this field. The wide integration of neural networks, both digital~\cite{xiang2024amplitude,xiang2024reconstructionpartiallyoccludedobjects,jin2023continuous-wave-PR,su2023making,xiang2023depth,zhong2021dictionary,hung2024terahertz} and analog~\cite{li2023rapid,li2024all-optical} will facilitate the next breakthroughs.


We believe that our work will bridge the existing knowledge gap and equip researchers and practitioners with the information needed to navigate the complexities of THz imaging, ultimately facilitating the wider adoption and application of these powerful techniques in real-world settings.



\section*{Abbreviations}
The abbreviations used in this paper are listed in Table~\ref{tab:abbreviations}.

\section*{Equipment}
Table~\ref{tab:equipment} lists the equipment manufacturers mentioned in this review, along with their websites.

\begin{table}[!t]   
\footnotesize
\centering
\caption{\label{tab:abbreviations} List of abbreviations used in the manuscript}
\vspace{-7pt}   
\renewcommand{\arraystretch}{1.2}
\tabseventrue
\setlength{\tabcolsep}{0pt}
\begin{tabular}{p{84.1pt} p{149.8pt}}

\specialrule{0.57pt}{0pt}{0pt} 
\textbf{Abbreviation} & \textbf{Description} \\
\specialrule{0.23pt}{0pt}{0pt}
AS & Angular spectrum \\
BS & Beamsplitter \\
BWO & Backward-wave oscillators \\
CMOS & Complementary metal-oxide-semiconductor \\
CW & Continuous-wave \\
(C)SBP & (Compact) space bandwidth product \\
DH & Digital holography \\
(e)PIE & (Extended) ptychographic iterative engine \\
FEL & Free electron laser \\
FET & Field effect transistor \\
FIRL & Far infrared gas laser \\
FMC & Frequency multiplier chains \\
FMCW & Frequency-modulated continuous wave\\
FOV & Field of view \\
GC & Golay cell \\
GD & Gunn diode \\
HBT & Heterojunction bipolar transistor \\
HD & Heterodyne detector \\
HDR & High dynamic range \\
HEMT & High electron mobility transistor \\
HR & High resolution \\
HWA & Half-wavelength averaging \\
IMPATTD & Impact ionization avalanche transit time diode \\
LIA & Lock-in amplifier \\
MBA & Microbolometer array \\
MP & Multiple plane \\
NEP & Noise equivalent power \\
OTG & On-the-go \\
PED & Pyroelectric-based detector \\
PR & Phase retrieval \\
PS DH & Phase shifting digital holography \\
QCL & Quantum cascade laser \\
RLS & Raster line scan \\
RS & Raster scan \\
SA & Synthetic aperture \\
SBD & Schottky barrier diodes \\
SBMIR & Single-beam multiple-intensity reconstruction \\
SM & Stop motion \\
SMI & Self-mixing interferometry \\
SNR & Signal-to-noise ratio \\
SP & Single plane \\
SPI & single-pixel imaging \\
TIE & Transport of intensity equation \\
THz & Terahertz \\
VNA & Vector network analyzer \\
\specialrule{1.02pt}{0pt}{0pt}
\end{tabular}
\end{table}


\begin{table}[!t]   
\tabeighttrue
\centering
\caption{\label{tab:equipment} List of equipment manufacturers referenced in the manuscript, along with the websites}\vspace{-7pt} 
\urlstyle{same}
\setlength{\tabcolsep}{0pt}
\begin{tabular}{p{160pt}@{\hspace{10.2pt}}p{63.7pt}}
\specialrule{0.57pt}{0pt}{0pt} 
{\sffamily\bfseries Manufacturer} &  {\sffamily\bfseries Website}\\
\specialrule{0.28pt}{0pt}{0pt}
GPI RAS: General Physics Institute of the Russian Academy of Sciences & \href{http://www.gpi.ru}{\textcolor{blue}{\nolinkurl{www.gpi.ru}}} \\

ELWA & \href{http://www.elva-1.com}{\textcolor{blue}{\nolinkurl{www.elva-1.com}}} \\

VDI: Virginia Diodes, Inc. & \href{http://www.vadiodes.com}{\textcolor{blue}{\nolinkurl{www.vadiodes.com}}} \\

WMMW: Wasa Millimeter Wave AB & \href{http://www.wmmw.se}{\textcolor{blue}{\nolinkurl{www.wmmw.se}}}\\

TeraSense, Inc. & \href{http://www.terasense.com}{\textcolor{blue}{\nolinkurl{www.terasense.com}}} \\

Coherent, Inc. & \href{http://www.coherent.com}{\textcolor{blue}{\nolinkurl{www.coherent.com}}} \\

Edinburgh Instruments Ltd. & \href{http://www.edinst.com}{\textcolor{blue}{\nolinkurl{www.edinst.com}}} \\

Ophir-Spiricon & \href{http://www.ophiropt.com}{\textcolor{blue}{\nolinkurl{www.ophiropt.com}}}\\

IRay: IRayTechnology Co., Ltd. & \href{http://www.iraytek.com}{\textcolor{blue}{\nolinkurl{www.iraytek.com}}} \\

Xenics & \href{http://www.xenics.com}{\textcolor{blue}{\nolinkurl{www.xenics.com}}}\\

CAEP: China Academy of Engineering Physics & \href{http://www.caep.ac.cn}{\textcolor{blue}{\nolinkurl{www.caep.ac.cn}}} \\

LET Technology Co., Ltd. & Unavailable \\

Lytid & \href{http://www.lytid.com}{\textcolor{blue}{\nolinkurl{www.lytid.com}}} \\

I2S & \href{https://www.i2s.fr}{\textcolor{blue}{\nolinkurl{www.i2s.fr}}} \\

INO & \href{http://www.ino.ca}{\textcolor{blue}{\nolinkurl{www.ino.ca}}} \\
\specialrule{1.02pt}{0pt}{0pt}

\end{tabular}
\end{table}



\begin{acknowledgement}
   \noindent
This project received funding from the joint CNRS/RFBR call for proposals “International Emerging Actions” (IEA), RFBR Project \#21-52-15035/21, 2021-2022; A.V.C., D.V.K., M.G.B., and N.V.P. also acknowledge the Clover initiative (under Priority 2030 program). The authors thank Dr. Adrien Chopard for his contribution in the experimental measurement.

\end{acknowledgement}

\begin{authordetails}
\end{authordetails}

\begin{authorcontributions}
    \noindent
Conceptualization: N.V.P. (lead);
data curation: P.Mo. (lead);
formal analysis: E.G.T. (lead); N.V.P. (lead); V.K. (equal); L.V. (equal); P.Mu. (supporting);
funding acquisition: N.V.P. (equal); P.Mo. (equal); S.G. (equal); L.L. (equal); H.T. (equal);
investigation: E.G.T. (equal), V.K. (equal), L.V. (supporting); P.Mu. (supporting); N.V.P. (supporting); P.Mo. (supporting); C.L. (supporting);
methodology: N.V.P. (lead); E.G.T. (supporting); P.Mo. (supporting); 
project administration: N.V.P. (lead);
resources: P.Mo. (lead);
software: E.G.T. (lead);
supervision: N.V.P. (equal); P.Mo. (equal);
validation: E.G.T. (lead); N.V.P. (supporting);
visualization: E.G.T. (lead); N.V.P. (supporting); V.K. (supporting); 
writing – original draft: N.V.P. (lead); E.G.T. (equal); V.K. (equal); L.V. (equal); P.Mu. (supporting); P.Mo. (supporting); S.G. (supporting);
writing – review and editing: E.G.T. (equal); N.V.P. (equal); A.V.C. (supporting); M.G.B. (supporting); L.L. (supporting); H.T. (supporting).


\end{authorcontributions}

\begin{dataavailability}
    \noindent
The data presented in the manuscript are available from the corresponding author upon reasonable request.   
\end{dataavailability}

\begin{conflictofinterest}
    \noindent
The authors declare no competing interests.   
\end{conflictofinterest}

\begin{authorsnote}
    \noindent
In this version, the reference numbers in Figs.~\ref{fig:modalities}, \ref{fig:timeline}, \ref{fig:sources-detectors}, \ref{fig:setup_configurations} and~\ref{fig:algorithms_comparison} are hyperlinks to the reference list, and Tables~\ref{tab:acquisition}, \ref{tab:alg_GD+SD} and~\ref{tab:alg_QCL+MBA} are typeset as text.
\end{authorsnote}

\received{21 May 2025 Revised: 13 April 2026 Accepted: 13 May 2026 \textcolor{gray}{Published online: xx xx xxxx}}   

\bibliography{bibliography/bibtex_20260406}

\end{CJK}
\end{document}